\documentclass[acmsmall,screen,nonacm]{acmart}
\makeatletter
\@ifundefined{ifpopl}{%
\newif\ifpopl
\poplfalse}{}
\makeatother
\usepackage[utf8]{inputenc}
\usepackage{graphicx}
\usepackage{amsmath}
\usepackage{mathpartir}
\usepackage{color}
\usepackage[all]{xy}
\usepackage{stmaryrd}
\usepackage{amsfonts}
\usepackage{amsthm}
\usepackage{mathtools}
\usepackage{cmll}
\usepackage{adjustbox}
\usepackage{mathrsfs}
\usepackage{framed}
\usepackage{todonotes}
\usepackage{bussproofs}

\newenvironment{scprooftree}[1]%
  {\gdef\scalefactor{#1}\begin{center}\proofSkipAmount \leavevmode}%
  {\scalebox{\scalefactor}{\DisplayProof}\proofSkipAmount \end{center} }

\newtheorem{remark}{Remark}
\makeatletter
\newcommand{\showfontsize}{\f@size pt}
\makeatother
\usepackage{mathtools}
\usepackage{xspace}
\usepackage{mathpartir}
\usepackage{bm}
\usepackage{enumitem}
\usepackage{subcaption}
\usepackage{tikz-cd}
\usetikzlibrary{arrows,arrows.meta}
\usepackage{cleveref}
\usepackage{tabularx}
\usepackage{soul}
\let\strikethrough\st
\let\st\undefined

\newcommand\phar[1][]{\ar[phantom,#1]}

\newcommand{\finv}[1]{#1^{{-}1}}
\newcommand{\set}[1]{\{#1\}}

\newcommand{\intr}[1]{\llbracket #1 \rrbracket}
\newcommand{\lin}{\multimap}
\let\linto\lin
\newcommand{\Mf}{\mathcal{M}}
\newcommand{\iso}{\cong}
\newcommand{\bij}{\simeq}

\let\C\undefined
\newcommand{\C}{\mathcal{C}}

\newcommand{\display}{\partial}

\newcommand{\seq}[1]{\langle #1 \rangle}

\newcommand{\op}{\mathrm{op}}

\newcommand{\ot}{\leftarrow}
\newcommand{\id}{\mathrm{id}}

\newcommand{\Fam}{\mathbf{Fam}}
\newcommand{\Famb}{\mathbf{Fam}_\bullet}
\newcommand{\Fambp}{\mathbf{Fam}_\bullet^+}
\newcommand{\Fambpemb}{\iota^{\Famb}}

\newcommand{\N}{\mathbb{N}}

\newcommand{\bH}{\mathbf{H}}
\newcommand{\bK}{\mathbf{K}}

\let\U\undefined
\newcommand{\U}{\mathbf{U}}

\newcommand{\T}{\mathbf{T}}

\newcommand{\tensor}{\otimes}

\newcommand{\Thin}{\mathbf{Thin}}

\newcommand{\der}{\mathbf{der}}
\newcommand{\dig}{\mathbf{dig}}
\newcommand{\tuple}[1]{\langle #1 \rangle}
\newcommand{\sym}{\cong}

\newcommand{\pair}[1]{\tuple{#1}}
\newcommand{\inl}[1]{l\cdot{#1}}
\newcommand\inr[1]{r\cdot{#1}}
\newcommand{\copair}[1]{ [ #1 ] }

\newcommand{\tto}{\Rightarrow}

\newbox\privcpl
\setbox\privcpl\hbox{$\bar l$}

\newbox\privcpr
\setbox\privcpr\hbox{$\bar r$}

\DeclareFontEncoding{LS1}{}{}
\DeclareFontSubstitution{LS1}{stix}{m}{n}

\newcommand{\evm}{\mathbf{ev}}

\newcommand\sthc{\mathbin{\odot}}

\newcommand\unit[1]{\id_{#1}}
\newcommand\seely{s}

\newcommand{\coc}{\mathbf{c}\!\mathbf{c}}

\newcommand{\tbool}{\mathbb{B}}

\newcommand\judge{\vdash}

\newcommand{\itype}[1]{\textcolor{brown}{#1}}
\newcommand{\itmor}[1]{\textcolor{violet}{#1}}
\newcommand{\rest}[1]{\textcolor{teal}{#1}}
\newcommand{\ress}[1]{\textcolor{red}{#1}}
\newcommand\itmrefinfj[4][]{\ifempty{#1}{}{#1 :} \textcolor{violet}{#2} \itsco%
  \textcolor{brown}{#3} \textcolor{violet}{\;\itsto\;}%
  \textcolor{brown}{#4}} 
\newcommand\resm[4][]{\ifempty{#1}{}{#1 :} \textcolor{red}{#2} \itsco%
  \textcolor{teal}{#3} \textcolor{red}{\;\itsto\;}%
  \textcolor{teal}{#4}} 

\newcommand\itfj[5]{\textcolor{brown}{#1} \refin #2 \judge #3 : \textcolor{brown}{#4} \refin #5}
\makeatletter
\newcommand\itmfj[7]{\textcolor{violet}{#1} \ifempty{#2}{}{\refin #2} \judge #3 : \textcolor{violet}{#4} \itsco \textcolor{brown}{#5} \textcolor{violet}{\;\itsto\;} \textcolor{brown}{#6} \refin #7}
\newcommand\rtfj[6]{\textcolor{brown}{#1} \ifempty{#2}{}{\refin #2} \judge \textcolor{teal}{#3} \refin #4 : \textcolor{brown}{#5} \refin #6}

\makeatother
\makeatletter
\define@key{itfj}{rctxt}{\def\itfj@rctxt{#1}}
\define@key{itfj}{ctxt}{\def\itfj@ctxt{#1}}
\define@key{itfj}{term}{\def\itfj@term{#1}}
\define@key{itfj}{it}{\def\itfj@it{#1}}
\define@key{itfj}{type}{\def\itfj@type{#1}}
\newcommand{\itfjnamed}[1]{%
  \begingroup%
  \setkeys{itmfj}{#1}
  \itfj{\itfj@rctxt}{\itfj@ctxt}{\itfj@term}{\itfj@it}{\itfj@type}
  \endgroup%
}
\define@key{itmfj}{ctxt}{\def\itmfj@ctxt{#1}}
\define@key{itmfj}{rctxt}{\def\itmfj@rctxt{#1}}
\define@key{itmfj}{term}{\def\itmfj@term{#1}}
\define@key{itmfj}{itm}{\def\itmfj@itm{#1}}
\define@key{itmfj}{itsrc}{\def\itmfj@itsrc{#1}}
\define@key{itmfj}{ittgt}{\def\itmfj@ittgt{#1}}
\define@key{itmfj}{type}{\def\itmfj@type{#1}}
\newcommand{\itmfjnamed}[1]{%
  \begingroup%
  \setkeys{itmfj}{#1}
  \@ifundefined{itmfj@ctxt}{%
    \itmfj{\itmfj@rctxt}{}{\itmfj@term}{\itmfj@itm}{\itmfj@itsrc}{\itmfj@ittgt}{\itmfj@type}%
  }{%
    \itmfj{\itmfj@rctxt}{\itmfj@ctxt}{\itmfj@term}{\itmfj@itm}{\itmfj@itsrc}{\itmfj@ittgt}{\itmfj@type}%
  }%
  \endgroup%
}
\define@key{rtfj}{rctxt}{\def\rtfj@rctxt{#1}}
\define@key{rtfj}{ctxt}{\def\rtfj@ctxt{#1}}
\define@key{rtfj}{rt}{\def\rtfj@rt{#1}}
\define@key{rtfj}{term}{\def\rtfj@term{#1}}
\define@key{rtfj}{it}{\def\rtfj@it{#1}}
\define@key{rtfj}{type}{\def\rtfj@type{#1}}
\newcommand{\rtfjnamed}[1]{%
  \begingroup%
  \setkeys{rtfj}{#1}
  \@ifundefined{rtfj@ctxt}{%
    \rtfj{\rtfj@rctxt}{}{\rtfj@rt}{\rtfj@term}{\rtfj@it}{\rtfj@type}%
  }{%
    \rtfj{\rtfj@rctxt}{\rtfj@ctxt}{\rtfj@rt}{\rtfj@term}{\rtfj@it}{\rtfj@type}%
  }%
  \endgroup%
}
\makeatother

\let\synlinto\itslinto

\newcommand\itsco{::}
\newcommand\itsto{\To}

\newcommand\refin{\triangleleft}
\newcommand\refinl{\mathrel{\refin}}
 
\newcommand{\ttrue}{\mathbf{t\!t}}
\newcommand{\tfalse}{\mathbf{f\!f}}

\newcommand{\Rel}{\mathbf{Rel}}

\newcommand{\Ren}{\mathbf{Ren}}

\newcommand\Bicat{\mathbf{Bicat}}
\mathchardef\mhyphen="2D

\newcommand{\dom}{\mathrm{dom}}
\newcommand{\cod}{\mathrm{cod}}

\newcommand\ogpdtogpd{\operatorname{\mathcal{U}}}

\newdir{|>}{%
!/4.5pt/@{|}*:(1,-.2)@{>}*:(1,+.2)@_{>}}
\newdir{pb}{:(1,-1)@^{|-}}
\def\pb#1{\save[]+<16 pt,0 pt>:a(#1)\ar@{pb{}}[]\restore}

\tikzcdset{%
  myname/.code args={#1}{%
    \tikzcdset{""{auto=false,name=#1}}%
  }
}
\tikzset{>={Straight Barb[length=1.6pt,width=3.3pt]}, commutative diagrams/arrow style=tikz}
\newcommand\ispan[5]{%
  \begin{tikzcd}[cramped,ampersand replacement=\&]
    #1
    \&
    \ar[l,"#2"{description}]
    #3
    \ar[r,"#4"{description}]
    \&
    #5
  \end{tikzcd}%
}%
\makeatletter
\def\tikzcd@sep@bo#1#2{%
\pgfkeysifdefined{/tikz/commutative diagrams/#1 sep/#2}%
{\pgfkeysgetvalue{/tikz/commutative diagrams/#1 sep/#2}\tikzcd@temp%
  \edef\tikzcd@temp{{\tikzcd@temp,between origins}}%
  \pgfkeysalso{/tikz/#1 sep/.expand once=\tikzcd@temp}}%
{\pgfkeysalso{/tikz/#1 sep={#2,between origins}}}}
\tikzcdset{%
rsbo/.code={\tikzcd@sep@bo{row}{#1}}}
\tikzcdset{%
csbo/.code={\tikzcd@sep@bo{column}{#1}}}
\tikzcdset{%
sbo/.code={\tikzcd@sep@bo{row}{#1}\tikzcd@sep@bo{column}{#1}}}
\makeatother

\newcommand{\xto}{\xrightarrow}
\newcommand{\xot}{\xleftarrow}
\newcommand{\To}{\Rightarrow}

\newcommand{\TO}{\Rrightarrow}

\makeatletter
\newcommand{\xRrightarrow}[2][]{\ext@arrow 0359\Rrightarrowfill@{#1}{#2}}
\newcommand{\Rrightarrowfill@}{\arrowfill@\equiv\equiv\Rrightarrow}
\makeatother

\makeatletter
\newsavebox\my@boxdcorner
\savebox\my@boxdcorner{\begin{tikzpicture}[rotate=45,x=3.85pt,y=3.85pt]
  \draw[line cap=round,line join=round] (0,1) -- (0,0) -- (1,0);
\end{tikzpicture}}
\newcommand\dcorner{\usebox\my@boxdcorner}
\newsavebox\my@boxucorner
\savebox\my@boxucorner{\begin{tikzpicture}[rotate=-135,x=3.85pt,y=3.85pt]
    \draw[line cap=round,line join=round] (0,1) -- (0,0) -- (1,0);
  \end{tikzpicture}}
\newcommand\ucorner{\usebox\my@boxucorner}
\newbox\my@privdorthon
\setbox\my@privdorthon\hbox to 9pt{$\perp$\hss$\perp$}
\newbox\my@privdorthos
\setbox\my@privdorthos\hbox to 7pt{$\scriptstyle\perp$\hss$\scriptstyle\perp$}
\newbox\my@privdorthoss
\setbox\my@privdorthoss\hbox to 6pt{$\scriptscriptstyle\perp$\hss$\scriptscriptstyle\perp$}
\newbox\my@privdorthod
\setbox\my@privdorthod\hbox to 9pt{$\displaystyle\perp$\hss$\displaystyle\perp$}
\newcommand\storthob{\ensuremath{\mathbin{\mathchoice{\copy\my@privdorthod}{\copy\my@privdorthon}{\copy\my@privdorthos}{\copy\my@privdorthoss}}}}
\newcommand{\pperp}{\Bot}
\makeatother

\newcommand\co\colon

\newcommand\cC{C}
\newcommand\cD{D}

\newcommand\nbd{\protect\nobreakdash}
\newcommand\sethyp[2]{%
  \expandafter\def\csname nbd#1\endcsname{\nbd-#2\xspace}%
  \expandafter\ifx\csname #1\endcsname\relax
  \expandafter\def\csname #1\endcsname{\nbd-#2\xspace}%
  \fi
}
\sethyp{cell}{cell}
\sethyp{cells}{cells}
\sethyp{category}{ca\-te\-gory}
\sethyp{categories}{ca\-te\-gories}
\sethyp{categorical}{ca\-te\-go\-rical}
\sethyp{pullback}{pull\-back}
\sethyp{pullbacks}{pull\-backs}
\sethyp{groupoid}{grou\-poid}
\sethyp{groupoids}{grou\-poids}
\sethyp{composition}{com\-po\-si\-tion}
\sethyp{globular}{glo\-bu\-lar}
\sethyp{functor}{fun\-ctor}
\sethyp{functors}{fun\-ctors}
\sethyp{composable}{com\-po\-sa\-ble}
\sethyp{isomorphism}{iso\-mor\-phism}
\sethyp{term}{term}
\sethyp{morphism}{mor\-phism}
\sethyp{morphisms}{mor\-phisms}

\sethyp{natural}{na\-tu\-ral}
\sethyp{naturality}{na\-tu\-ra\-li\-ty}
\sethyp{dimensional}{di\-men\-sio\-nal}
\sethyp{transformation}{trans\-for\-ma\-tion}
\sethyp{transformations}{trans\-for\-ma\-tions}
\sethyp{modification}{mo\-di\-fi\-ca\-tion}
\sethyp{modifications}{mo\-di\-fi\-ca\-tions}

\DeclareRobustCommand\ntscfunctor{ntsc-functor\xspace}

\newcommand{\incomment}[1]{}

\newcommand{\syndef}{\mathrel{\vcenter{\hbox{$::$}}{=}}}

\newcommand{\qqp}[1]{\qquad #1\qquad}

\newcommand{\qqeq}{\qquad=\qquad}

\newcommand\zbox[1]{\makebox[0pt][l]{#1}}
\makeatletter
\DeclareRobustCommand\ifdash[3]{%
  \def\ifdash@o{-}%
  \def\ifdash@t{#1}%
  \def\ifdash@yes{#2}%
  \def\ifdash@no{#3}%
  \ifx\ifdash@o\ifdash@t
  \ifdash@yes
  \else
  \ifdash@no
  \fi
}
\makeatother
\newcommand\ifempty[3]{%
  \def\ifemptytemp{#1}%
  \ifx\ifemptytemp\empty%
  #2%
  \else%
  #3%
  \fi%
}

\newcommand{\tnat}{\mathbb{N}}
\newcommand{\tx}{\mathbb{X}}
\newcommand{\ty}{\mathbb{Y}}
\newcommand{\ite}[3]{\mathbf{if}\,#1\,#2\,#3}
\newcommand{\tsucc}{\mathbf{succ}}
\newcommand{\tpred}{\mathbf{pred}}
\newcommand{\iszero}{\mathbf{iszero}}
\newcommand{\Y}{\mathcal{Y}}

\newcommand{\profto}{\vdash}
\newcommand{\lift}[1]{\hat{#1}}
\newcommand{\inj}{\mathrm{i}}

\newcommand{\wait}{?}
\newcommand{\eval}{\Downarrow}
\newcommand{\ev}[1]{|#1|}
\newcommand{\conflict}{\#}
\newcommand{\conf}[1]{\mathscr{C}(#1)}
\newcommand{\confp}[1]{\mathscr{C}^+(#1)}
\renewcommand{\tilde}[1]{\widetilde{#1}}
\newcommand{\oleq}{\leq}
\newcommand{\mleq}{\sqsubseteq}
\newcommand{\vleq}{\rotatebox{90}{$\mleq$}}
\newcommand{\nonbot}[1]{{#1}_\bullet}
\newcommand{\Kl}[1]{\mathcal{K}_{#1}}

\newcommand{\spanleq}{\trianglelefteq}

\newcommand{\V}{\mathcal{V}}

\newcommand{\imc}{\rightarrowtriangle}
\newcommand{\val}[1]{\underline{#1}}
\newcommand{\done}{\checkmark}
\newcommand{\ITypes}{\mathrm{IT}}
\newcommand{\FTypes}{\mathrm{FT}}

\newcommand{\eictx}{\itype{\bullet}}
\newcommand{\Var}{\mathscr{V}}
\newcommand{\ctx}{\mathrm{ctx}}
\newcommand{\typ}{\mathrm{typ}}
\newcommand{\rintr}[1]{\llparenthesis #1 \rrparenthesis}
\newcommand{\pol}{\mathrm{pol}}

\newcommand\rentospan[1]{\overleftarrow{#1}}

\newcommand{\Rpo}{\mathbf{RPO}}
\newcommand{\Neg}{\mathbf{Neg}}

\newcommand{\Grp}{\mathbf{Grp}}
\newcommand{\OGrp}{\mathbf{Grp}_{\leq}}
\newcommand{\RGrp}{\mathbf{Grp}_{\leq}^{r}}
\newcommand{\ERGrp}{\mathbf{Grp}_{\leq}^{re}}

\newcommand{\OThin}{\mathbf{Thin}_{\leq}}

\newcommand{\NegOThin}{\mathbf{Thin}_{\leq}^-}
\newcommand{\FlatNegOThin}{\mathbf{Thin}_{\leq}^{-,\flat}}
\newcommand{\CG}{\mathbf{CG}}
\newcommand{\TCG}{\mathbf{TCG}}
\newcommand{\NTSC}{\mathbf{NTSC}}
\newcommand{\CAT}{\mathbf{CAT}}

\newcommand{\gbool}{\mathbb{B}}
\newcommand{\gnat}{\mathbb{N}}
\newcommand{\gX}{\mathbb{X}}

\newcommand{\gtrue}{\mathrm{tt}}
\newcommand{\gfalse}{\mathrm{ff}}

\newcommand{\gnum}[1]{\mathrm{#1}}
\newcommand{\gif}{\mathrm{if}}
\newcommand{\gsuc}{\mathrm{succ}}
\newcommand{\gpred}{\mathrm{pred}}
\newcommand{\giszero}{\mathrm{iszero}}

\newcommand{\gfix}{\mathrm{Y}}

\newcommand{\st}{\mathrm{st}}

\newcommand{\rttrue}{\mathrm{t\!t}}
\newcommand{\rtfalse}{\mathrm{f\!f}}
\newcommand{\rif}{\mathrm{if}}
\newcommand{\rop}{\mathrm{op}}

\makeatletter
\@ifundefined{ifdebug}{\newif\ifdebug\debugfalse}{}
\makeatother
\ifdebug
\newcommand\simon[1]{\marginpar{\tiny{\textcolor{blue}{#1}}}}
\newcommand\insertsimon[1]{#1}
\newcommand\supprsimon[1]{\textcolor{blue}{\strikethrough{#1}}}
\newenvironment{insertsimonenv}{\color{blue}}{}
\else
\newcommand\simon[1]{}
\newcommand\insertsimon[1]{}
\newcommand\supprsimon[1]{}

\renewcommand\todo[1]{}
\fi

\ifpopl
\makeatletter
\IfFileExists{appendix-main.aux}{\@input{appendix-main.aux}}{}%
\makeatother
\else
\fi


\setcopyright{cc}
\setcctype{by}
\acmDOI{10.1145/3871783}
\acmYear{2027}
\acmJournal{PACMPL}
\acmVolume{11}
\acmNumber{POPL}
\acmArticle{81}
\acmMonth{1}
\acmSubmissionID{popl27main-p755-p}
\received{2026-07-09}
\received[accepted]{2026-10-05}

\begin{document}

\title{Thin Concurrent Games in Logical Form}

\author{Victor Blanchi}
\orcid{0009-0005-4072-5828}
\affiliation{%
    \institution{LIS}
    \city{Marseille}
    \country{France}
}
\affiliation{%
    \institution{Aix-Marseille Univ}
    \city{Marseille}
    \country{France}
}
\email{victor.blanchi@lis-lab.fr}

\author{Pierre Clairambault}
\correspondingauthor
\orcid{0000-0002-3285-6028}
\affiliation{%
    \institution{CNRS}
    \city{Marseille}
    \country{France}
}
\affiliation{%
    \institution{LIS}
    \city{Marseille}
    \country{France}
}
\email{pierre.clairambault@cnrs.fr}

\author{Raphaëlle Crubillé}
\orcid{0000-0002-4197-0439}
\affiliation{%
    \institution{CNRS}
    \city{Marseille}
    \country{France}
}
\affiliation{%
    \institution{LIS}
    \city{Marseille}
    \country{France}
}
\email{raphaelle.crubille@lis-lab.fr}

\author{Simon Forest}
\orcid{0000-0003-4311-1678}
\affiliation{%
    \institution{Loria}
    \city{Nancy}
    \country{France}
}
\affiliation{%
    \institution{Université de Lorraine}
    \city{Nancy}
    \country{France}
}
\email{simon.forest@loria.fr}

\begin{abstract}
  In denotational semantics, the family of \emph{relational models} and
their extensions has been recently under intense study. One of their
distinct advantages is that they enjoy syntactic presentations as
non-idempotent intersection type systems or under the guise of the
Taylor expansion of $\lambda$-terms. While the denotational picture is
important to \emph{design} these syntactic tools, their subsequent
theory consists of syntax-directed inductive rules that can be
manipulated by elementary means. But while very expressive, these
models only record traces of \emph{complete} computations and lack an
account of partial computations as they progress over time. Time can be
addressed via the related \emph{game semantics} models, but those have
a more elaborate combinatorial structure -- visible in particular in
the \emph{composition} of strategies -- that is harder to present
syntactically.

In this paper, we provide a syntactic presentation of the
interpretation of PCF in the model of \emph{thin concurrent games},
which subsumes its interpretation in many traditional models. More
precisely, we propose a rigid intersection type system letting us
associate with any term a \emph{groupoid} of approximants additionally
equipped with a partial order accounting for time. Our main result is
that this groupoid (along with companion groupoids for types)
coincides with a similar ordered groupoid representing the thin
concurrent games interpretation.

To prove the connection, we bridge the two via a new intermediate model
we introduce, called \emph{ordered thin spans}, which
extend the recently introduced \emph{thin spans} of Clairambault and
Forest with \emph{partial orders} both on states and their symmetries,
accounting for time. 
\end{abstract}



\maketitle


\section{Introduction}

Denotational semantics is a well-established methodology to reason
formally on the behavior of programs. Its main strength, in contrast
with operational semantics, is that it is by nature compositional: the
denotation of a term is computed by induction on syntax, from that of
its components. It comes with a well-developed body of techniques and
results inheriting from logic and categorical semantics. For instance,
to build a model of a higher-order (call-by-name) programming language
the standard technique is to construct a cartesian closed category
\cite{lambekscott}. From this algebraic structure, the bulk of the
definition of the interpretation and its soundness follows, and just
needs to be completed by additional clauses and verifications for the
additional primitives. This streamlined aspect and the guarantees on
compositionality are powerful, but the dependency on categorical logic
is also a weakness as it makes the developments less accessible, harder
to implement and mechanize. Though the definition of the interpretation
is essentially automatic, it inlines a sort of translation to a
language of combinators that create a distance -- that is harmful both
technically and pedagogically -- with respect to the original source code.

For higher-order programs, another well-known approach to capture their
semantic properties is given by \emph{type systems}. One should
distinguish \emph{decidable}/\emph{tractable} type-systems such as
simple types or ML-like polymorphism, which have poor expressivity,
from \emph{undecidable} systems for which the point is not to have
a fully automated type checking or inference procedure, but rather to
provide (interactive) reasoning techniques for possibly undecidable
properties. A key example of this is given by \emph{intersection type
systems}, which famously can characterize strongly normalizable terms
in the untyped $\lambda$-calculus \cite{DBLP:books/daglib/0067558}. The
key property of such systems is that they are defined through
elementary deduction rules annotating syntax with adequate information.
So they are syntax-directed, and are easy to implement and mechanize.
They are also in principle closer to program logics (\emph{e.g.} Hoare
logic) used typically to reason on imperative programs. 

It is well-known than these two methodologies are related, as seems to
have first been foreseen by Abramsky in his seminal \emph{Domain Theory in
Logical Form} paper \cite{abramsky1991domain}. A modern instance of
that connection, first noticed by De Carvalho \cite{de2007semantiques},
relates the family of denotational models that inherit from Linear
Logic a sensitivity to resource consumption, \emph{quantitative
models} (first and foremost the \emph{relational model}), with those
intersection type systems that are \emph{non-idempotent} in that they
do not equate $A \cap A$ and $A$ -- this was first noticed for the
relational model, since then extended to rich bicategorical models and
rigid non-idempotent intersection type systems
\cite{DBLP:conf/lics/TsukadaAO17,ol:intdist,DBLP:conf/lics/ClairambaultF24}.
This connection has had striking
consequences, fostering in the past 20 years or so a flourishing field
of study applying syntactic techniques (non-idempotent intersection
types, Taylor expansion of programs, etc.) to capture or prove semantic
properties of programs -- let us for example mention tight bounds to
execution time and the size of normal forms
\cite{DBLP:journals/jfp/AccattoliGK20}, and simpler proofs for
classical results on $\lambda$-terms
\cite{DBLP:journals/pacmpl/BarbarossaM20}, connections with abstract
machines \cite{DBLP:journals/tcs/LagoV26} and many others.

However, this connection between denotational models and their
syntactic presentations has a blind spot: \emph{game
semantics}. It is a widely developed research topic coming
in various forms
\cite{DBLP:journals/iandc/HylandO00,DBLP:journals/iandc/AbramskyJM00,DBLP:books/hal/Clairambault24},
with one constant: whereas typical quantitative models only present
``completed'' execution traces, game semantics also accounts for partial
computations, recording how they are related by \emph{time} or
\emph{causality}. This has drastic consequences: firstly, this
sensitivity to time is helpful to account for effects whose
resolution depends on time -- starting with mutable state -- leading to
the numerous full abstraction results for which game semantics is
celebrated (see \emph{e.g.}
\cite{DBLP:journals/tcs/AbramskyM99,DBLP:conf/lics/AbramskyHM98,DBLP:journals/apal/GhicaM08}).
Secondly, this makes
game semantics better connected with abstract machines
\cite{DBLP:conf/lics/DanosHR96,DBLP:journals/pacmpl/CastellanC23} or
able to link with operational semantics in a very precise way
\cite{DBLP:conf/fossacs/CastellanCHW18}. However, this added
expressivity comes with a cost: strategies
have a complex combinatorial nature making them hard to manipulate --
the composition of strategies is famously tricky, also making them
intrinsically reliant on the categorical machinery.

\paragraph{Contributions.} In this paper, we provide a syntactic
presentation of a game semantics model.

More precisely, we start from a quantitative
semantics called \emph{thin spans of groupoids}, a recent addition to
the family of categorified relational models that has recently been
under intense study (see \emph{e.g.} 
\cite{fiore2008cartesian,ol:intdist,DBLP:conf/lics/Mellies19,DBLP:conf/lics/TsukadaAO18,DBLP:journals/lmcs/FioreGP24,DBLP:conf/lics/ClairambaultOP23}).
Our first contribution is a model called \emph{ordered thin spans},
which enriches thin spans by reintroducing a partial order standing for
time. The model is based on a
notion of \emph{ordered groupoid}, which mixes a partial order and a
groupoid in a compatible way. We elaborate our model into a Seely
category $\NegOThin$ in which we interpret the
paradigmatic language PCF. We demonstrate that our order does capture
time by establishing an isomorphism between the semantics of the
paradigmatic language PCF in $\NegOThin$ and in the (relative) Seely
category $\TCG^-$ corresponding to the games model of
\emph{thin concurrent games} \cite{cg2}, from which the interpretation
into more
traditional models such as Hyland-Ong games can be recovered
functorially \cite{DBLP:books/hal/Clairambault24}.

Then, we exploit that, as previously established
\cite{DBLP:conf/lics/ClairambaultF24}, and as for other (categorified
or not) relational models, thin spans lend themselves to a
presentation as a non-idempotent intersection type system. The second
contribution of our paper is a syntactic presentation of the
interpretation of PCF in ordered thin spans as a non-idempotent
intersection type system. The typing system extends that of
\cite{DBLP:conf/lics/ClairambaultF24} with a partial order, which
requires adding a term language for derivations and their symmetries.
Overall we obtain, for every term of PCF, a syntactically presented
span of ordered groupoids which we prove isomorphic to that obtained
via the denotational interpretation of PCF in $\NegOThin$. Combining
this with our first contribution, this yields as claimed a syntactic
presentation of the interpretation of PCF in thin concurrent games. 

\paragraph{Outline.} In Section \ref{sec:preliminaries} we start with a
hopefully self-contained, gentle presentation of the preliminaries of our paper.
We recall and fix notations for the language PCF, its relational model including
its presentation as a typing system, and basics of concurrent game semantics
(for an affine variant).

We then start our contributions. We find it pedagogically useful to
present first, in Section \ref{sec:aff_spans_ord}, a simpler
\emph{affine} version of our model. Section
\ref{sec:ordered_thin_spans} is the core of the paper, containing the
construction of the model of ordered thin spans and the associated
interpretation of PCF. Finally, in Section \ref{sec:syntactic_pres}, we
give the announced syntactic presentation of the interpretation as a
typing system for PCF.

\section{Preliminaries: PCF, the Relational Model, and Concurrent Games}
\label{sec:preliminaries}

\subsection{The Language PCF}

PCF, famously introduced by Plotkin in
\cite{DBLP:journals/tcs/Plotkin77}, is one of the usual guinea pigs for
theoretical developments concerning higher-order programming languages.
It adds to the simply-typed
$\lambda$-calculus primitives for booleans, natural numbers and basic
operations on them; as well as recursion. 

\paragraph{Definition.} The \textbf{types} of PCF are $A, B ::= 
\tbool \mid \tnat \mid A \tto B$ where
$\tbool$
and $\tnat$ are types for \emph{booleans} and \emph{natural numbers}.
We
refer to $
\tbool$ and $\tnat$ as \emph{ground types}, and use
$\tx, \ty$ to range over those.  
We define the terms of the language directly via the typing rules in
Figure \ref{fig:typing_nonaff}.
\begin{figure}
\begin{mathpar}
\scalebox{.7}{$
\inferrule
        { }
        { \Gamma \vdash \ttrue : \tbool }
$}
\and
\scalebox{.7}{$
\inferrule
        { }
        { \Gamma \vdash \tfalse : \tbool }
$}
\and
\scalebox{.7}{$
\inferrule
        { }
        { \Gamma \vdash n : \tnat }
$}
\and
\scalebox{.7}{$
\inferrule
        { }
        { \Gamma, x : A \vdash x : A }
$}
\and
\scalebox{.7}{$
\inferrule
        { \Gamma \vdash M : \tnat }
        { \Gamma \vdash \tsucc\,M : \tnat }
$}
\and
\scalebox{.7}{$
\inferrule
        { \Gamma \vdash M : \tnat }
        { \Gamma \vdash \tpred\,M : \tnat }
$}
\and
\scalebox{.7}{$
\inferrule
        { \Gamma \vdash M : \tnat }
        { \Gamma \vdash \iszero\,M : \tbool }
$}
\and
\scalebox{.7}{$
\inferrule
        { \Gamma, x : A \vdash M : B }
        { \Gamma \vdash \lambda x^A.\,M : A\tto B }
$}
\and
\scalebox{.7}{$
\inferrule
        { \Gamma \vdash M : A \tto B \\
          \Gamma \vdash N : A }
        { \Gamma \vdash M\,N : B }
$}
\and
\scalebox{.7}{$
\inferrule
        { \Gamma \vdash M : \tbool \\
          \Gamma \vdash N_1 : \tx \\
          \Gamma \vdash N_2 : \tx }
        { \Gamma \vdash \ite{M}{N_1}{N_2} : \tx }
$}
\and
\scalebox{.7}{$
\inferrule
        { \Gamma, x : A \vdash M : A }
        { \Gamma \vdash \Y_{x:A}.\,M : A }
$}
\end{mathpar}
\caption{Typing rules for PCF}
\label{fig:typing_nonaff}
\end{figure}
We consider that all variables are taken from some (countable) set $\Var$.
\textbf{Contexts} are lists $x_1 : A_1, \dots, x_n : A_n$ where~$x_i \in
\Var$ for all~$1 \leq i \leq n$.
\textbf{Typing judgments} have form $\Gamma \vdash M : A$ with
$\Gamma$ a context and $A$ a type.

The (omitted) standard operational
semantics induces an \textbf{evaluation} relation for \textbf{programs},
\emph{i.e.} closed terms of ground type. For $\vdash M : \tx$, we write
$M \eval v$ if its evaluation terminates on $v$.  


\subsection{The Relational Model and Non-idempotent Intersection Types}


\subsubsection{The Category $\Rel$.} We start with a model of PCF, maybe the
simplest, obtained through the category $\Rel$ of
sets and relations. While $\Rel$ is not cartesian closed, it is a model
of linear logic with exponential comonad $\oc A$ associating to any set
$A$ the set $\Mf(A)$ of \textbf{finite multisets} of elements of~$A$.
In $\Rel$, the arrow type of PCF is interpreted as $\intr{A\tto
B}_{\Rel} := \Mf(\intr{A}_{\Rel}) \times \intr{B}_{\Rel}$.

Intuitively, and as opposed to \emph{e.g.} Scott domains, this
interpretation is \emph{quantitative}: it displays explicitly the
multiplicity of resource consumption. If the interpretation of $\vdash
M : A \tto B$ admits a point $(\bar{a}, b)$ where $\bar{a} \in
\Mf(\intr{A}_{\Rel})$ and $b \in \intr{B}_{\Rel}$, then intuitively
this means that there is an execution of $M$ producing $b$, consuming
exactly the resources listed in $\bar{a}$ \emph{with the given
multiplicity}.

Once it is established that $\Rel$ is a model of linear logic, there is
very little ingenuity involved in setting up a denotational
interpretation for PCF in it -- most clauses simply consist in
carefully unfolding the several layers of the interpretation of the
simply-typed $\lambda$-calculus in the cartesian closed structure
obtained by the Kleisli construction from a model of linear logic. But
while streamlined, this is far from lightweight and tends to obfuscate
the connection between the semantics and the operational behavior of
the term. The categorical machinery yields a canonical definition and
comes with great compositionality property, but the direct connection
to syntax is hard to maintain in the process. Fortunately, some models
may also be presented purely syntactically!

\subsubsection{Intersection Types.}\label{subsubsec:itypes_rel}
It is an observation due to De Carvalho
\cite{de2007semantiques} that the interpretation of the simply-typed
$\lambda$-calculus in the relational model is equivalently
presented as a (non-idempotent) intersection type systems.
We do not know a reference for the exact
system that we consider here, but it can certainly be considered
folklore. First, the \textbf{intersection types} are defined by
\[
  \itype{\alpha,\beta,\ldots}
  \syndef
  \itype{\ttrue}
  \mid
  \itype{\tfalse}
  \mid
  \itype{\val{n}}
  \mid
  \itype{\bar{\alpha} \synlinto \beta}\,,
  \qquad\qquad
  \itype{\bar{\alpha},\bar{\beta},\ldots}
  \syndef
  \itype{[\alpha_1, \ldots, \alpha_n]}\,,
\]
which defines both the \textbf{linear types}, ranged over by
$\itype{\alpha}, \itype{\beta}$ and the \textbf{multi types} -- finite
multisets of linear types -- ranged over by $\itype{\bar{\alpha}},
\itype{\bar{\beta}}$. Intersection types are syntactic representatives
of points in the relational interpretation of types. The corresponding
relationship between intersection types and simple types is captured by
the \textbf{refinement relation}, specified as $\itype{\ttrue},
\itype{\tfalse} \refinl \tbool$, $\itype{\val{n}} \refinl \tnat$
and~$\itype{\bar{\alpha} \synlinto \beta}
\refinl A \tto B$ iff $\itype{\bar{\alpha}} \refinl A$ and
$\itype{\beta} \refinl B$, where $\itype{[\alpha_1, \ldots, \alpha_n]}
\refinl A$ iff for all $1\leq i \leq n$, we have $\itype{\alpha_i}
\refinl A$.

Intersection types may be used to \emph{type} terms of PCF
via the system in Figure \ref{fig:basic_its_pcf}.
\begin{figure}
\begin{mathpar}
\scalebox{.9}{$
\inferrule
	{ }
	{ x : \itype{[\alpha]} \vdash x : \itype{\alpha} }
$}
\and
\scalebox{.9}{$
\inferrule
	{ \itype{\gamma}, x : \itype{\bar{\alpha}} \vdash M : \itype{\beta} }
	{ \itype{\gamma} \vdash \lambda x^A.\,M : \itype{\bar{\alpha} \synlinto \beta } }
$}
\and
\scalebox{.9}{$
\inferrule
	{ \itype{\gamma} \vdash M : \itype{\bar{\alpha} \synlinto \beta} \\
	  \itype{\gamma} \vdash N : \itype{\bar{\alpha}} }
	{ \itype{\gamma + \delta} \vdash M\,N : \itype{\beta} }
$}
\and
\scalebox{.9}{$
\inferrule
	{ (\itype{\gamma_i} \vdash M : \itype{\alpha_i})_{1\leq i \leq n} }
	{ \itype{\sum_{1\leq i \leq n} \gamma_i} \vdash M : \itype{[\alpha_1, \ldots, \alpha_n]} }
$}
\and
\scalebox{.9}{$
\inferrule
	{ }
	{ \vdash \ttrue : \itype{\ttrue} }
$}
\and
\scalebox{.9}{$
\inferrule
	{ }
	{ \vdash \tfalse : \itype{\tfalse} }
$}
\and
\scalebox{.9}{$
\inferrule
	{ }
	{ \vdash \val{n} : \itype{\val{n}} }
$}
\and
\scalebox{.9}{$
\inferrule
	{ \itype{\gamma} \vdash M  :\itype{\ttrue} \\
	  \itype{\delta} \vdash N_1 : \itype{\alpha} }
	{ \itype{\gamma + \delta} \vdash \ite{M}{N_1}{N_2} :
\itype{\alpha} }
$}
\and
\scalebox{.9}{$
\inferrule
	{ \itype{\gamma} \vdash M  :\itype{\tfalse} \\
	  \itype{\delta} \vdash N_2 : \itype{\alpha} }
	{ \itype{\gamma + \delta} \vdash \ite{M}{N_1}{N_2} :
\itype{\alpha} }
$}
\end{mathpar}
\caption{Partial rules for the basic intersection type system for PCF}
\label{fig:basic_its_pcf}
\end{figure}
We omit some rules, as the system is there mostly for illustrative
purposes.
The system involves judgments of the form $\itype{\gamma} \vdash M :
\itype{\alpha}$, where $\itype{\alpha}$ is a linear type and
$\itype{\gamma}$ is an \textbf{environment}, \emph{i.e.} a map from the
ambient countable set of all variables $\V$, to multi types, which is
empty save for finitely many variables. Multi types are summed by
multiset union, and environments may be summed variable per variable.

It is obvious from the definition that for any PCF type $A$, there is
a bijection $\intr{A}_\Rel \bij \{\itype{\alpha} \mid \itype{\alpha}
\refinl A\}$. Keeping this bijection implicit, it follows from an
immediate induction on $M$ that we have:

\begin{theorem}[Folklore]
For any $\Gamma \vdash M : A$, $\intr{M}_{\Rel} = \{(\itype{\gamma},
\itype{\alpha})\mid \itype{\gamma} \refinl \Gamma, \itype{\alpha}
\refinl A, \itype{\gamma} \vdash M : \itype{\alpha}\}$.
\end{theorem}

In other words the relational semantics, obtained denotationally as the
interpretation in a categorical model, is
isomorphic to the intersection type system, which is more elementary: one does
not need to understand any categorical logic to use it, as it involves only
elementary syntax-directed inductive rules.
It follows from this correspondence and the adequacy property of the
relational model that the type system is adequate: for all $\vdash M :
\tx$, $M \eval v$ iff $\vdash M : \itype{v}$. 


\subsubsection{Recovering Time.} 
\label{subsubsec:recovering_time}
However, a crucial concept remains
absent: \emph{time}. The intersection type system above only
presents completed computations. Indeed, in a statement (with $\bot$
divergence)
\[
\vdash M = \lambda x^\tbool.\,\ite{x}{x}{\bot} :
\itype{[\ttrue, \tfalse] \synlinto \tfalse}
\]
we know that $M$ has a successful evaluation to $\tfalse$ where $x$ is
evaluated twice: once to $\ttrue$, once to $\tfalse$. But the type
gives no information about the \emph{order} in which these values are met.
We have the multiplicity of resources, from which we may deduce
``commutative'' quantitative information, regarding \emph{e.g.} time or
probabilistic weights. But the absence of time seemingly puts
``non-commutative'' effects, such as IO or shared state, irrevocably
out of reach. We also fail to see that there is an incomplete execution
that we may label with $\itype{[\tfalse] \lin \wn}$ where no value is
returned, but nevertheless an evaluation of $x$ is triggered and
completed, which could have caused side effects.

\subsection{Affine Concurrent Games} 

\subsubsection{Game Semantics.} Game semantics is, intuitively,
relational semantics plus time. More precisely, game semantics
represent a program by presenting all its possible interactions,
against all possible execution environments. This is formalized in a
game-theoretic language: an interaction trace is a \emph{play} in a
game that the program plays with its environment. It is a two-player
game: \emph{Player} (associated with the positive polarity) plays for
the program, whereas \emph{Opponent} (associated with the negative
polarity) plays for the environment. In game semantics, we see that a
successful evaluation of the term $M$ above to $\tfalse$ must
\emph{first} evaluate $x$ to $\ttrue$; \emph{then} evaluate $x$ to
$\tfalse$.

Traditional games models
\cite{DBLP:journals/iandc/HylandO00,DBLP:journals/iandc/AbramskyJM00}
set strategies as sets of plays which are all totally, chronologically
ordered structures. In more modern presentations of game semantics such
as \emph{asynchronous games}~\cite{mellies2003asynchronous} or
\emph{concurrent games}
\cite{DBLP:conf/lics/RideauW11,DBLP:books/hal/Clairambault24}, this
total chronological order is replaced with a partial order called
\emph{causality} -- it is this latter setting that we shall briefly
review now.

\subsubsection{Games as Event Structures.} Concurrent game semantics
rest on the following notion:

\begin{definition}\label{def:es}
An \textbf{event structure (\emph{es})} is a triple $E = (\ev{E},
\leq_E, \conflict_E)$, where
$\ev{E}$ is a (countable) set of \textbf{events}, $\leq_E$ is a partial
order called
\textbf{causal dependency} and $\conflict_E$ is an irreflexive
symmetric
binary
relation on $\ev{E}$ called \textbf{conflict}, satisfying:
\[
\begin{array}{rl}
\text{\emph{finite causes}:}& \text{$\forall e\in E$, the set $\{e'\in
E \mid e'\leq_E e\}$ is finite,}\\
\text{\emph{conflict inheritance}:}&
\forall e_1 \conflict_E e_2,~\forall e_2 \leq_E e'_2,~e_1 \conflict_E
e'_2\,.
\end{array}
\]
\end{definition}

Event structures are one of the basic so-called ``truly concurrent''
settings for concurrency theory, representing the execution of
concurrent systems not via their possible chronological executions
under an arbitrary scheduler, but through
the explicit information about the causal dependence or independence of
computational events. The partial order $\leq_E$ represents causal
dependency, understood conjunctively: all dependencies of an event must
be met before it can occur. Likewise, the relation $\conflict_E$
indicates that two events cannot possibly occur together in a
consistent state.

There intuitions induce a natural definition for a notion of state of
an event structure:

\begin{definition}
A (finite) \textbf{configuration} on an event structure $E$ is a finite
subset $x \subseteq_f \ev{E}$ which is: \emph{down-closed} for
$\leq_E$; and \emph{consistent} in the sense that if $e_1, e_2 \in x$,
then $\neg (e_1 \conflict_E e_2)$.

We write $\conf{E}$ for the set of all configurations on $E$, partially
ordered by inclusion.
\end{definition}

A \textbf{game} is an event structure $A$
with a function $\pol_A : \ev{A} \to \{-, +\}$
assigning to every event a polarity, negative for Opponent and positive
for Player. 
For instance, the game representing
$\tbool$ is pictured in Figure \ref{fig:gbool}
read from top to bottom, displaying the Hasse diagram of the partial
order. First, Opponent initiates computation with an
initial question. Then, Player may respond with one of the available
values. They are in conflict with each other, which is indicated by the
wiggly line.

In an event structure $E$, the events of $E$ are atomic observable
computational events -- such as, as above, Opponent initiating
computation or a program returning a value. These individual events are
important operationally, but for many purposes we care more about the
configurations. Actually, it is easy to prove that an event structure
is determined by its generated set of configurations: if~$\conf{E} =
\conf{F}$, then $E = F$. If $(D, \leq)$ is
(isomorphic to) the partial order of configurations of an event
structure, then this event structure can be easily recovered from $D$
up to isomorphism.

\begin{example}\label{ex:ord_conf_bool}
The partial order of configurations of the game $\mathbf{B}$ is, from
top to bottom:
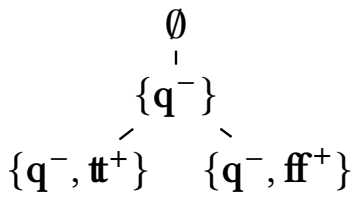
\[
\scalebox{.8}{$
\xymatrix@C=-10pt@R=2pt{
& \emptyset
	\ar@{-}[d]\\
&\{\mathbf{q}^-\}
	\ar@{-}[dl]
	\ar@{-}[dr]\\
\{\mathbf{q}^-, \ttrue^+\}&&
\{\mathbf{q}^-, \tfalse^+\}
}$}
\]
where the two maximal states match the points in
$\intr{\tbool}_{\Rel}$, but the intermediates above are new.
\end{example}

We introduce some constructions.
The \textbf{dual} $A^\perp$ of a game $A$ is 
obtained by keeping the same components, only swapping polarities.
The \textbf{simple parallel composition} $E \parallel F$ of event
structures is the disjoint union of events, with only inherited
causality and conflict -- from the definition, there is an obvious
isomorphism of partial orders $\conf{E \parallel F} \iso \conf{E}
\times \conf{F}$. This construction extends to games by setting the
polarities in $A \parallel B$ to be simply inherited from $A$ and $B$.
We can derive the \textbf{hom-game}
$A \vdash B := A^\perp \parallel B$, which will be the game for
strategies \emph{from $A$ to $B$}.

\subsubsection{Strategies as Event Structures.} In concurrent games,
strategies are \emph{also} event structures. However, a strategy on $A$
is not a substructure of $A$; rather it is a separate event structure
$\sigma$ together with a labeling map $\display : \sigma \to A$
explaining, for each computational event in $\sigma$, what
observable event in $A$ it corresponds to. This map must satisfy the
following conditions:

\begin{definition}
A \textbf{strategy} on game $A$ is an event structure $\sigma$ together
with $\display : \ev{\sigma} \to \ev{A}$ s.t.:
\[
\begin{array}{rl}
\text{\emph{valid:}} &
\text{for all $x \in \conf{\sigma}$, we have $\display x \in \conf{A}$;}\\
\text{\emph{locally injective:}} &
\text{for all $s_1, s_2 \in x \in \conf{\sigma}$, if $\display s_1 =
\display s_2$ then $s_1 = s_2$;}\\
\text{\emph{receptive:}} & 
\text{for all $x \in \conf{\sigma}$ and $\display x \vdash_A a^-$,
$\exists ! x \vdash_\sigma s$ such that $\display s = a^-$.}\\
\text{\emph{courteous:}} &
\text{for all $s_1 \imc_\sigma s_2$, if $\pol_A(\display s_1) = +$ or
$\pol_A(\display s_2) = -$ then $\display s_1 \imc_A \display s_2$.}
\end{array}
\]
where for $x \in \conf{E}$ and $e \in \ev{E}$, $x \vdash_E e$ means
that $e \not \in x$ but $x \cup \{e\} \in \conf{E}$; and $e_1 \imc_E
e_2$ means that $e_1 <_E e_2$ with no event strictly in between. We
write $\sigma : A$ for $\sigma$ a strategy on $A$.
\end{definition}

Conditions \emph{valid} and \emph{locally injective} amount to
$\display$ being a \textbf{map of event structures}
\cite{DBLP:conf/ac/Winskel86}. The other two ensure a
strategy affects only positive moves -- see \emph{e.g.}
\cite[Sections 3.1.1 and 3.1.2]{DBLP:journals/lmcs/CastellanCRW17}.

\begin{example}
\begin{figure}
\begin{minipage}{.25\linewidth}
\[
\xymatrix@C=0pt@R=10pt{
&\mathbf{q}^-  \ar@{.}[dl]
\ar@{.}[dr]\\
\ttrue^+\ar@{~}[rr]&&
\tfalse^+
}
\]
\caption{The game $\mathbf{B}$}
\label{fig:gbool}
\end{minipage}
\hfill
\begin{minipage}{.35\linewidth}
\[
\scalebox{.8}{$
\xymatrix@R=3pt@C=-2pt{
&\mathbf{B} \ar@{}[rrrr]|\vdash&&&&\mathbf{B}\\
&&&&&\mathbf{q}^-
\ar@{-|>}[dllll]\\
&\mathbf{q}^+  
\ar@{-|>}[dl]
\ar@{-|>}[dr]\\
\ttrue^-\ar@{.}@/^.1pc/[ur]
\ar@{~}[rr]
\ar@{-|>}[drrrr]&&
\tfalse^-
\ar@{.}@/_.1pc/[ul]
\ar@{-|>}[drrrr]\\
&&&&\ttrue^+
\ar@{.}@/^/[uuur]&&
\ttrue^+ \ar@{.}@/_/[uuul]
}$}
\]
\caption{A strategy from $\mathbf{B}$ to $\mathbf{B}$}
\label{fig:ex_strat}
\end{minipage}
\hfill
\begin{minipage}{.35\linewidth}
\[
\scalebox{.8}{$
\xymatrix@R=3pt@C=-2pt{
&\mathbf{B} &&\vdash&&\mathbf{B}\\
&&&&&\mathbf{q}^-
\ar@{-|>}[dllll]\\
&\mathbf{q}^+  
	\ar@{-|>}[dl]
	\ar@{-|>}[dr]\\
\ttrue^-\ar@{~}[rr]
	\ar@{.}@/^.1pc/[ur]
	\ar@{-|>}[drrrr]&&
\tfalse^-
	\ar@{.}@/_.1pc/[ul]
	\ar@{-|>}[drrrr]\\
&&&&\ttrue^+
	\ar@{.}@/^/[uuur]&&
\tfalse^+
	\ar@{.}@/_/[uuul]
}$}
\]
\caption{The copycat strategy on $\mathbf{B}$}
\label{fig:ex_cc}
\end{minipage}
\end{figure}
In Figure \ref{fig:ex_strat}, we represent a strategy $\sigma :
\mathbf{B} \vdash \mathbf{B}$ standing for $\ite{x}{\ttrue}{\ttrue}$.
The solid arrows show the diagram for $\sigma$ while the dashed lines
convey immediate causality in the game, and the display map is
expressed by labeling nodes with their image in $\mathbf{B} \vdash
\mathbf{B}$. 
\end{example}

There is a (bi-)category having games as objects, and strategies
$\sigma : A \vdash B$ as morphisms from $A$ to $B$. For any game $A$,
there is as identity a \textbf{copycat} strategy $\coc_A : A \vdash A$
forwarding each Opponent move to its mirror move on the other side --
we present $\coc_{\mathbf{B}}$ as an example in Figure \ref{fig:ex_cc}.

The structures
presented here are \emph{affine}, and do not deal with replication. In
all generality, concurrent games must also be equipped with a
notion of \emph{symmetry} to allow
interchangeable copies of the same move -- this shall be discussed
further in Section \ref{subsubsec:ess}. But modulo this, concurrent
games are a very expressive model, yielding truly concurrent models of
very expressive effectful languages including for instance higher-order
concurrent languages with shared state
\cite{DBLP:journals/lmcs/CastellanC24}. Concurrent strategies also record
non-deterministic branching, capturing (with appropriate elaborations)
the operational LTS of a non-deterministic PCF with effects up to weak
bisimulation \cite{DBLP:conf/fossacs/CastellanCHW18}.

The cost of this effectivity is that strategies are complex objects
with a loose connection with the original source code. Operations on
strategies -- and in particular composition -- are
rather complex, see \cite[Section
6.2]{DBLP:books/hal/Clairambault24}. Expressing this composition
directly on syntax seems difficult.

\subsubsection{Strategies as Spans.}\label{subsubsec:strat_as_spans}
A strategy $\sigma : A \vdash B$
from $A$ to $B$ has display map $\display^\sigma : \sigma \to A \vdash
B$, with action on configurations given by the monotone function
$\display^\sigma : \conf{\sigma} \to \conf{A \vdash B} \iso \conf{A}
\times \conf{B}$ which hence splits into two monotone functions
$\display^\sigma_A : \conf{\sigma} \to \conf{A}$ and $\display^\sigma_B
: \conf{\sigma} \to \conf{B}$, \emph{i.e.}
\[
\conf{A} \stackrel{\display^\sigma_A}{\ot} 
\conf{\sigma} 
\stackrel{\display^\sigma_B}{\to} \conf{B}
\]
a \textbf{span} in the category of partial orders and monotone
functions.
Spans are familiar objects in category theory. Composed by
pullback (Figure \ref{fig:comp_pb}) 
they form a (bi-)category analogous to $\Rel$. They may be used as a
generalized notion of relations which is \emph{proof-relevant} in the
sense that one does not merely record which elements are related, but
also retain possibly distinct \emph{witnesses} explaining why they are
related -- this helps, among other things, to capture non-deterministic
branching. 

However, this is not yet quite the right way to regard concurrent
strategies as spans, because the span $\conf{A} \ot \conf{\coc_A} \to
\conf{A}$ is not the identity span, which should have form $X \ot X \to
X$ where the ``legs'' of the span are identity maps. This mismatch
can be readily observed by inspecting the copycat strategy in Figure
\ref{fig:ex_cc}: indeed it has 6 configurations, whereas $\mathbf{B}$
only has 4. An analysis of this mismatch is that concurrent games (and
in particular, the copycat strategies) are \emph{asynchronous} whereas
the relational model is naturally \emph{synchronous}. Fortunately, this can
be patched with:

\begin{definition}
Let $\sigma : A$ be a strategy on $A$. A configuration $x \in
\conf{\sigma}$ is \textbf{$+$-covered} iff for all $s \in x$ maximal in
$x$, $\pol_A(\display^\sigma(s)) = +$. We write $\confp{\sigma}$ for
the set of $+$-covered configurations of $\sigma$.
\end{definition}

It turns out to follow from \emph{receptive} and \emph{courteous} that
strategies are entirely determined from their $+$-covered
configurations \cite[Corollary 7.2.13]{DBLP:books/hal/Clairambault24},
analogously to the observation in traditional game semantics that
strategies are determined by Player-ending plays. For a copycat
strategy $\coc_A$, its $+$-covered configurations $x \in \confp{\coc_A}$
are exactly those where every Opponent move has been forwarded to the
other side, so we must have $\display^{\coc_A}\,x = x_A \vdash x_A$,
entailing an order-isomorphism $\confp{\coc_A} \iso \conf{A}$ through
which the span $\conf{A} \ot \confp{\coc_A} \to \conf{A}$ is actually an
identity span.

\subsubsection{Composition of Strategies.} Unfortunately the above
ignores what is probably the most
conceptually important operation on strategies: the \emph{composition},
which takes a strategy $\sigma : A \vdash B$ and a strategy $\tau : B
\vdash C$ and makes them interact, yielding a strategy $\tau \odot
\sigma : A \vdash C$. Defining the composition of strategies
is the main technical hurdle in constructing concurrent games. It
relies on a combinatorial definition involving elaborate techniques
from true concurrency, see \emph{e.g.}
\cite{DBLP:journals/lmcs/CastellanCRW17}. In this paper we omit the
definition, mentioning instead the following universal property:

\begin{proposition}\label{prop:char_comp_plain}
Let $\sigma : A \vdash B$ and $\tau : B \vdash C$ be strategies.

Then there is a strategy $\tau \odot \sigma : A \vdash C$, unique up
to iso, such that there are order-isomorphisms:
\[
\begin{array}{rcrcl}
(- \odot -) 
&\!\!:\!\!&
\{(x^\tau, x^\sigma) \in \confp{\tau} \times \confp{\sigma} \mid
\text{causally compatible}\} 
&\!\!\simeq\!\!&
\confp{\tau \odot \sigma}
\end{array}
\]
compatible with display maps.
\end{proposition}

See \cite[Proposition 6.2.1]{DBLP:books/hal/Clairambault24}, where it
is also disambiguated what we mean by compatibility with display maps.
This is \emph{almost} the composition of spans, except for the
\emph{causal compatibility} side condition (whose details we also leave to
\cite{DBLP:books/hal/Clairambault24}) expressing that the causal
constraints brought by $\sigma$ and $\tau$ in synchronizing $x^\sigma$
and $x^\tau$ are not contradictory.

So composition of concurrent strategies is \emph{almost} span
composition -- provided we have done the combinatorial construction
needed to prove the proposition above -- but not quite, and the causal
compatibility condition seems hard to internalize in an intersection
type system.

\subsubsection{Negative Games.}\label{subsubsec:negative}
Though we shall not detail it, the
above yields a (bi-)category $\CG$ of games and strategies between
them. However, $\CG$ lacks most of the required structure for
denotational semantics; for instance it lacks
products. It is a bit easier to see why it lacks a terminal object.
Indeed, for any game $A$ and candidate $\top$ to be the terminal
object, a strategy $\sigma : A \vdash \top$ can ignore~$\top$ and play
arbitrarily on $A$. In game semantics, one recovers
the necessary structure by adding adequate \emph{polarity} requirements
on games and strategies: 

\begin{definition}
A game $A$ is \textbf{negative} if all its minimal events have negative
polarity. Likewise, a strategy $\sigma : A$ is negative if all
its minimal events are mapped via $\display^\sigma$ to events negative
in $A$.
\end{definition}

Negative games and strategies form a sub-(bi-)category $\CG^-$ of
$\CG$, in which the empty game $\top$ is now terminal. Indeed, a
strategy $\sigma : A \vdash \top$ is empty: a minimal move
would map to a negative move minimal in $A \vdash \top$. But since $A$
is negative, the minimal moves of $A \vdash \top$ are all positive.

$\CG^-$ is a symmetric monoidal closed category with finite products; it has the
adequate structure to interpret an affine version of PCF -- though we omit the
detailed interpretation for space reasons.

\section{Putting Affine Spans in Order}
\label{sec:aff_spans_ord}

We concluded Section \ref{subsubsec:recovering_time} by asking how
to recover time -- or partial stages of computation -- in the
relational model or in non-idempotent intersection type systems. We
then introduced concurrent games, which can do so, at the cost of the
simplicity and transparent connection to syntax. 

In this section we present the first original contributions of the
paper. Rather than massaging game
semantics to make them more like relational models, we massage
a relational model to make them more like game semantics, drawing
inspiration from the concurrent games model above.

\subsection{The Basic Idea} \label{subsec:basic_idea}

We mean to capture directly the spans of partial orders as
arising above from the concurrent games model.
For instance, we shall replace the
set $\intr{\tbool}_{\Rel} = \{\ttrue, \tfalse\}$ with a partial order,
drawn as a tree as in Figure \ref{fig:gbool}. This follows
Example \ref{ex:ord_conf_bool}, though drawn upside down.
There are now four elements: `$\bot$' stands for the non-initiated
computation, `$\wait$' for a computation started but where no
value has yet been received; and `$\ttrue$' and `$\tfalse$' for
the corresponding values of completed computations.

More precisely, we shall interpret types via the following objects.

\begin{definition}\label{def:rpo}
A \textbf{rooted poset (rpo)} is a poset $(A,
\leq_A)$ with a unique minimum $\bot_A$, the \textbf{root}.
\end{definition}

While the interpretation of ground types will yield trees (as in our
example above), in the general case we shall need non-tree-like partial
orders -- for instance on a tensor we may have $\bot \tensor \bot \leq
\wn \tensor \bot, \bot \tensor \wn \leq \wn \tensor \wn$ as the two
components can be evaluated independently.

We need to keep the root separate, because some constructions to come
will give it a special treatment. Those partial orders come with a
natural notion of morphism: a \textbf{morphism of rpos} is~$f : A \to
B$ a monotone function preserving the root, forming a category $\Rpo$.

\subsection{Spans} We shall interpret programs as 
\emph{spans} in $\Rpo$, \emph{i.e.} diagrams $A \ot S \to B$ in $\Rpo$.
By convention, we call $S$ the \textbf{head} of the span, and call
$\display^S_A : S \to A$ and $\display^S_B : S \to B$ the \textbf{legs}
of the span, or the \textbf{display maps}. More precisely, we look at
the following spans:  

\begin{definition}
A \textbf{negative span} from $A$ to $B$ is a diagram of the form
$A \stackrel{\display^S_A}{\ot} S \stackrel{\display^S_B}{\to} B$
satisfying
\[
\begin{array}{rl}
\text{\emph{negative}:} & 
\text{for all $s \in S$, if $\display^S_B(s) = \bot$, then $s =
\bot$.}\\
\end{array}
\]

We may write $S : A \profto B$ or just $A \ot S \to B$ to mean that $S$ is a
negative span from $A$ to $B$. 
\end{definition}

In the particular case where $A$ is a singleton, we shall talk abusively of a
\textbf{span on $B$}. 

\emph{Negativity} addresses the same phenomenon as in
game semantics (see Section \ref{subsubsec:negative}), which however appears
slightly differently. To
interpret programming languages our (bi)category needs some structure;
in particular we will need products. In $\Rel$, products are given by
the disjoint union. However, the disjoint union of two rpos
is no longer rooted!  We need a sum $A + B$ with a distinguished
$\bot$ which is not yet in $A$ or $B$. This can be obtained by
merging the two copies of $\bot$ in the disjoint union (detailed
later). But $A + B$ is no longer a
product, because in a span~$\Gamma \ot S \to A + B$, the elements of
$S$ mapped to the merged $\bot$ cannot be unambiguously assigned to $A$
and $B$, so the span does not readily decompose into $\Gamma \ot S_1 \to
A$ and $\Gamma \ot S_2 \to B$. Negativity
solves this by asking that non-bottom elements of $S$ cannot map to
$\bot$, and thus must pick a side. 

\begin{example}\label{ex:motivating_ex}
We show in Figure \ref{fig:ex_negspan} the interpretation of $\vdash \lambda
x^{\tbool}.\,\lambda y^{\tbool}.\,\ite{x}{y}\bot : \tbool \lin \tbool \lin
\tbool$, a variant of our example from Section \ref{subsubsec:recovering_time}.
On the right-hand side appears (part of)
the partial order interpreting $\tbool \lin \tbool \lin \tbool$. On the
left-hand side appears the partial order $S$; and the display map sends
each node to the corresponding node at the same level, in left-to-right
order. Notice that we skip states with respect to the
``game'' (\emph{e.g.} there is no node in $S$ sent to $\bot \lin \bot \lin
\wn$); this matches the restriction to $+$-covered
configurations explained in Section \ref{subsubsec:strat_as_spans}.
\begin{figure}
\begin{minipage}{.62\linewidth}%
\[
\scalebox{.8}{$
\xymatrix@R=-3pt@C=-5pt{
\bullet&&\bullet&&\qquad&
		\ttrue \lin \ttrue \lin \ttrue&&
		\ttrue \lin \tfalse \lin \tfalse\\
&&&&&		
		\ttrue \lin \ttrue \lin \wn
		\ar@{-}[u]&&
		\ttrue \lin \tfalse \lin \wn
		\ar@{-}[u]\\
&\bullet\ar@{-}[uul]
	\ar@{-}[uur]&&
\bullet	&&
		&\ttrue \lin \wn \lin \wn
		\ar@{-}[ul]
		\ar@{-}[ur]&&&&
		\tfalse \lin \wn \lin \wn\\
&&&&&
		&\ttrue \lin \bot \lin \wn 
		\ar@{-}[u]&&&&
		\tfalse \lin \bot \lin \wn
		\ar@{-}[u]\\
&&\bullet
	\ar@{-}[uul]
	\ar@{-}[uur]&&&
		&&&\wn \lin \bot \lin \wn
		\ar@{-}[ull]
		\ar@{-}[urr]\\
&&&&&
		&&&\bot \lin \bot \lin \wn
		\ar@{-}[u]\\
&&\bullet
	\ar@{-}[uu]&&&	
		&&&\bot \lin \bot \lin \bot
		\ar@{-}[u]\\\\
&& S && \ar@/_/[rrr]^{\display} &&&& \tbool \lin \tbool \lin \tbool
}$}
\]
\caption{Example negative span}%
\label{fig:ex_negspan}
\end{minipage}%
\hfill
\begin{minipage}{.38\linewidth}%
\[
\scalebox{.9}{$
\xymatrix@R=5pt@C=5pt{
&& T \odot S
        \ar[dl]
        \ar[dr]
        \pb{270}\\
&S      \ar[dl]
        \ar[dr]&&
T       \ar[dl]
        \ar[dr]\\
A&&B&&C
}$}
\]
\caption{Composition of spans}%
\label{fig:comp_pb}%
\end{minipage}%
\end{figure}

%
\end{example}

\subsection{The (Bi-)Category of Negative Spans.} 
\label{subsec:neg_spans}

We now build a bicategory $\Neg$ of negative spans, with objects the
rooted posets, and morphisms the negative spans $S : A \vdash B$.
The identities are spans $A \ot A \to A$, which are negative. 

\subsubsection{Composition.} Given
negative $A \ot S \to B$ and $B \ot T \to C$, their composition
is obtained as in Figure \ref{fig:comp_pb}, by
a pullback in $\Rpo$. We fix a chosen pullback
construction whose elements are pairs $(s, t)$ such that
$\display^S_B\,s = \display^T_B\,t$, ordered componentwise -- it is
easy to see that $T\odot S$ is negative.

\subsubsection{$2$-Cells.} Spans 
are compared by an appropriate notion of $2$-cell: a \textbf{$2$-cell}
from $A \ot S \to B$ to $A \ot S' \to B$ is a monotone $f : S \to S'$
such that the two triangles commute.

It is routine that this yields a bicategory $\Neg$, however
in this paper we focus on its $1$-dimensional structure. An
\textbf{isomorphism} between $S, S' : A \profto B$ is an invertible
$2$-cell $f : S \iso S'$. We write $S \iso S'$ for equivalence stating
the existence of an iso, and we regard $\Neg$ as a
\textbf{$\sim$-category}\footnote{Those are essentially Palmgren's
\emph{E-categories} \cite{DBLP:conf/types/Palmgren17} from
constructive type theory, or \v{C}ubrić and Dybjer's \emph{P-categories}
\cite{DBLP:journals/mscs/CubricDS98}.}
\cite{DBLP:books/hal/Clairambault24}: homsets form a setoid, and all operations
must respect the equivalence\footnote{With this, programs will be interpreted as
concrete spans, rather than equivalence relations if we were to use the
quotiented category.  Unlike with proper bicategorical structures, all
$1$-dimensional classical notions adapt transparently to $\sim$-categories.}. In
the sequel, we shall often omit the ``$\sim$-'' prefix and refer to plain
categorical notions, but the reader should keep in mind that we reason on
concrete representatives and that all operations on spans must respect the
equivalence. 

\subsubsection{Further ($\sim$-)Categorical Structure.}\label{subsubsec:further_cat_aff} First, $\Neg$ is
symmetric monoidal. The \textbf{tensor} $A \tensor B$ of rpos $A$ and $B$ is
simply the cartesian product $A \times B$ (by convention, its elements are
written~$a \tensor b \in A \tensor B$). The monoidal unit is the singleton rpo
$I$. For two spans $A_i \ot S_i \to B_i$ for $i = 1, 2$ we set
$A_1 \tensor A_2 \ot S_1 \tensor S_2 \to B_1 \tensor B_2$ in the obvious way via
the symmetric monoidal structure of $\Rpo$. This turns
$\tensor : \Neg^2 \to \Neg$ into a bifunctor. Additionally, an iso
$f : A \iso B$ in $\Rpo$ can be lifted to the span
$\lift{f} := \ispan{A}{\id_A}{A}{f}{B}$; this way we may
import from $\Rpo$ all the necessary structural isomorphisms. The coherence and
naturality conditions are straightforward. Additionally:

\begin{proposition}
$\Neg$ is a symmetric monoidal closed category with finite products.
\end{proposition}
\begin{proof}[Sketch]
The proof is elementary, we only give the important highlights.
First, it is an easy consequence of
negativity that for each $A$ there is (up to iso) exactly one span $A
\ot S \to I$, for singleton $S$. The \textbf{product} $A \with B$ of
rpos $A$ and $B$ has elements $\bot$, $\inj_l(a)$ for $a \in A$
non-bottom, or~$\inj_r(b)$ for $b \in B$ non-bottom, with the obvious
order; the pairing and projections are straightforward. 

The \textbf{linear arrow} $A \lin B$ is $A \times B$ restricted to
those $(a, b) \in A \times B$ such that $b = \bot$ implies $a =
\bot$ -- by convention we write its elements as $a \lin b$ for $a \in
A$ and $b \in B$, as in Figure \ref{fig:ex_negspan}. There is an
obvious bijection
$\Lambda : \Neg[\Gamma \tensor A, B] \bij \Neg[\Gamma, A \lin B]$
compatible with the equivalence,
leaving the head unchanged and reassigning display maps in the obvious
way; this defines a linear closure. 
\end{proof}

\subsubsection{Interpretation of Affine PCF.} Both $\CG^-$ and $\Neg$ support an
interpretation of Affine PCF; which we could show to coincide in the same sense
as in the forthcoming Theorem \ref{thm:main1}. We omit that by lack of space,
and instead go on introducing the structure demanded by replication.

\section{Ordered Thin Spans}
\label{sec:ordered_thin_spans}

Unfortunately, $\Neg$ does not seem to support an exponential in the sense of
models of linear logic. Indeed, the exponential in $\Rel$, based on finite
multisets, does not lift to a functor on spans as it does not preserve
pullbacks. To address that, we must replace the \emph{set} of finite multisets
with a \emph{groupoid} (that is, a category with invertible morphisms) of lists
and permutations -- move to a \emph{categorified} relational model such as
generalized species of structure~\cite{fiore2008cartesian}, template
games~\cite{DBLP:conf/lics/Mellies19} of thin
spans~\cite{DBLP:conf/lics/ClairambaultF23}. In other words, we must accommodate
\emph{symmetry} into the ordered spans of Section~\ref{sec:aff_spans_ord}.

\subsection{Ordered Groupoids}

Before extending spans with symmetry, we recall the basics of
concurrent games with symmetry.

\subsubsection{Concurrent Games with Symmetry.}\label{subsubsec:ess} Intuitively, $\oc A$
amounts to infinitely many copies of $A$, which can be captured as
$\ev{\oc A} = \N \times \ev{A}$. This means that events of $\oc A$ are pairs
$(n, a)$ where $a \in \ev{A}$ and $n$ is a natural number called a \emph{copy
  index}. But copy indices are only here to provide separate addressing space:
the laws of linear logic demand that nothing can fundamentally depend on the
value of these copy indices. They should be interchangeable. To express that
interchangeability in concurrent games, one must move from \emph{event
  structures} to \emph{event structures with symmetry}
\cite{DBLP:journals/entcs/Winskel07}.

\begin{definition}\label{def:isofam}%
An \textbf{isomorphism family} on event structure $E$ is a set
$\tilde{E}$ of
bijections between configurations of $E$, forming a groupoid and such
that for all $\theta : x \bij y \in \tilde{E}$:
\[
\begin{array}{rl} 
\text{\emph{restriction:}}&
\text{if $x \supseteq x' \in \conf{E}$, there is a (necessarily) unique
$\theta \supseteq \theta' \in \tilde{E}$ s.t. $\theta' : x' \bij
y'$.}\\ 
\text{\emph{extension:}}&\text{if $x \subseteq x' \in \conf{E}$, there
is a (not necessarily unique) $\theta \subseteq \theta' \in \tilde{E}$
s.t. $\theta' : x' \bij y'$.} 
\end{array}
\]
\end{definition}

An \textbf{event structure with symmetry (\emph{ess})} is a pair $(E,
\tilde{E})$.
We call the elements of $\tilde{E}$ as \textbf{symmetries}; we
write $\theta : x \sym_E y$ for $\theta : x \bij y$ is in
$\tilde{E}$. This induces an equivalence $\sym_E$ on
configurations which the conditions \emph{restriction} and
\emph{extension} make a history-preserving bisimulation.
An event structure $E$ can be regarded as a discrete ess with only
identity symmetries, but the \emph{exponential} $\oc E$ is no longer
discrete: its events $\N \times \ev{E}$ with 
causality and conflict inherited componentwise, and its symmetries are
those induced by a permutation on $\N$ (see \emph{e.g.}
\cite{cg2} for a precise definition).

In concurrent games with symmetry, both games and strategies are now
equipped with symmetry. The display map of
$\sigma : A$ must \textbf{preserve symmetry}, \emph{i.e.} for
all $\theta \in \tilde{\sigma}$, we have
\begin{eqnarray}
\display^\sigma\,\theta &=& \{(\display^\sigma s_1, \display^\sigma s_2)
\mid (s_1, s_2) \in \theta\} \in \tilde{A}\,.
\end{eqnarray}

One then revisits the construction of concurrent games specifying,
for each construction, how it acts on symmetries. Altogether, this
gives us a $\sim$-category $\TCG^-$ extending $\CG^-$ with symmetry,
and forming a model of linear logic (a \emph{relative Seely category}
\cite[Definition 8.2.1]{DBLP:books/hal/Clairambault24}) whose Kleisli category is
cartesian closed. 
For lack of space, we leave the details out of scope of
this paper.

If $E$ is an event structure with symmetry, then $\conf{E}$ has two
structures: configurations still form a rooted poset.
But symmetries also turn $\conf{E}$ into a
groupoid, and symmetries themselves are partially ordered by inclusion.
Additionally, these two structures interact via conditions
\emph{restriction} and \emph{extension}. It is this situation that we
wish to capture with the notion of an \emph{ordered
groupoid}.

\subsubsection{Ordered Groupoids.}\label{subsubsec:ordered_grp} Following the example of ess,
ordered groupoids are groupoids with two poset structures: one $\oleq$ on
objects, and one $\mleq$ on morphisms, behaving compatibly.

\begin{definition}\label{def:ord_grp}
An \textbf{ordered groupoid} is a groupoid $G$ together with:
\emph{(1)} a partial order $\oleq$ on objects of $G$; \emph{(2)} a
partial order $\mleq$ on morphisms of $G$, satisfying the compatibility
conditions:
\[
\begin{array}{rl}
\text{\emph{tile coherence:}} &
\text{if $\varphi \mleq \varphi'$ with $\varphi : x \to y$ and
$\varphi' : x' \to y'$, then $x \oleq x'$ and $y \oleq y'$,}\\
\text{\emph{identity:}} &
\text{for all $x \oleq y$, we have $\id_x \mleq \id_y$,}\\
\text{\emph{horizontal composition:}} &
\text{if $\varphi \mleq \varphi'$ and $\psi \mleq \psi'$, then $\psi
\circ \varphi \mleq \psi' \circ \varphi'$,}\\
\text{\emph{inverse:}} & \text{if $\varphi \mleq \psi$, then $\finv\varphi \mleq \finv\psi$}
\end{array}
\]
where condition \emph{horizontal composition} applies whenever it typechecks.
\end{definition}

If $E$ is an ess, then $\conf{E}$ is an ordered groupoid.
So by analogy, we often call \emph{symmetries} the morphisms of an
ordered groupoid. We use metavariables $x, y, z \dots$ to range
over objects of ordered groupoids; metavariables $\varphi, \psi, \dots$
to range over symmetries; and write $\varphi : x
\sym_G y$ when $\varphi \in G[x, y]$.

\paragraph{Remark.} An ordered groupoid $G$ induces a double category with
objects those of $G$, vertical category given by the partial order $(G, \oleq)$,
horizontal morphisms the symmetries, and squares as in Figure \ref{fig:dbcat}
\begin{figure}
\begin{minipage}{.43\linewidth}
\[
\xymatrix@R=15pt{
x       \ar[r]^{\varphi}
        \ar@{<--}[d]
        \ar@{}[dr]|\vleq&
y       \ar@{<--}[d]\\
x'      \ar[r]_{\varphi'}&
y'
}
\quad
\raisebox{-15pt}{$
\left(
\raisebox{10pt}{$
\xymatrix@C=5pt@R=15pt{
x       \ar[rr]^{\varphi}&&
y\\
&x'     \ar@{-->}[ul]
        \ar@{-->}[ur]
        \ar@{}[u]|\vleq
}$}
\text{
if $\varphi' = \id_{x'}$}
\right)$}
\]
\caption{Double categorical tiles}
\label{fig:dbcat}
\end{minipage}
\hfill
\begin{minipage}{.25\linewidth}
\[
\xymatrix@R=20pt{
f y     \ar[r]^{\alpha_y}
        \ar@{<--}[d]
        \ar@{}[dr]|\vleq&
g y     \ar@{<--}[d]\\
f x     \ar[r]_{\alpha_x}&
g x
}
\]
\caption{Coherence}
\label{fig:nat_coh}
\end{minipage}
\hfill
\begin{minipage}{.3\linewidth}
\[
\xymatrix@R=3pt@C=0pt{
&&S
        \ar[dll]
        \ar[dd]|f
        \ar[drr]\\
A&\hspace{10pt}f^A \Downarrow &&\Downarrow f^B\hspace{10pt}&B\\
&&T     \ar[ull]
        \ar[urr]
}
\]
\caption{Weak $2$-cells}
\label{fig:weaktc}
\end{minipage}
\end{figure}
-- note that when the bottom morphism is an identity, we may draw these squares
as triangles as on the right-hand side of Figure \ref{fig:dbcat}. Vertical
composition is by transitivity of $\mleq$, and horizontal composition by the
condition of Definition \ref{def:ord_grp} with the same name.

\subsubsection{The $2$-Category of Ordered Groupoids.} Ordered groupoids have
accompanying notions of functor and natural transformations. A functor
$f : G \to H$ between ordered groupoids is \textbf{monotone} if it is monotone
with respect to both $\oleq$ and $\mleq$. A natural transformation
$\alpha : f \Rightarrow g : G \to H$ between monotone functors is
\textbf{coherent} if for all $x \oleq_G y$, we have $\alpha_x \mleq_H \alpha_y$,
illustrated in Figure~\ref{fig:nat_coh}. Ordered groupoids, monotone functors
and coherent natural transformations form a (strict) $2$\nbd-ca\-te\-gory $\OGrp$, that
we aim to set as a basis for categorical spans. Our idea is to compose spans as
($1$-categorical) pullbacks, and thus we shall make use of the following fact:

\begin{proposition}
The category $\OGrp$ has all finite limits\footnote{Actually it has all
small limits as it is locally finitely presentable, but we shall
refer to the explicit construction of pullbacks.}.
\end{proposition}
\begin{proof}
The trivial groupoid with one object is terminal. For
pullbacks consider 
$G \stackrel{f}{\to} I \stackrel{g}{\ot} H$ a cospan diagram in $\OGrp$. We construct its pullback as follows. The groupoid $P$ has
objects all pairs $(x, y)$ with $x \in G, y \in H$ such that $f x = g
y$, and symmetries those $(\varphi, \psi)$ such that $f \varphi = g
\psi$ with the obvious identities and composition. We set $(x, y)
\oleq_P (x', y')$ iff $x\oleq_G x'$ and $y \oleq_H y'$; and~$(\varphi,
\psi) \mleq_P (\varphi', \psi')$ iff $\varphi \mleq_G \varphi'$ and
$\psi \mleq_H \psi'$. It is routine that this forms a pullback.
\end{proof}

We will need additional assumptions so that $1$-categorical
pullbacks also respect the $2$-dimen\-sional structure. The corresponding
development, adapted from thin spans
\cite{DBLP:conf/lics/ClairambaultF23}, will be presented later on, in
Section \ref{subsec:reminder_thin} and thereafter. But before we get
into that, we must address another deficiency of ordered groupoids:
they lack additional consistency assumptions between the two order
structures.

\subsubsection{Extension and Restriction.}\label{subsubsec:ext_rest} Ordered
groupoids were motivated by event structures with symmetry, but lack the
two axioms \emph{restriction} and \emph{extension} from Definition
\ref{def:isofam}, which we import:

\begin{definition}
Let $G$ be an ordered groupoid. We define conditions:
\[
\begin{array}{rl}
\text{\emph{restriction:}} &
\text{for all $\varphi : x \sym_G y$ and $x' \oleq_G x$, there is a
unique $\varphi' : x' \sym_G y'$ s.t. $\varphi' \mleq_G \varphi$.}\\
\text{\emph{extension:}} &
\text{for all $\varphi : x \sym_G y$ and $x \oleq_G x'$, there is
$\varphi' : x' \sym_G y'$ such that $\varphi \mleq_G \varphi'$.}
\end{array}
\]
\end{definition}

A \textbf{r-groupoid} (resp. \textbf{re-groupoid}) is an ordered
groupoid satisfying \emph{restriction} (resp. \emph{restriction} and
\emph{extension}). Those form a $2$-category $\RGrp$ (resp. $\ERGrp$)
with the definition of functors and natural transformations unchanged
with respect to $\OGrp$.
It is easy to see that $\RGrp$ still has finite limits. Indeed, one can
observe that the proposed pullback satisfies the restriction property,
with the restriction computed componentwise -- if $(\varphi, \psi) :
(x, y) \sym_P (u,v)$ with $(x', y') \oleq_P (x, y)$, then considering
$\varphi' : x' \sym_G u'$ and $\psi' : y' \sym_H v'$, we must have $f
\varphi' = g \psi'$ by the uniqueness clause of the restriction
property in $I$. Unfortunately, there is no reason why the
pullback in $\OGrp$ would similarly inherit the extension property,
which has no corresponding uniqueness clause. Fortunately, it will turn
out that there are enough pullbacks for the composition of spans once
we mix the above with the mechanism of \emph{thin spans} from
\cite{DBLP:conf/lics/ClairambaultF23}, which we must recall now.

\paragraph{Remark.} It turns out that \emph{extension} is
not used for the main results of
the paper. We still require it because \emph{(1)} once the technical set-up
for ordered spans is in place, its preservation comes for free;
\emph{(2)} it is desirable so that symmetry has the expected meaning,
and in particular is a bisimulation.

Another consequence of \emph{restriction} is that one may form a
derived category with morphisms pairs $(\varphi : x \sym_G x', x'
\oleq_G y)$ composed in the obvious way. We do not use this
construction here, but it seems important and may play a role
in the connection with Melliès's \emph{template games}
\cite{DBLP:journals/pacmpl/Mellies19}.

\subsection{Reminder on Thin Spans}
\label{subsec:reminder_thin}

We temporarily halt the construction of ordered thin spans
and recall another central ingredient, the
bicategory of thin spans of groupoids introduced in
\cite{DBLP:conf/lics/ClairambaultF23}. In that work, the starting point
was the bicategory of spans of groupoids, having (small) groupoids as
objects, as morphisms the spans
$\ispan{A}{\smash{\display^S_A}}{S}{\smash{\display^S_B}}{B}$
in $\Grp$, and as $2$-cells from $A \ot S \to B$ to $A \ot T \to B$ the
functors $f : S \to T$ making the two triangles commute.
Although appealingly simple, this bicategory is limited because its
$2$-cells are not permissive enough for the laws of linear logic: one
would wish to allow weaker $2$-cells as in Figure \ref{fig:weaktc}
\emph{i.e.} where the triangles commute only up to natural iso.

\subsubsection{Bipullbacks.} However, the universal property of $1$-categorical
pullbacks does \emph{not} ensure that the notion of isomorphism of spans induced
by weak $2$-cells is preserved by composition; for that we need a suitable
\emph{$2$-categorical} notion of pullbacks, such as \emph{bipullbacks}:

\begin{figure}
\begin{minipage}{.2\linewidth}
\[
\xymatrix@R=5pt@C=10pt{
&P      \ar[dl]_l
        \ar[dr]^r\\
S       \ar[dr]_u&
\stackrel{\mu}{\Rightarrow}&
T       \ar[dl]^v\\
&B
}
\]
\caption{A bipullback}
\label{fig:diag1}
\end{minipage}
\hfill
\begin{minipage}{.29\linewidth}
\[
\xymatrix@R=8pt@C=10pt{
&X      \ar[dl]_{l'}
        \ar[dr]^{r'}\\
S       \ar[dr]_u&
\stackrel{\nu}{\Rightarrow}&
T       \ar[dl]^v\\
&B
}
\]
\caption{Alternative square}
\label{fig:diag2}
\end{minipage}
\begin{minipage}{.46\linewidth}
\[
\xymatrix@R=5pt@C=20pt{
& X     \ar[d]^h
        \ar@/^/[ddr]^{r'}
        \ar@/_/[ddl]_{l'}
        \ar@{}[ddr]|{\stackrel{\beta}{\Rightarrow}}\\
& P     \ar[dl]|{l}
        \ar[dr]|{r}\\
S       \ar[dr]_{u}
        \ar@{}[uur]|{\stackrel{\alpha}{\Rightarrow}}
        \ar@{}[rr]|{\stackrel{\mu}{\Rightarrow}}&&
T       \ar[dl]^{v}\\
&B
}
\quad \raisebox{-33pt}{$=$} \quad
\raisebox{-6pt}{$
\xymatrix@R=5pt@C=20pt{
& X 
        \ar@/^/[ddr]^{r'}
        \ar@/_/[ddl]_{l'}
\\
&   
\\
S       \ar[dr]_{u}
        \ar@{}[rr]|{\stackrel{\nu}{\Rightarrow}}&&
T       \ar[dl]^{v}\\
&B
}$}
\]
\vspace{-15pt}
\caption{Bipullback condition}
\label{fig:bp_cond}
\end{minipage}
\end{figure}

\begin{definition}
 In a $2$-category $\C$, a \textbf{bipullback} of the cospan $S
\stackrel{u}{\to} B \stackrel{v}{\ot} T$ is a square commuting up to an
invertible $2$-cell as in Fig. \ref{fig:diag1}, \emph{s.t.} for any
square as in Fig. \ref{fig:diag2},
there are $h : X \to P, \alpha, \beta$ satisfying the condition
of Figure \ref{fig:bp_cond}
and where additionally, $h, \alpha, \beta$ are unique up to unique
$2$-cell.
\end{definition}

To obtain a sufficiently expressive bicategory of categorical spans,
one must ensure that composition satisfies such a $2$-categorical
universal property. This can be achieved in several ways; for instance
in homotopy template games \cite{DBLP:conf/lics/Mellies19}, Melliès
exploits that if spans are isofibrations, then the pullback is a
bipullback. 
In thin spans \cite{DBLP:conf/lics/ClairambaultF23}, the
authors draw inspiration from thin concurrent games
\cite{cg2,DBLP:books/hal/Clairambault24} in which the composition of
strategies -- which may be presented as spans -- satisfies a
bipullback-like property \emph{without} requiring strategies to be
isofibrations. Instead, a combinatorial argument shows that the
composition of strategies always satisfies the \emph{reindexing
property}:

\begin{definition}\label{def:reindexation}
A cospan $S \stackrel{u}{\to} B \stackrel{v}{\ot} T$ in $\Grp$
has the \textbf{reindexation property} iff for all $s\in S$ and~$t \in T$, for all $\theta : u s \sym_B v t$, there are $\varphi : s
\sym_S s'$ and $\psi : t' \sym_T t$ such that $u s' = v s'$ and~$\theta
= v \psi \circ u \varphi$.
\end{definition}

Indeed, it is easy to see that the pullback of a cospan $S
\stackrel{u}{\to} B \stackrel{b}{\ot} T$ in $\Grp$ is a bipullback iff it
has the reindexation property. The first idea of thin spans is to
build an \emph{orthogonality} relation for functors into $B$ (for each
$B$) by setting $u \perp v$ iff the corresponding cospan has the
reindexation property; and then by the familiar biorthogonality
construction \cite{DBLP:journals/tcs/HylandS03} choreograph a derived
(bi)category where composition pullbacks only involve orthogonal
functors; and hence have the bipullback property.

\subsubsection{The Polarized Reindexation Property.} But the
uniqueness clause for $h$ guaranteed by bipullbacks is only up to
iso, which is too lax. The second idea in thin spans ensures a
canonical choice for $h$ by importing a second idea from thin
concurrent games: the polarized symmetries. 

\begin{definition}\label{def:pol_gr}
A \textbf{polarized groupoid} is a groupoid $A$ with wide
sub-groupoids $A_-, A_+$.
\end{definition}

Intuitively, the morphisms in $A_-$ are those induced by exchanges
between Opponent moves, while the morphisms in $A_+$ are those induced
by permutations between Player moves. The \textbf{dual}~$A^\perp$ of a
polarized groupoid $A$ simply exchanges $A_-$ and $A_+$.

%
In the presence of polarized symmetries, the reindexation property can
then be refined:

\begin{definition}\label{def:def_pol_rdx_prop}
Consider $A, B, C$ polarized groupoids.
Two spans
$A^\perp \stackrel{\display^S_A}{\ot} S \stackrel{\display^S_B}{\to} B$ and
$B^\perp \stackrel{\display^T_B}{\ot} T \stackrel{\display^T_C}{\to} C$ (in
$\Grp$) have the \textbf{polarized reindexation property} iff for all
$s \in S, t \in T$ and $\theta : \display^S_B s \sym_B \display^T_B t$, there
are \emph{unique}
$s' \in S, t' \in T, \varphi : s \sym_S s', \psi : t' \sym_T t$ \emph{s.t.}
$\display^S_B(s') = \display^T_B(t')$,
$\theta = \display^T_B \psi \circ \display^S_B \varphi$, $\display^S_A \varphi$
negative and $\display^T_C \psi$ positive. In that case, we write
$(\varphi, s', t', \psi) = t \odot_\theta s$.
\end{definition}

We call $s, t$ and $\theta$ a
\textbf{reindexing problem}, and $(\varphi, s', t', \psi)$ its
\textbf{polarized solution}.

This refines Definition \ref{def:reindexation} by making $s', t',
\varphi, \psi$ \emph{unique}, given the additional assumption that
$\display^S_A \varphi$ is negative and $\display^T_C \psi$ is positive.
The former amounts to $\display^S_{A^\perp} \varphi$ positive, so
overall this amounts to only considering those solutions to the
reindexation problem such that the external environment does not
introduce new permutations. Again, in
\cite{DBLP:conf/lics/ClairambaultF23} the bicategory $\Thin$ is
constructed by biorthogonality in such a way that the composition
pullback of composable spans always enjoys the polarized reindexation
property. This induces a canonical choice for the horizontal
composition of $2$-cells, which is shown to validate the coherence laws
of a bicategory. 

\subsubsection{The Bicategory of Thin Spans.} We omit the full
definition of $\Thin$, as we shall only use a few
properties that we introduce now. The reader can find details in
\cite{DBLP:conf/lics/ClairambaultF23}.
$\Thin$ has objects \textbf{thin groupoids}. Those are
polarized groupoids $(A, A_-, A_+)$ together with additional data $D_A$
obtained by the biorthogonality construction, that we shall leave
encapsulated. The morphisms of $\Thin$ are \textbf{thin spans},
\emph{i.e.} spans
$A \ot S \to B$
in $\Grp$ satisfying a property (left encapsulated) with respect
to~$D_A, D_B$. The identity is the identity span $A \ot A \to
A$. The $2$-cells of $\Thin$ are
weak span morphisms (see Figure \ref{fig:weaktc})
that are \textbf{positive}, \emph{i.e.} $f^A$ is negative (\emph{i.e.}
in $A_-$ pointwise) and $f^B$ is positive.

\subsubsection{The Seely $\sim$-Category of Thin Spans.}\label{subsubsec:seely_thin} As before we regard $\Thin$ as a $\sim$-category with thin groupoids,
thin spans, and the existence of a positive weak isomorphism as equivalence
relation. For thin spans $S, S'$ we write $S \sim S'$ if $S$ and $S'$ are
positively isomorphic, and $S \iso S'$ if they are related by a \textbf{strong}
isomorphism $f$, \emph{i.e.} such that the natural isomorphisms $f^A$ and $f^B$
are identities. As a $\sim$-category, $\Thin$ has the structure of a Seely
$\sim$-category which we present here\footnote{We omit again the additional data
  $D_A$ pertaining to biorthogonality, which can be found in
  \cite{DBLP:conf/lics/ClairambaultF23}.}.

The \textbf{tensor} $A \tensor B$ of two thin groupoids is $(A \times
B, A_- \times B_-, A_+ \times B_+)$. Given thin spans $A_1 \ot
S_1 \to B_1$ and $A_2 \ot S_2 \to B_2$, their tensor is defined
as
$A_1 \times A_2 \ot S_1 \times S_2 \to B_1 \times B_2$
with the obvious display maps. This induces a symmetric monoidal
structure by adjoining the obvious structural maps.
The \textbf{linear arrow} $A\lin B$ has
polarized groupoid $(A \times B, A_+ \times B_-, A_- \times B_+)$. The
\textbf{evaluation} is the span
$(A \lin B) \tensor A \ot A \times B \to B$
with obvious display maps, and the \textbf{currying} bijection
$\Lambda : \Thin[\Gamma \tensor A, B] \bij \Thin[\Gamma, A \lin B]$
only reassign display maps, leaving the head of the span unchanged. The
\textbf{product} $A\with B$ has polarized groupoid $(A + B, A_- + B_-,
A_+ + B_+)$, the projections are $A \with B \ot A \to A$ and
$A \with B \ot B \to B$ and
the \textbf{pairing} of $\Gamma \ot S \to A$ and $\Gamma
\ot T \to B$ is $\Gamma \ot S + T \to A \with B$ with the obvious
display map.
A key ingredient in $\Thin$ is the exponential:

\begin{definition}\label{def:exp}
If $G$ is a groupoid, the groupoid $\Fam(G)$ has: \emph{objects}, those
families $(x_i)_{i\in I}$ where~$I \subseteq_f \N$, and for all $i \in
I$, $x_i \in G$; \emph{morphisms} from $(x_j)_{j\in J}$ to $(y_i)_{i\in
I}$, those pairs $(\pi, (f_i)_{i\in I})$, written~$(f_i)_{i\in I}^\pi$,
such that $\pi : I \bij J$ and for all $i \in I$, $f_i : x_{\pi(i)} \to
y_{i}$ in $G$.
\end{definition}

The functorial action of $\Fam$ sends $A \ot S \to B$ to
$\Fam(A) \ot \Fam(S) \to \Fam(B)$, and this yields a $\sim$-functor
$\oc = \Fam : \Thin \to \Thin$.
To turn $\Fam$ into a $\sim$-comonad on $\Thin$, we need 
additional notations. Fix bijections $\pair{-, -} : \N
\times \N \bij \N$, and $[-] : \N + \N \bij \N$. Given $I
\subseteq_f \N$ and~$J_i \subseteq_f \N$ for all $i \in I$, write
$\Sigma_{i\in I} J_i$ for the set of all $\pair{i, j}$ such that $i \in
I$ and $j \in J_i$. We have
\[
\oc A \stackrel{\eta_A}{\ot} A \stackrel{\id_A}{\to} A
\qquad\qquad
\oc A \stackrel{\mu_A}{\ot} \oc \oc A \stackrel{\id_{\oc \oc
A}}{\to} \oc \oc A
\]
spans for \emph{dereliction} and \emph{digging}
where $\eta_A(a) = (a)_{\{0\}}$ and $\mu_A(((a_{i,j})_{j\in
J_i})_{i\in I}) = (a_{i, j})_{\pair{i,j} \in \Sigma_{i\in I} J_i}$ with
obvious action on morphisms. To make this a Seely category
\cite{panorama} we also need the spans
\[
\oc (A \with B) \ot \oc A \times \oc B \to \oc A \tensor \oc B
\qquad
\oc A \tensor \oc B \ot \oc (A + B) \to \oc (A \with B)
\]
for the so-called \emph{Seely isomorphisms}
whose left legs are respectively given by
$s_{A, B}((a_i)_{i\in I},
(b_j)_{j\in J}) = (c_k)_{k\in [I+J]}$ defined in the obvious way,
and $\bar{s}_{A, B}$ sends $(c_k)_{k\in K}$ to $((a_i)_{i\in I},
(b_j)_{j\in J})$ where $I$ is the subset of $K$ where $c_k$ is in $A$,
and likewise for $J$, $c_{i} = a_i$ and $c_{j} =
b_j$. Altogether, we have:

\begin{theorem}\label{thm:thin_seely}
This data makes $\Thin$ a Seely $\sim$-category, so $\Kl{\oc}(\Thin)$
is cartesian closed.
\end{theorem}

\subsection{The Bicategory of Ordered Thin Spans}
We resume the
discussion left in Section \ref{subsubsec:ext_rest}, providing 
the necessary pullbacks of re-groupoids.

\subsubsection{The Monotone Reindexation Property.} The issue was that a
cospan $S \stackrel{u}{\to} B \stackrel{v}{\ot} T$ of re-groupoids may
in general not satisfy \emph{extension}. Indeed, consider a symmetry
$(\varphi, \psi) : (s_1, t_1) \sym_P (s_2, t_2)$ in the pullback $P$
with an extension $(s_1, t_1) \oleq_P (s'_1, t'_1)$, \emph{i.e.} $s_1
\oleq_S s'_1$ and $t_1 \oleq_T t'_1$. Applying \emph{extension}
separately on $\varphi$ and $\psi$, we get $\varphi \mleq \varphi' :
s'_1 \sym_S s'_2$ and $\psi \mleq \psi' : t'_1 \sym_T
t'_2$,
but there is no reason in general why we would have $u \varphi' = v \psi'$!
However, we now recognize here a reindexation problem analogous to Definition
\ref{def:reindexation}; solving it yields $\varphi''$ and $\psi''$ that do match in $B$.
But now they may not be extensions of $\varphi$ and $\psi$! We need a
reindexing with 
%
%
a good interplay with the order.
This suggests a sufficient condition
to ensure that the pullback of re-groupoids is an re-groupoid:

\begin{definition}\label{def:mon_reindexation}
Let $S \stackrel{u}{\to} B \stackrel{v}{\ot} T$ be a cospan in $\Grp$.

It satisfies the \textbf{monotone reindexation property (mrp)} iff for all
$s\in S$ and $t \in T$ with $u s = v t = b$, for all $s \oleq_S s'$ and $t
\oleq_T t'$, and for all $\theta : u s' \sym_B v t'$ such that $\id_b
\mleq_B \theta$, then there are $\varphi : s' \sym_S s''$ and $\psi :
t'' \sym_T t'$ such that $u s'' = v t''$ and $v \psi \circ u \varphi =
\theta$, where $\id_s \mleq_S \varphi$ and $\id_t \mleq_T
\psi$.
\end{definition}

\begin{figure}
\begin{minipage}{.58\linewidth}%
\[
\scalebox{.8}{$
\raisebox{-38pt}{$
\xymatrix@R=10pt@C=10pt{
s'      \ar@{.>}[rr]^{\varphi}&&
s''\\
&s      \ar@{-->}[ul]
        \ar@{-->}[ur]
        \ar@{}[u]|{\rotatebox{90}{$\sqsubseteq$}}
}$}
\qquad
\xymatrix@R=10pt@C=10pt{
&u s'' = v t''\\
u s'    \ar[rr]^{\theta}
        \ar@{.>}[ur]^{u \varphi}&&
v t'    \ar@{.>}[ul]_{v \psi}\\
&u s = v t
        \ar@{-->}[ul]
        \ar@{-->}[ur]
        \ar@{}[u]|{\rotatebox{90}{$\sqsubseteq$}}
}
\qquad
\raisebox{-38pt}{$
\xymatrix@R=10pt@C=10pt{
t''     \ar@{.>}[rr]^{\psi}&&
t'\\
&t      \ar@{-->}[ul]
        \ar@{-->}[ur]
        \ar@{}[u]|{\rotatebox{90}{$\sqsubseteq$}}
}$}$}
\]
\caption{The monotone reindexation property}%
\label{fig:mon_reindex}%
\end{minipage}%
\hfill
\begin{minipage}{.2\linewidth}%
\[
\xymatrix@R=6pt@C=-2pt{
~\\
\ttrue&&\tfalse\\
&\wait  \ar@{-}[ul]
        \ar@{-}[ur]\\
&\bot   \ar@{-}[u]
}
\]
\caption{$\gbool$}
\label{fig:gbool2}
\end{minipage}
\hfill
\begin{minipage}{.2\linewidth}%
\[
\xymatrix@R=4pt@C=-2pt{
~\\
0 && 1 && 2 && \dots\\
&& \wait\ar@{-}[ull]
        \ar@{-}[u]
        \ar@{-}[urr]
        \ar@{-}[urrrr]\\
&&\bot  \ar@{-}[u]
}
\]
\caption{$\gnat$}
\label{fig:gnat}%
\end{minipage}%
\end{figure}

We represent the situation in Figure \ref{fig:mon_reindex}. This is
like the reindexation property, but with a further compatibility
hypothesis regarding the partial orders: intuitively, the reindexation
must keep unchanged the ``old'' parts of the state, that are already
properly synchronized.
As expected:

\begin{proposition}\label{prop:mon_rdx_suff}
If a cospan $S \stackrel{u}{\to} B \stackrel{v}{\ot} T$ in $\ERGrp$ has
the mrp, its pullback satisfies \emph{extension}.
\end{proposition}
%

See Appendix \ref{subsec:ext_mrp} for the proof.
The next step is to observe that the composition of thin
ordered spans guarantees the monotone -- not just plain --
reindexation property.
Fortunately there is no need to rework $\Thin$: the mrp follows
automatically from mixing the ordered and thin structures.  

\subsubsection{Ordered Thin Groupoids and Spans.} A \textbf{thin ordered groupoid} is a thin groupoid $A$
with partial orders $\oleq_A$ and $\mleq_A$ forming an
re-groupoid; such that $A_-$ and $A_+$ are down-closed. 
The \textbf{dual}~$(-)^\perp$ acts like the dual of thin
groupoids, leaving the poset structures unchanged. Likewise, the
\textbf{tensor} $-\tensor -$ acts like the tensor of thin groupoids and the product
of re-groupoids.
An \textbf{ordered thin span} from $A$ to $B$ is a span in $\ERGrp$
that, ignoring the order, is also a thin span $A \ot S \to B$.

As claimed, the composition pullback of ordered thin
spans is still an re-groupoid:

\begin{proposition}\label{prop:thin_mon_rdx}
Let $A \ot S \to B$ and $B \ot T \to C$ be ordered thin
\insertsimon{re-}spans.

Then, the cospan $S \to B \ot T$ (in $\ERGrp$) satisfies the monotone
reindexation property.
\end{proposition}
\begin{proof}[Sketch]
We use the polarized reindexation property to solve independently the
lesser and the greater reindexing problems. Then, we use the
\emph{restriction} condition to restrict the solution for the greater,
providing an alternate solution for the smaller reindexing problem. By
uniqueness, this solution must be the one already computed for the
lesser instance. See Appendix \ref{subsec:ext_mrp} for details.
\end{proof}

This lets us compose ordered thin spans $A \ot S \to
B$ and $B \ot T \to C$: their composition-by-pullback is
performed as in $\Thin$, so ignoring partial orders, it is a thin span.
The order is defined by taking the pullback in $\ERGrp$. By Proposition
\ref{prop:thin_mon_rdx} the composition cospan satisfies the monotone
reindexation property, and by Proposition \ref{prop:mon_rdx_suff} the
pullback satisfies the extension property. This yields a
well-defined ordered thin span $A \ot T\odot S \to C$, 
and we obtain
overall:

\subsubsection{Coherent Positive Span Morphisms.} We
use the same $2$-cells as in $\Thin$, namely positive weak span
morphisms (see Figure \ref{fig:weaktc}), with only the added requirements
that $f$ is monotone and that~$f^A$ and $f^B$ are \emph{coherent}.
Overall we call $f$ a
\textbf{coherent} positive weak span morphism. Our final obstacle,
before we wrap up the bicategory of ordered thin spans, is that the
horizontal composition of coherent natural transformations should still
be coherent. This relies on:

\begin{lemma}\label{lem:pol_rdx_mon}
Let $A \ot S \to B$ and $B \ot T \to C$ be two ordered thin spans.

Let $s_1, \theta_1, t_1$ and $s_2, \theta_2, s_2$ be reindexing
problems such that $s_1 \oleq_S s_2, \theta_1 \mleq_B \theta_2$ and
$t_1 \oleq_T t_2$, with solutions $(\varphi_1, s'_1, t'_1, \psi_1)$ and
$(\varphi_2, s'_2, t'_2, \psi_2)$. Then we have
$\varphi_1 \mleq_S \varphi_2$, $s'_1 \oleq_S s'_2$, $t'_1 \oleq_T t'_2$
and $\psi_1 \mleq_T \psi_2$.
\end{lemma}

Like Proposition \ref{prop:thin_mon_rdx} this follows from
\emph{restriction} and the uniqueness of the polarized
reindexation property.
Since the horizontal composition of $2$-cells in $\Thin$ is obtained by
pointwise applications of the polarized reindexing property, it extends
to \emph{coherent} positive weak span morphisms. Overall:

\begin{theorem}
This forms $\OThin$, a bicategory with: \emph{objects},
ordered thin groupoids; \emph{morphisms}, ordered thin spans; and
\emph{$2$-cells}, coherent positive weak span morphisms.
\end{theorem}

All operations are defined compatibly with $\Thin$, and we have justified that
the additional conditions with respect to the order are preserved. All
coherence laws are inherited from $\Thin$.

\subsection{The Seely $\sim$-Category of Negative Ordered Thin Spans}

Now we mix $\OThin$ together with $\Neg$ from Section
\ref{subsec:neg_spans}, focusing on the $\sim$-categorical structure.

\subsubsection{The $\sim$-Category $\NegOThin$.} A \textbf{rooted groupoid} is
re-groupoid $G$ such that $\oleq_G$ is a rooted partial order with bottom
$\bot$; and $\mleq_G$ is a rooted partial order with bottom $\id_\bot$. We get a
$\sim$-category
%
$\NegOThin$ with: \emph{objects}, the rooted
thin groupoids; \emph{morphisms}, the negative ordered thin spans
$A \ot S \to B$; and \emph{equivalence relation}, the
existence of an invertible coherent positive weak span morphism.

This mixes $\Neg$ and $\OThin$ transparently. All the required
operations and verifications are imported without change from either
the construction of $\Neg$, or the construction of $\OThin$. 

\subsubsection{Linear Categorical Structure.}\label{subsubsec:lincatstr} The structure of a symmetric monoidal closed category with finite
products of $\Neg$ lifts transparently to $\NegOThin$ mixing it with the
structure in $\Thin$, and we do not repeat the construction here (but keep the
same notations as for $\Neg$).
%
%

\subsubsection{The Seely Exponential.}\label{text:seely-exponential} In order to wrap up the structure
of a Seely category, we are yet missing a crucial ingredient: the
exponential comonad. Our exponential comonad is directly adapted from
\cite{DBLP:conf/lics/ClairambaultF23} as described in Section
\ref{subsubsec:seely_thin}, with two minor changes: firstly,
obviously we also need to equip it with partial orders; and secondly,
we only consider families of \emph{non-bottom} elements.
%
If
$A$ is a rooted groupoid, we write $\nonbot{A}$ for the sub-groupoid of
its non-bottom elements.

\begin{definition}\label{def:ocA_fam}
Let $A$ be a rooted thin groupoid. We define $\oc A$ via the following
data:
\[
\begin{array}{rl}
\text{\emph{groupoid}:} & \Fam(\nonbot{A})\\
\text{\emph{order on objects}:} &
\text{$(a_i)_{i\in I} \oleq_{\oc A} (b_j)_{j\in J}$ iff $I \subseteq J$
and for all $i \in I$, $a_i \oleq_A b_i$.}\\
\text{\emph{order on morphisms}:} &
\text{$(f_j)_{j\in J}^\pi \mleq_{\oc A} (g_k)_{k\in K}^\varpi$ iff $\pi
\subseteq \varpi$ and for all $j \in J$, $f_j \mleq_A g_j$.}
\end{array}
\]
with the additional thin structure presented in Appendix
\ref{text:ntsc-functors}.
\end{definition}

By $\pi \subseteq \varpi$, we mean an inclusion of
the graphs of these bijections. This implies $J \subseteq K$,
hence the requirement $f_j \mleq_A g_j$ typechecks. Although we only
consider families of non-bottom elements, $\oc A$ does have a root,
namely the empty family $()$ -- as needed, $\id_{()}$ is a bottom
for symmetries. 

The $\oc$ operation has a functorial action on spans, setting the image of
$A \ot S \to B$ as ${\oc A \ot \oc S \to \oc B}$ where the display maps must be
slightly adjusted with respect to Section \ref{subsubsec:seely_thin}. We set
$\display^{\oc S}_{\oc A}((s_i)_{i\in I}) = (\display^S_A s_i)_{i\in I'}$ where
$I' = \{i\in I\mid \display^S_A s_i \neq \bot\}$, and
$\display^{\oc S}_{\oc B}((s_i)_{i\in I}) = (\display^S_B s_i)_{i\in I}$ which
makes sense because $S$ is negative -- so that if $s_i \neq \bot$, we must also
have $\display^S_B s \neq \bot$. So defined, the span $\oc S$ is easily shown to
be thin (see Appendix \ref{text:ntsc-functors}). It is also immediate that
$\oc S$ is negative.

The fact that this operation preserves composition follows from:

\begin{proposition}
Let $A \ot S \to B$ and $B \ot T \to C$ be negative ordered
thin spans.

Then, the spans $\oc T \odot \oc S$ and $\oc (T \odot S)$ are strongly
isomorphic.
\end{proposition}

As in Section \ref{subsubsec:seely_thin}, to make $\oc$ a 
($\sim$-)comonad on $\NegOThin$ we consider the functors defined as
\[
\begin{array}{rcrcl}
\mu_A &:& \oc \oc A &\to& \oc A\\
&&((a_{i,j})_{j\in J_i})_{i\in I} &\mapsto& (a_{i, j})_{\pair{i, j} \in
\Sigma_{i\in I} J_i}
\end{array}
\qquad
\begin{array}{rcrclcl}
\eta_A &:& A &\to& \oc A\\
&& \bot &\mapsto& ()\\
&& a &\mapsto& (a)_{\{0\}}
&\quad&\text{($a \neq \bot$)}
\end{array}
\]
and then define spans $\der_A$ as $\oc A \stackrel{\eta_A}{\ot}
\oc A \stackrel{\id_A}{\to} A$ and $\dig_A$ as $\oc A
\stackrel{\mu_A}{\ot} \oc \oc A \stackrel{\id_{\oc \oc A}}{\to} \oc \oc
A$. 
%
Finally, for the Seely isomorphism, the definition in
Section \ref{subsubsec:seely_thin} is left unchanged. Altogether, we have established:

\begin{theorem}\label{thm:negothin-seely-sim-cat}
This data makes $\NegOThin$ a Seely $\sim$-category.
\end{theorem}

In particular, the Kleisli $\sim$-category $\Kl{\oc}(\NegOThin)$ is
cartesian closed, and as such supports a canonical interpretation of
the simply-typed $\lambda$-calculus. Next, we
extend that to PCF.

\subsection{Interpretation of PCF}
\label{subsec:intr_pcf}

\begin{figure}
\begin{minipage}{.215\linewidth}%
\[
\scalebox{.8}{$
\xymatrix@R=4pt{
\ttrue  \ar@{-}[d]\\
\bot\\
\gtrue : \gbool
}
\quad
\xymatrix@R=4pt{
\tfalse \ar@{-}[d]\\
\bot\\
\gfalse : \gbool
}
\quad
\xymatrix@R=4pt{
n       \ar@{-}[d]\\
\bot\\
\gnum{n} : \gnat
}$}
\]
\caption{Basic constants}%
\label{fig:basic_constants}%
\end{minipage}%
\hfill
\begin{minipage}{.75\linewidth}%
\[
\scalebox{.8}{$
\begin{array}{r@{\;\;}c@{\;\;}l}
\intr{\Gamma \vdash \ttrue : \tbool} &=& \gtrue\,\odot\,!_\Gamma\\
\intr{\Gamma \vdash \tfalse : \tbool} &=& \gfalse\,\odot\,!_\Gamma\\
\intr{\Gamma \vdash n : \tnat} &=& \gnum{n}\,\odot\,!_\Gamma\\
\intr{\Gamma \vdash \tsucc\,M : \tnat} &=& \gsuc \odot \intr{M}
\end{array}$}
\hspace{-10pt}
\scalebox{.8}{$
\begin{array}{r@{\;\;}c@{\;\;}l}
\intr{\Gamma \vdash \ite{M}{N_1}{N_2} : \tx} &=&
\gif_\gX \odot (\intr{M} \tensor \pair{\intr{N_1},
\intr{N_2}})\,\odot\,\delta_\Gamma \\
\intr{\Gamma \vdash \tpred\,M : \tnat} &=& \gpred \odot \intr{M}\\
\intr{\Gamma \vdash \iszero\,M : \tbool} &=& \giszero \odot \intr{M}\\
\intr{\Gamma \vdash \Y_{x:A}.\,M : A} &=&
\gfix_{\intr{\Gamma},\intr{A}}(\Lambda_{\intr{\Gamma},
\intr{A}}(\intr{M}))
\end{array}$}
\]
\caption{Interpretation of PCF}%
\label{fig:intr_nonaff}%
\end{minipage}%
\end{figure}

\subsubsection{General Structure of the Interpretation.} For ground types, we
use the discrete ordered groupoids in Figures \ref{fig:gbool2} and
\ref{fig:gnat}; with this we set $\intr{\tbool} = \gbool$ and
$\intr{\tnat} = \gnat$ along with
$\intr{A \tto B} = \oc \intr{A} \lin \intr{B}$. A context
$\Gamma = x_1 : A_1, \ldots, x_n : A_n$ is interpreted as an $n$-ary cartesian
product $\intr{\Gamma} = \intr{A_1} \with \ldots \with \intr{A_n}$ which we
associate to the left (the empty context being interpreted as the terminal
object $\top$), and as is standard we interpret a typed term in context
$\Gamma \vdash M : A$ as a morphism
$\intr{M} \in \Kl{\oc}(\NegOThin)[\intr{\Gamma}, \intr{A}]$, \emph{i.e.}
$\intr{M} \in \NegOThin[\oc \intr{\Gamma}, \intr{A}]$. The
interpretation of terms appears in Figure \ref{fig:intr_nonaff},
omitting the clauses for the $\lambda$-calculus which follow the
cartesian closed structure. 

This uses the basic spans of Figures \ref{fig:basic_constants},
\ref{fig:span_if} and \ref{fig:span_arith}
considered as discrete groupoids. For those, our drawing convention is that when
representing a span $A \ot S \to B$ by picturing $S$ and $A, B$ separately (as
in Figure \ref{fig:ex_negspan}), we only draw $S$ but use as label for each node
its image in $A, B$.
\begin{figure}
\begin{minipage}{.3\linewidth}
\[
\scalebox{.7}{$
\xymatrix@R=4pt@C=-40pt{
\ttrue \tensor \inj_l(v) \vdash v &&
\tfalse \tensor \inj_r(v) \vdash v \\
\ttrue \tensor \inj_l(\wait) \vdash \wait
        \ar@{-}[u]&&
\tfalse \tensor \inj_r(\wait) \vdash \wait
        \ar@{-}[u]\\
&\wait \tensor \bot \vdash \wait
        \ar@{-}[ul]
        \ar@{-}[ur]\\
&\bot \tensor \bot \vdash \bot
        \ar@{-}[u]\\
&\gif_\gX : \gbool \tensor (\gX \with \gX) \vdash \gX
}$}
\]
\caption{Span for conditional}
\label{fig:span_if}
\end{minipage}
\begin{minipage}{.65\linewidth}
\[
\scalebox{.7}{$
\xymatrix@R=13pt@C=-5pt{
n \vdash n+1\\
\wait \vdash \wait
        \ar@{-}[u]\\
\bot \vdash \bot
        \ar@{-}[u]\\
\gsuc : \gnat \vdash \gnat
}
\qquad
\xymatrix@R=13pt@C=-20pt{
0 \vdash 0 &&
n+1 \vdash n\\
&\wait \vdash \wait
        \ar@{-}[ul]
        \ar@{-}[ur]\\
&\bot \vdash \bot
        \ar@{-}[u]\\
&\gpred : \gnat \vdash \gnat
}
\qquad
\xymatrix@R=13pt@C=-20pt{
0 \vdash \ttrue &&
n+1 \vdash \tfalse\\
&\wait \vdash \wait
        \ar@{-}[ul]
        \ar@{-}[ur]\\
&\bot \vdash \bot
        \ar@{-}[u]\\
&\giszero : \gnat \vdash \gbool
}$}
\]
\caption{Spans for arithmetic primitives}
\label{fig:span_arith}
\end{minipage}
\end{figure}%

\subsubsection{Recursion.} The handling of recursion
relies on an important feature of
rooted thin spans from $A$ to $B$: they may themselves be
partially ordered, in such a way that all the operations on spans
involved in the interpretation respect this partial order. 
Given two rooted thin spans $A \ot S, T \to B$, we set $S \spanleq T$
iff the objects of $S$ are included in the objects of $T$; the
morphisms of $S$ are included in the morphisms of $T$, and for all
$\theta, \theta'$ in $S$, we have $\theta \mleq_{S} \theta'$ iff
$\theta \mleq_T \theta'$. Clearly, we have:

\begin{proposition}
For all rooted thin groupoids $A$ and $B$, $(\NegOThin[A, B],
\spanleq)$ is a dcpo.
\end{proposition}

The supremum is obtained simply by componentwise union.
It is clear from their definition that all operations on spans involved
in the Seely category structure of $\NegOThin$ (\emph{i.e.}
composition, tensoring, pairing, currying and promotion) are continuous
with respect to $\spanleq$. This means that we can use this partial
order to reason on fixpoints using the standard toolbox of domain
theory\footnote{For this we must work in the
$\sim$-category $\NegOThin$ rather than the quotiented category: there
is no reason why $\spanleq$ would lift to a dcpo on
equivalence classes of spans. Note that this is already the case in AJM games
\cite{DBLP:journals/iandc/AbramskyJM00} or thin concurrent games
\cite{cg2}.}.

However, $(\NegOThin[A, B], \spanleq)$ is a dcpo but not a
\emph{pointed} dcpo: there is a unique minimal span up to iso, but not
on the nose as minimal spans can name their bottom element arbitrarily.
To cope with that we fix arbitrarily one minimal $\bot_{A, B}$ for
every $A$ and $B$. And we have:

\begin{lemma}
There is a continuous function
$(-)^\flat : \NegOThin[A, B] \to \NegOThin[A, B]$
such that for all~$A \ot S \to B$, we have $S \sim S^\flat$ and
$\bot_{A, B} \spanleq S^\flat$.
\end{lemma}

This is straightforward.
Let us write $(\FlatNegOThin[A, B], \spanleq)$ for the pointed dcpo of
spans above~$\bot_{A, B}$.
With this, we may now define the fixpoint using the standard toolbox of
domain theory. Given~$S \in \NegOThin[\oc \Gamma, A \Rightarrow B]$ and
$T \in \NegOThin[\oc \Gamma, A]$, write $@_\Gamma(S, T) \in
\NegOThin[\oc \Gamma, B]$ for the semantic application operation,
defined in the standard way in terms of the cartesian closed structure
of $\Kl{\oc}(\NegOThin)$. As it is obtained by combining continuous
operations, this semantic application operation is itself continuous.
So for $S \in \NegOThin[\oc \Gamma, A \tto A]$ we have
\[
\begin{array}{rcrcl}
\mathcal{F} &:& \FlatNegOThin[\oc \Gamma, A] &\to&
\FlatNegOThin[\oc \Gamma, A]\\
&& T &\mapsto& @_\Gamma(S, T)^\flat
\end{array}
\]
which must have a least fixpoint by Kleene's fixpoint theorem, obtained
as the supremum of
$\bot \spanleq \mathcal{F}(\bot) \spanleq \mathcal{F}(\mathcal{F}(\bot))
\spanleq \ldots$. Writing
$\gfix_{\Gamma, A}(S) \in \NegOThin[\oc \Gamma, A]$ for this
supremum, by definition, it satisfies the following recursive equation:
$\gfix_{\Gamma, A}(S) \sim @_\Gamma(S, \gfix_{\Gamma, A}(S))^\flat \sim
@_\Gamma(S, \gfix_{\Gamma, A}(S))$.

\subsection{Correspondence with Concurrent Games}

We noticed in Section \ref{subsubsec:ordered_grp} that if $E$ is an ess, then
$\conf{E}$ together with symmetries and inclusion forms an re-groupoid.
It is straightforward, in addition, that if
$\sigma : A \vdash B$ is a strategy with symmetry, then $\confp{\sigma}$ is also
an ordered groupoid and the display map
$\display^\sigma : \confp{\sigma} \to \conf{A\vdash B} \iso \conf{A} \times \conf{B}$
is monotone. Altogether, this yields a span of ordered groupoids
$\conf{A} \ot \confp{\sigma} \to \conf{B}$.

To show the correspondence with game semantics, we observe
that every construction on games and strategies that is involved in the
interpretation of PCF is compatible with this transformation taking
games to ordered groupoids and strategies with spans of ordered
groupoids. This is a routine verification -- the reader may consult
\cite{DBLP:books/hal/Clairambault24} for the definition of the
interpretation of PCF. Actually, the design of thin ordered groupoids
was guided by this correspondence. 
Altogether, this yields:

\begin{theorem}\label{thm:main1}
For any type $A$, there is an iso of ordered groupoids
$\upsilon_A : \conf{\intr{A}_{\TCG^-}} \iso \intr{A}_{\NegOThin}$.

In addition, for every $\Gamma \vdash M : A$, there is an
iso $\upsilon_M : \confp{\intr{M}_{\TCG^-}}
\iso \intr{M}_{\NegOThin}$ such that
\[
\xymatrix@R=8pt{
\conf{\oc \intr{\Gamma}_{\TCG^-}}
        \ar[d]_{\oc\upsilon_\Gamma}&
\confp{\intr{M}_{\TCG}^-}
        \ar[l]_{\display^{\intr{M}_{\TCG^-}}_\Gamma}
        \ar[r]^{\display^{\intr{M}_{\TCG^-}}_A}
        \ar[d]^{\upsilon_M}&
\conf{\intr{A}_{\TCG^-}}
        \ar[d]^{\upsilon_A}\\
\oc \intr{\Gamma}_{\NegOThin}&
\intr{M}_{\NegOThin}
        \ar[l]_{\display^{\intr{M}_{\smash{\NegOThin}}}_\Gamma} 
        \ar[r]^{\display^{\intr{M}_{\smash{\NegOThin}}}_A}&
\intr{A}_{\NegOThin}
}
\] 
commutes in the category of ordered groupoids and monotone functors.
\end{theorem}
\begin{proof}[Sketch]
  For each construction on strategies, there is in
  \cite{DBLP:books/hal/Clairambault24} a characterization of its $+$-covered
  configurations and symmetries matching the corresponding definition in
  $\NegOThin$. Crucially for composition, it is \cite[Proposition
  7.3.11]{DBLP:books/hal/Clairambault24} using that the synchronizations arising
  from the interpretation of PCF are always \emph{causally compatible}. This is
  ensured by the ``deadlock-free lemma''
  \cite[Lemma~10.4.8]{DBLP:books/hal/Clairambault24}, exploiting that the
  strategies arising from PCF are visible (see \cite[Section~10.3.3]{DBLP:books/hal/Clairambault24}).
\end{proof}

\section{Syntactic Presentation}
\label{sec:syntactic_pres}

Now we show that the ordered groupoids interpreting types and terms can
be described syntactically via a rigid intersection type system. This
construction extends that given in
\cite{DBLP:conf/lics/ClairambaultF24} for the simply-typed
$\lambda$-calculus. It differs in several ways: firstly, as explained
before, we use indexed families rather than sequences. Secondly, we add
basic constructs for types and terms of PCF. Finally, we add atoms for partial
computation and axiomatize the corresponding partial order. 

\subsection{Syntactic Groupoids for Types} We start by recasting the
interpretation of types in $\NegOThin$ as certain rigid intersection
types. We only describe the underlying groupoid;
we do not isolate positive and negative symmetries.

\subsubsection{Types.} 
Our non-idempotent intersection type system that refines that in
Section \ref{subsubsec:itypes_rel}.
The \textbf{linear pre-types} and \textbf{multi pre-types} are
respectively given by 
$\itype{\alpha,\beta,\ldots} \syndef \itype{\bot} \mid \itype{\wn} \mid
\itype{\ttrue} \mid \itype{\tfalse} \mid \itype{\val{n}} \mid
\itype{\vec{\alpha} \synlinto \beta}$ 
and $\itype{\vec{\alpha},\vec{\beta},\ldots} \syndef
\itype{\seq{\alpha_i}_{i \in I}}$ for $I \subseteq_f \N$.
The differences with respect to Section \ref{subsubsec:itypes_rel} are
that there are new constants for values of ground type, new
$\itype{\bot}$ and $\itype{\wn}$ for computations in progress, and also
that finite multisets $\itype{[\alpha_1, \ldots, \alpha_n]}$ are
replaced with families $\itype{\seq{\alpha_i}_{i\in I}}$.

Not all pre-types are acceptable: for instance, the pre-type $\itype{\ttrue
\synlinto \bot}$ would be rejected by $A \lin B$
(where we cannot be bottom in $B$ without being bottom in
$A$) in Section \ref{subsubsec:lincatstr}; and likewise so would be
$\itype{\seq{\bot}_{\{0\}}}$. So we say that a linear pre-type
is \textbf{null} if it is $\itype{\bot}$ or of the form
$\itype{\vec{\alpha} \lin \beta}$ where $\itype{\beta}$ is null. We say
that a linear pre-type is \textbf{well-formed} if for any sub-pre-type
$\itype{\vec{\alpha} \lin \beta}$ in it, $\itype{\beta}$ is non-null;
and for any sub multi pre-type $\itype{\seq{\alpha_i}_{i\in I}}$, every
$\itype{\alpha_i}$ is non-null.
We write $\ITypes$ for the set of \textbf{linear types} (\emph{i.e.}
well-formed linear pre-types), and $\FTypes$ the set of \textbf{multitypes}
(\emph{i.e.} well-formed multi pre-types).

\subsubsection{Symmetries.} Intersection types come together with morphisms called
\emph{symmetries}, for which we give a basic grammar
$\itmor{\phi,\nu,\ldots} \syndef \itmor{\id_\bot} \mid \itmor{\id_\wn}
\mid \itmor{\id_\ttrue} \mid \itmor{\id_\tfalse} \mid
\itmor{\id_{\val{n}}} \mid \itmor{\widetilde{\phi} \synlinto \nu}$ and
$\itmor{\widetilde{\phi}, \widetilde{\nu}, \ldots} \syndef
\itmor{\seq{\phi_i}_{i\in I}^\pi}$ for $J \subseteq_f \N$ and $\pi : I
\bij J$;
related to intersection types via the rules of Figure
\ref{fig:itypes_mor}.
\begin{figure}
\begin{mathpar}
\scalebox{.8}{$
  \inferrule
        {(\itype{\alpha} \in \{\itype{\bot}, \itype{\wn},
\itype{\ttrue}, \itype{\tfalse}, \itype{\val{n}}, \itype{\done}\})}
        {\itmrefinfj{\id_{\alpha} }{\alpha }{\alpha}}
$}
\and
\scalebox{.8}{$
  \inferrule
        {\itmrefinfj{\widetilde{\phi} }{\vec{\alpha} }{\vec{\alpha}'}
         \\
         \itmrefinfj{\nu }{\beta }{\beta' }}%
        {\itmrefinfj{(\widetilde{\phi} \synlinto \nu) }{(\vec{\alpha} \synlinto \beta) }{(\vec{\alpha}' \synlinto \beta') }}
$}
\and
\scalebox{.8}{$
  \inferrule
        { \pi : I \bij J \\
          (\itmrefinfj{\phi_i}{\alpha_{\pi(i)}}{\beta_{i}})_{i\in I}}
        { \itmrefinfj{\itmor{\seq{\phi_i}_{i\in I}^\pi}}
                     {\seq{\alpha_j}_{j\in J}}
                     {\seq{\beta_i}_{i\in I}} }
$}
\end{mathpar}
\caption{Presentation of the groupoid for linear types}
\label{fig:itypes_mor}
\end{figure}
For $\itmrefinfj{\phi}{\alpha}{\beta}$ we call~$\itype{\alpha}$ the
\textbf{domain} or $\itmor{\phi}$, while $\itype{\beta}$ is its
\textbf{codomain}. Non-trivial symmetries only arise on the left-hand side of an
arrow, reflecting the exponential construction in Section
\ref{text:seely-exponential}, and corresponding to an exchange of resources --
the categorification of the multiset construction.
Observe from Figure \ref{fig:itypes_mor} that the
domain and codomain are deterministically defined: for a given symmetry
$\itmor{\phi}$, there are unique $\itype{\alpha}$ and $\itype{\beta}$
such that $\itmrefinfj{\phi}{\alpha}{\beta}$ is
derivable. 
\begin{figure}
\begin{minipage}{.45\linewidth}%
\[
\scalebox{.8}{$
\begin{array}{rcl}~\\
\itmor{\id_\alpha}^{-1} &=& \itmor{\id_\alpha}\\
(\itmor{\vec{\alpha} \synlinto \beta})^{-1} &=& \itmor{\vec{\alpha}^{-1}
\synlinto \beta^{-1}}\\
(\itmor{\seq{\phi_i}_{i\in I}^{\pi : I \bij J}})^{-1} &=&
\itmor{\seq{\phi^{-1}_{\pi^{-1}(j)}}_{j\in J}^{\pi^{-1}}}
\end{array}
$}
\]
\vspace{5pt}%
\caption{Inversing symmetries}%
\label{fig:inv_sym}%
\end{minipage}%
\hfill
\begin{minipage}{.45\linewidth}%
\[
\scalebox{.8}{$
\begin{array}{rcl}
\itmor{\id_\alpha} \circ \itmor{\phi} &=& \itmor{\phi}\\
\itmor{\phi} \circ \itmor{\id_\beta} &=& \itmor{\phi}\\
\itmor{(\widetilde{\phi} \synlinto \nu)} \circ 
\itmor{(\widetilde{\phi}' \synlinto \nu')} &=&
\itmor{(\widetilde{\phi} \circ \widetilde{\phi}') \synlinto (\nu \circ
\nu')}\\
\itmor{\seq{\phi_j}_{j\in J}^{\omega}} \circ
\itmor{\seq{\nu_i}_{i\in I}^\pi} &=&
\itmor{\seq{\nu_i \circ \phi_{\pi(i)}}_{i\in I}^{\omega \circ \pi}}
\end{array}
$}
\]
\caption{Composition of symmetries}%
\label{fig:comp_sym}%
\end{minipage}
\end{figure}
We may compose symmetries as indicated in Figure \ref{fig:comp_sym},
and inverse them as in Figure \ref{fig:inv_sym}.
Altogether, this turns the sets $\ITypes$ and $\FTypes$ into groupoids.

\subsubsection{Ordering.} 
\begin{figure}
\begin{mathpar}
\scalebox{.8}{$
\inferrule
        { }
        { \itype{\alpha} \oleq \itype{\alpha} }
$}
\and
\scalebox{.8}{$
\inferrule
        { \itype{\alpha} \oleq \itype{\beta} \\
          \itype{\beta} \oleq \itype{\gamma} }
        { \itype{\alpha} \oleq \itype{\gamma} }
$}
\and
\scalebox{.8}{$
\inferrule
        { }
        { \itype{\bot} \oleq \itype{\wn} }
$}
\and
\scalebox{.8}{$
\inferrule
        { }
        { \itype{\wn} \oleq \itype{\ttrue}, \itype{\tfalse}, \itype{\val{n}} }
$}
\and
\scalebox{.8}{$
\inferrule
        { \itype{\vec{\alpha}} \oleq \itype{\vec{\alpha}'} \\
          \itype{\beta} \oleq \itype{\beta'} }
        { \itype{\vec{\alpha} \synlinto \beta} \oleq
\itype{\vec{\alpha}' \synlinto \beta'} }
$}
\and
\scalebox{.8}{$
\inferrule
        { I \subseteq I' \\
          \forall i \in I,~\itype{\alpha_i} \oleq \itype{\beta_i} }
        { \itype{\seq{\alpha_i}_{i\in I}} \oleq
\itype{\seq{\beta_i}_{i\in I'}} }
$}
\end{mathpar}
\caption{Ordering between intersection types}
\label{fig:order_itypes}
\end{figure}
\begin{figure}
\begin{mathpar}
\scalebox{.8}{$
\inferrule
        { }
        { \itmor{\phi} \mleq \itmor{\phi} }
$}
\and
\scalebox{.8}{$
\inferrule
        { \itmor{\phi} \mleq \itmor{\mu} \\
          \itmor{\mu} \mleq \itmor{\nu} }
        { \itmor{\phi} \mleq \itmor{\nu} }
$}
\and
\scalebox{.8}{$
\inferrule
        { }
        { \itmor{\id_\bot} \mleq \itmor{\id_\wn} }
$}
\and
\scalebox{.8}{$
\inferrule
        { }
        { \itmor{\id_{\wn}} \mleq \itmor{\id_\ttrue}, \itmor{\id_\tfalse}, \itmor{\id_{\val{n}}} }
$}
\and
\scalebox{.8}{$
\inferrule
        { \itmor{\vec{\phi}} \mleq \itmor{\vec{\phi}'} \\
          \itmor{\nu} \mleq \itmor{\nu'} }
        { \itmor{\vec{\phi} \synlinto \nu} \mleq
\itmor{\vec{\phi}' \synlinto \nu'} }
$}
\and
\scalebox{.8}{$
\inferrule
        { \pi \subseteq \pi' \\
          \forall i \in I,~\itmor{\phi_i} \mleq \itmor{\nu_i} }
        { \itmor{\seq{\phi_i}_{i\in I}^\pi} \mleq
\itmor{\seq{\nu_i}_{i\in I'}^{\pi'}} }
$}
\end{mathpar}
\caption{Ordering between symmetries}
\label{fig:order_symmetries}
\end{figure}
For the partial orders defined in
Figures \ref{fig:order_itypes} and \ref{fig:order_symmetries}, we
easily verify:

\begin{proposition}
The definitions above turn $\ITypes$ and $\FTypes$ into ordered groupoids.
\end{proposition}

\subsubsection{Refinement.} Now, to match the interpretation in
$\NegOThin$ we must focus on those intersection types which follow the
structure of a type of PCF, formalized by the means of
\textbf{refinement} relations presented in Figure 
\ref{fig:refinement}.
\begin{figure}
\begin{mathpar}
\scalebox{.8}{$
\inferrule
        { }
        { \itype{\bot} \refinl \tbool, \tnat }
$}
\and
\scalebox{.8}{$
\inferrule
        { }
        { \itype{\wn} \refinl \tbool, \tnat }
$}
\and
\scalebox{.8}{$
\inferrule
        { \forall i \in I,~ \itype{\alpha_i} \refinl A }
        { \itype{\seq{\alpha_i}_{i\in I}} \refinl A }
$}
\and
\scalebox{.8}{$
\inferrule
        { \itype{\vec{\alpha}} \refinl A\\
          \itype{\beta} \refinl B }
        { \itype{\vec{\alpha} \synlinto \beta} \refinl A \tto B }
$}
\end{mathpar}
\caption{Intersection types refining PCF types}
\label{fig:refinement}
\end{figure}
We say that a symmetry $\itmor{\phi}$ \textbf{refines} $A$ if its
domain (or equivalently, its codomain) does. This entails that the
re-groupoid $\ITypes$ (resp. $\FTypes$) may be restricted to those
linear types (resp. multitypes) refining a PCF type $A$; still satisfying
the conditions of a re-groupoid.

And additionally, a straightforward proof by induction on $A$ ensures:

\begin{proposition}\label{prop:iso_it_intr}
For any PCF type $A$, there are isomorphisms of ordered groupoids
$\kappa_A : \intr{A} \iso \ITypes(A)$ and
$\kappa_A^{\oc} : \oc \intr{A} \iso \FTypes(A)$
where $\intr{A}$ is (the plain groupoid of) the interpretation of $A$
in $\NegOThin$.
\end{proposition}

\subsection{Typing for Terms} We now give the alternative presentation
of our model. More precisely, we give a term
language of approximants whose elements are in one-to-one
correspondence with derivations in a rigid intersection type system,
which is helpful for ordering those derivations.

\subsubsection{Approximants.} The raw grammar of term approximants is:
\[
\begin{array}{rclcl}
\rest{m}, \rest{n} &::=& \rest{\bot} \mid
\rest{\rttrue} \mid \rest{\rtfalse} \mid
\rest{\val{n}}
\mid \rest{m\,\vec{n}} \mid \rest{\lambda x.\,m} \mid
\rest{x}_{\itype{\alpha}} 
\mid \rest{\rif(m, n_1, n_2)} \mid \rest{\rop(m)}\\
\rest{\vec{m}}, \rest{\vec{n}} &::=& \rest{\pair{m_i}_{i\in I}}
&& \text{($I \subseteq_f \N$)}
\end{array}
\]

Term approximants are partially ordered by the least pre-congruence
having $\rest{\bot} \oleq \rest{\rttrue}, \rest{\rtfalse},
\rest{\val{n}}$, $\rest{x}_{\itype{\alpha}} \oleq
\rest{x}_{\itype{\alpha'}}$ whenever $\itype{\alpha} \oleq
\itype{\alpha'}$ and $\rest{\pair{m_i}_{i\in I}} \oleq
\rest{\pair{n_i}_{i\in I'}}$ whenever $I \subseteq I'$ and $\rest{m_i}
\oleq \rest{n_i}$ for all $i \in I$.

\begin{figure}
\begin{mathpar}
\scalebox{.8}{$
\inferrule
        { }
        { \eictx \vdash \rest{\bot} : \itype{\bot} }
$}
\and
\scalebox{.8}{$
\inferrule
        { }
        { \eictx \vdash \rest{\rttrue} : \itype{\ttrue} }
$}
\and
\scalebox{.8}{$
\inferrule
        { }
        { \eictx \vdash \rest{\rtfalse} : \itype{\tfalse} }
$}
\and
\scalebox{.8}{$
\inferrule
        { }
        { \eictx \vdash \rest{\val{n}} : \itype{\val{n}} }
$}
\and
\scalebox{.8}{$
\inferrule
        { \itype{\Theta_1} \vdash \rest{m} : \itype{\vec{\alpha} \lin
\beta} \\ 
          \itype{\Theta_2} \vdash \rest{\vec{n}} : \itype{\vec{\alpha}}
}
        { \itype{\Theta_1 \star \Theta_2} \vdash \rest{m\,\vec{n}} :
\itype{\beta} }
$}
\and
\scalebox{.8}{$
\inferrule
        { \{ \itype{\Theta_i} \vdash \rest{m_i} :
\itype{\alpha_i}\}_{i\in I} }
        { \itype{\star_{i\in I} \Theta_i} \vdash \rest{\pair{m_i}_{i
\in I}}
: \itype{\pair{\alpha_i}_{i\in I}} }
$}
\and
\scalebox{.8}{$
\inferrule
        { }
        { x : \itype{\pair{\alpha}_{\{0\}}} \vdash
\rest{x}_{\itype{\alpha}} :
\itype{\alpha} }
$}
\and
\scalebox{.8}{$
\inferrule
        { \itype{\Theta}, x : \itype{\vec{\alpha}} \vdash \rest{m} :
\itype{\beta} }
        { \itype{\Theta} \vdash \rest{\lambda x.\,m} :
\itype{\vec{\alpha} \lin \beta } }
$}
\and
\scalebox{.8}{$
\inferrule
        { \itype{\bullet} \vdash \rest{m} : \itype{\bot} \\
          \itype{\bullet} \vdash \rest{n_1} : \itype{\bot} \\
          \itype{\bullet} \vdash \rest{n_2} : \itype{\bot} }
        { \itype{\bullet} \vdash \rest{\rif(m,n_1,n_2)} : \itype{\bot}
}
$}
\and
\scalebox{.8}{$
\inferrule
        { \itype{\Theta} \vdash \rest{m} : \itype{\wn} \\
          \itype{\bullet} \vdash \rest{n_1} : \itype{\bot} \\
          \itype{\bullet} \vdash \rest{n_2} : \itype{\bot} }
        { \itype{\Theta \star \bullet } \vdash \rest{\rif(m,n_1,n_2)} :
\itype{\wn} }
$}
\and
\scalebox{.8}{$
\inferrule
        { \itype{\Theta} \vdash \rest{m} : \itype{\ttrue} \\
          \itype{\Theta'} \vdash \rest{n_1} : \itype{\wn} \\
          \itype{\bullet} \vdash \rest{n_2} : \itype{\bot} }
        { \itype{\Theta \star \Theta'} \vdash \rest{\rif(m,n_1,n_2)}
: \itype{\wn} }
$}
\and
\scalebox{.8}{$
\inferrule
        { \itype{\Theta} \vdash \rest{m} : \itype{\ttrue} \\
          \itype{\Theta'} \vdash \rest{n_1} : \itype{v} \\
          \itype{\bullet} \vdash \rest{n_2} : \itype{\bot} }
        { \itype{\Theta \star \Theta'} \vdash \rest{\rif(m,n_1,n_2)} :
\itype{v} }
$}
\and
\scalebox{.8}{$
\inferrule
        { \itype{\Theta} \vdash \rest{m} : \itype{\tfalse} \\
          \itype{\bullet} \vdash \rest{n_1} : \itype{\bot} \\
          \itype{\Theta'} \vdash \rest{n_2} : \itype{\wn} }
        { \itype{\Theta \star \Theta'} \vdash \rest{\rif(m,n_1,n_2)} :
\itype{\wn} }
$}
\and
\scalebox{.8}{$
\inferrule
        { \itype{\Theta} \vdash \rest{m} : \itype{\tfalse} \\
          \itype{\bullet} \vdash \rest{n_1} : \itype{\bot} \\
          \itype{\Theta'} \vdash \rest{n_2} : \itype{v} }
        { \itype{\Theta \star \Theta'} \vdash \rest{\rif(m,n_1,n_2)} :
\itype{v} }
$}
\and
\scalebox{.8}{$
\inferrule
        { \itype{\bullet} \vdash \rest{m} : \itype{\bot} }
        { \itype{\bullet} \vdash \rest{\rop(m)} : \itype{\bot} }
$}
\and
\scalebox{.8}{$
\inferrule
        { \itype{\Theta} \vdash \rest{m} : \itype{\wn} }
        { \itype{\Theta} \vdash \rest{\rop(m)} : \itype{\wn} }
$}
\and
\scalebox{.8}{$
\inferrule
        { \itype{\Theta} \vdash \rest{m} : \itype{v} }
        { \itype{\Theta} \vdash \rest{\rop(m)} : \itype{\rop(v)} }
$}
\end{mathpar}
\caption{Typing rules for approximants}
\label{fig:typ_approx}
\end{figure}
Our idea is that the objects of the groupoids interpreting a program in
$\NegOThin$ can be written in this syntax. However, many of those
approximants are meaningless; we shall be interested only in those
approximants that are well-typed, in a typing system that we shall
introduce now and for which we need some auxiliary definitions. An
\textbf{icontext} is a function assigning to every variable~$x \in
\Var$ a multitype, such that this multitype is non-empty for only
finitely many variables -- we use~$\itype{\Theta}, \itype{\Omega},
\ldots$ to range over icontexts, and write $\itype{\bullet}$ for the
empty icontext assigning to every variable the empty multitype. Given
two icontexts $\itype{\Theta}$ and $\itype{\Omega}$, their
\textbf{merge} is $\itype{\Theta \star \Omega}$ defined variable-wise
with
$(x : \itype{\pair{\alpha_i}_{i\in I}}) \star (x :
\itype{\pair{\beta_j}_{j\in J}}) = (x : \itype{\pair{\gamma_k}_{k\in
[I + J]}})$
defined using $[-] : \N + \N \bij \N$ as just above Theorem
\ref{thm:thin_seely}. Likewise, for $I \subseteq_f \N$ we set
$\star_{i\in I} (x : \itype{\pair{\beta_{i,j}}_{j\in J_i}}) = 
(x : \itype{\pair{\beta_{i,j}}_{\pair{i,j} \in \Sigma_{i\in I} J_i}})$
again as above Theorem \ref{thm:thin_seely}, extended to icontexts
variable-wise. These operations agree with the management
of copy indices at work in the Seely category structure of $\NegOThin$.

The typing rules for approximants are in
Figure \ref{fig:typ_approx}. An approximant $\rest{m}$ is
\textbf{well-typed} if there are~$\itype{\Theta}$ and~$\itype{\alpha}$
such that $\itype{\Theta} \vdash \rest{m} : \itype{\alpha}$ is
derivable -- it is immediate that if that is the case, then those
~$\itype{\Theta}, \itype{\alpha}$ and the derivation are unique. If
$\rest{m}$ is well-typed, we write $\itype{\ctx(\rest{m})} =
\itype{\Theta}$ and $\itype{\typ(\rest{m})} = \itype{\alpha}$.

\subsubsection{Approximation Relation.} We now define the
\textbf{refinement} relation between approximants and PCF terms. For
this we re-use the symbol $\refinl$, as the approximation relation on
terms reflects the refinement relation on types. Precisely we define a
refinement relation
$\rest{m} \refinl (\Gamma \vdash M : A)$
between approximants and typed terms in context, stating that
$\rest{m}$ follows the structure of $M$ -- this is defined by the rules
in Figure \ref{fig:refn_approx}. Observe that only the case of the
variable involves the type of $M$; for other cases the rules only
involve the raw term so we omit the rest of the judgment.

\begin{figure}
\begin{mathpar}
\scalebox{.8}{$
\inferrule
        { }
        { \rest{\bot} \refinl \ttrue, \tfalse, n }
$}
\and
\scalebox{.8}{$
\inferrule
        { }
        { \rest{\rttrue} \refinl \ttrue }
$}
\and
\scalebox{.8}{$
\inferrule
        { }
        { \rest{\rtfalse} \refinl \tfalse }
$}
\and
\scalebox{.8}{$
\inferrule
        { }
        { \rest{\val{n}} \refinl n }
$}
\and
\scalebox{.8}{$
\inferrule
        { ( \itype{\alpha} \refinl A ) }
        { \rest{x}_{\itype{\alpha}} \refinl (\Gamma \vdash x : A) }
$}
\and
\scalebox{.8}{$
\inferrule
        { \rest{m} \refinl M }
        { \rest{\lambda x.\,m} \refinl \lambda x.\,M }
$}
\and
\scalebox{.8}{$
\inferrule
        { \rest{m} \refinl M \\
          \rest{\vec{n}} \refinl N }
        { \rest{m\,\vec{n}} \refinl M\,N }
$}
\and
\scalebox{.8}{$
\inferrule
        { \{\rest{m_i} \refinl M\}_{i\in I} }
        { \rest{\pair{m_i}_{i\in I}} \refinl M }
$}
\and
\scalebox{.8}{$
\inferrule
        { \rest{m} \refinl M \\
          \rest{n_1} \refinl N_1 \\
          \rest{n_2} \refinl N_2 }
        { \rest{\rif(m, n_1, n_2)} \refinl \ite\,M\,N_1\,N_2 }
$}
\and
\scalebox{.8}{$
\inferrule
        { \rest{m} \refinl M }
        { \rest{\rop(m)} \refinl \mathbf{op}(M) }
$}
\and
\scalebox{.8}{$
\inferrule
        { \rest{m} \refinl \lambda x^A.\,M \\ \rest{\vec{n}} \refinl
\Y_{x:A}.\,M }
        { \rest{m\,\vec{n}} \refinl \Y_{x:A}.\,M }
$}
\end{mathpar}
\caption{Refinement rules for approximants}
\label{fig:refn_approx}
\end{figure}

Our syntactic presentation of the interpretation of PCF in $\NegOThin$
will involve both the typing and refinement relations.
To every $\Gamma \vdash M : A$ we shall associate an
ordered groupoid with objects those~$\rest{m}$ such that \emph{(1)}
$\itype{\Theta} \vdash \rest{m} : \itype{\alpha}$ for some
$\itype{\Theta} \refinl \Gamma$ (in the obvious sense, that we shall
make explicit shortly) and $\itype{\alpha} \refinl A$; and
\emph{(2)} $\rest{m} \refinl M$ -- ordered by $\oleq$.
But to complete this it remains to add the symmetries.

\subsubsection{Symmetries of Approximants.} We follow the route above: we first
provide a raw syntax for symmetries, then a typing system, and finally a
refinement relation. The grammar of symmetries is:
\[      
\begin{array}{rclcl}
\ress{\varphi}, \ress{\psi} &::=& \ress{\bot} \mid
\ress{\rttrue} \mid \ress{\rtfalse} \mid
\ress{\val{n}}
\mid \ress{\varphi\,\vec{\psi}} \mid \ress{\lambda x.\,\varphi} \mid
\ress{x}_{\itmor{\phi}} 
\mid \ress{\rif(\varphi, \psi_1, \psi_2)} \mid \ress{\rop(\varphi)}\\
\ress{\widetilde{\varphi}}, \ress{\widetilde{\psi}} &::=&
\ress{\pair{\varphi_i}_{i\in I}^\pi} &&
\text{($\pi : I \bij J$ for $I, J \subseteq_f \N$)}
\end{array}
\]

This is the same grammar as for approximants, the only difference being
for the family case where we may add a bijection $\pi$ between indices
in the families, making the symmetries non-trivial. They are partially
ordered by the least pre-congruence $\mleq$ with the same definition as
$\leq$ on approximants -- in particular, $\ress{x}_{\itmor{\phi}} \mleq
\ress{x}_{\itmor{\phi'}}$ iff $\itmor{\phi} \mleq \itmor{\phi'}$ and
$\ress{\pair{\varphi_i}_{i\in I}^\pi} \mleq
\ress{\pair{\varphi'_i}_{i\in I'}^{\pi'}}$ iff $\pi \subseteq \pi'$ and
for all $i\in I$, we have $\ress{\varphi_i} \mleq \ress{\varphi'_i}$.

\paragraph{Typing.} We shall consider only symmetries between approximants that
are well-typed by \emph{symmetries between intersection types}, in a typing
system analogous to that of Figure \ref{fig:typ_approx}, given in
Figure~\ref{fig:typ_symap}.
\begin{figure}
\begin{mathpar}
\scalebox{.8}{$
\inferrule
        { }
        { \itmor{\id_\bullet} \vdash \ress{\bot} : \itmor{\id_\bot} }
$}
\and
\scalebox{.8}{$
\inferrule
        { }
        { \itmor{\id_\bullet} \vdash \ress{\rttrue} :
\itmor{\id_\ttrue} }
$}
\and
\scalebox{.8}{$
\inferrule
        { }
        { \itmor{\id_\bullet} \vdash \ress{\rtfalse} :
\itmor{\id_\tfalse} }
$}
\and
\scalebox{.8}{$
\inferrule
        { }
        { \itmor{\id_\bullet} \vdash \ress{\val{n}} :
\itmor{\id_{\val{n}}} }
$}
\and
\scalebox{.8}{$
\inferrule
        { \itmor{\Omega} \vdash \ress{\varphi} :
\itmor{\widetilde{\phi} \lin \nu} \\
          \itmor{\Omega'} \vdash \ress{\widetilde{\psi}} :
\itmor{\widetilde{\phi}} }
        { \itmor{\Omega \star \Omega'} \vdash
\ress{\varphi\,\widetilde{\psi}} : \itmor{\nu} }
$}
\and
\scalebox{.8}{$
\inferrule
        { \{ \itmor{\Omega_i} \vdash \ress{\varphi_i} :
\itmor{\phi_i}\}_{i\in I} }
        { \itmor{\star_{\pi} \Omega_i} \vdash \ress{\pair{\varphi_i}_{i
\in I}^\pi} : \itmor{\pair{\phi_i}_{i\in I}^\pi} }
$}
\and
\scalebox{.8}{$
\inferrule
        { }
        { x : \itmor{\pair{\phi}_{\{0\}}} \vdash
\ress{x}_{\itmor{\phi}} : \itmor{\phi} }
$}
\and
\scalebox{.8}{$
\inferrule
        { \itmor{\Omega}, x : \itmor{\widetilde{\phi}} \vdash
\ress{\varphi} : \itmor{\nu} }
        { \itmor{\Omega} \vdash \ress{\lambda x.\,\varphi} :
\itmor{\widetilde{\phi} \lin \nu } }
$}
\and
\scalebox{.8}{$
\inferrule
        { \itmor{\id_\bullet} \vdash \ress{\varphi} : \itmor{\id_\bot}
\\
          \itmor{\id_\bullet} \vdash \ress{\psi_1} : \itmor{\id_\bot}
\\
          \itmor{\id_\bullet} \vdash \ress{\psi_2} : \itmor{\id_\bot} }
        { \itmor{\id_\bullet} \vdash \ress{\rif(\varphi,\psi_1,\psi_2)}
: \itmor{\id_\bot}
}
$}
\and
\scalebox{.8}{$
\inferrule
        { \itmor{\Omega} \vdash \ress{\varphi} : \itmor{\id_\wn} \\
          \itmor{\id_\bullet} \vdash \ress{\psi_1} : \itmor{\id_\bot}
\\
          \itmor{\id_\bullet} \vdash \ress{\psi_2} : \itmor{\id_\bot} }
        { \itmor{\Omega \star \id_\bullet } \vdash
\ress{\rif(\varphi,\psi_1,\psi_2)} : \itmor{\id_\wn} }
$}
\and
\scalebox{.8}{$
\inferrule
        { \itmor{\Omega} \vdash \ress{\varphi} : \itmor{\id_\ttrue} \\
          \itmor{\Omega'} \vdash \ress{\psi_1} : \itmor{\id_\wn} \\
          \itmor{\id_\bullet} \vdash \ress{\psi_2} : \itmor{\id_\bot} }
        { \itmor{\Omega \star \Omega'} \vdash
\ress{\rif(\varphi,\psi_1,\psi_2)} : \itmor{\id_\wn} }
$}
\and
\scalebox{.8}{$
\inferrule
        { \itmor{\Omega} \vdash \ress{\varphi} : \itmor{\id_\ttrue} \\
          \itmor{\Omega'} \vdash \ress{\psi_1} : \itmor{\id_v} \\
          \itmor{\id_\bullet} \vdash \ress{\psi_2} : \itmor{\id_\bot} }
        { \itmor{\Omega \star \Omega'} \vdash
\ress{\rif(\varphi,\psi_1,\psi_2)} : \itmor{\id_v} }
$}
\and
\scalebox{.8}{$
\inferrule
        { \itmor{\Omega} \vdash \ress{\varphi} : \itmor{\id_\tfalse} \\
          \itmor{\id_\bullet} \vdash \ress{\psi_1} : \itmor{\id_\bot}
\\
          \itmor{\Omega'} \vdash \ress{\psi_2} : \itmor{\id_\wn} }
        { \itmor{\Omega \star \Omega'} \vdash
\ress{\rif(\varphi,\psi_1,\psi_2)} : \itmor{\id_\wn} }
$}
\and
\scalebox{.8}{$
\inferrule
        { \itmor{\Omega} \vdash \ress{\varphi} : \itmor{\id_\tfalse} \\
          \itmor{\id_\bullet} \vdash \ress{\psi_1} : \itmor{\id_\bot}
\\
          \itmor{\Omega'} \vdash \ress{\psi_2} : \itmor{\id_v} }
        { \itmor{\Omega \star \Omega'} \vdash
\ress{\rif(\varphi,\psi_1,\psi_2)} : \itmor{\id_v} }
$}
\and
\scalebox{.8}{$
\inferrule
        { \itmor{\id_\bullet} \vdash \ress{\varphi} : \itmor{\id_\bot}
}
        { \itmor{\id_\bullet} \vdash \ress{\rop(\varphi)} :
\itmor{\id_\bot} }
$}
\and
\scalebox{.8}{$
\inferrule
        { \itmor{\Omega} \vdash \ress{\varphi} : \itmor{\id_\wn} }
        { \itmor{\Omega} \vdash \ress{\rop(\varphi)} : \itmor{\id_\wn}
}
$}
\and
\scalebox{.8}{$
\inferrule
        { \itmor{\Omega} \vdash \ress{\varphi} : \itmor{\id_v} }
        { \itmor{\Omega} \vdash \ress{\rop(\varphi)} :
\itmor{\id_{\rop(v)}} }
$}
\end{mathpar}
\caption{Typing rules for symmetries between approximants}
\label{fig:typ_symap}
\end{figure}
In this figure, we use some new notations for symmetries. First, assume
that we have
\[
\itmor{\gamma} = \itmrefinfj{\pair{\gamma_i}_{i\in
I}^{\pi}}{\pair{\alpha'_i}_{i\in I'}}{\pair{\alpha_i}_{i\in I}}\,,
\qquad
\itmor{\nu} = \itmrefinfj{\pair{\nu_j}_{j\in
J}^{\varpi}}{\pair{\beta'_j}_{j\in J'}}{\pair{\beta_j}_{j\in J}} 
\]
two symmetries, then we set
$\itmor{\gamma \star \nu} = 
\itmrefinfj{\pair{\mu_k}_{k\in [I,J]}^{[\pi, \varpi]}}
{\pair{\alpha'_i}_{i\in I'}\star \pair{\beta'_j}_{j\in
J'}}{\pair{\alpha_i}_{i\in I} \star \pair{\beta_j}_{j\in J}}$
defined as expected. For the $n$-ary version, assume we have
$\itype{\pair{\pair{\alpha_{i,j}}_{j\in J'_i}}_{i\in I'}}$
and $\itype{\pair{\pair{\beta_{i,j}}_{j \in J_i}}_{i \in I}}$
doubly indexed families, with $\pi : I \bij I'$, and for each $i\in I$ a
symmetry
$\itmrefinfj{\gamma_i}{\pair{\alpha_{\pi(i),j}}_{j\in
J'_{\pi(i)}}}{\pair{\beta_{i,j}}_{j\in J_i}}$. 

We then define the
symmetry
$\itmrefinfj{\star_\pi \gamma_i}{\pair{\alpha_{\pi(i),j}}_{\pair{i, j}
\in \Sigma_{i\in I'} J'_i}}{\pair{\beta_{i,j}}_{\pair{i,j} \in
\Sigma_{i\in I} J_i}}$ as
\[
\itmor{\star_\pi \gamma_i} = 
\itmrefinfj{\pair{\theta_{i,j}}_{\pair{i,j} \in
\Sigma_{i\in I} J_i}^{\pair{\pi, (\varpi_i)_{i\in I}}}}
{\star_{i\in I'} \pair{\alpha_{i,j}}_{j\in J'_i}}
{\star_{i\in I} \pair{\beta_{i,j}}_{j\in J_i}}\,,
\]
where
$\itmor{\gamma_i} = 
\itmor{\pair{\theta_{i,j}}_{j \in J_i}^{\varpi_i}}$ for $\varpi_i :
J_i \bij J'_{\pi(i)}$ and $\itmrefinfj{\theta_{i,j}}{\alpha_{\pi(i),
\varpi_i(j)}}{\beta_{i,j}}$; and where the bijection $\pair{\pi,
(\varpi_i)_{i\in I}} : \Sigma_{i\in I} J_i \bij \Sigma_{i\in I'} J'_i$
is defined as $\pair{\pi, (\varpi_i)_{i\in I}}\pair{i,j} =
\pair{\pi(i), \varpi_i(j)}$.

Figure \ref{fig:typ_symap} also involves symmetries between icontexts.
A \textbf{context symmetry}
$\itmrefinfj{\Omega}{\Theta}{\Theta'}$
comprises a symmetry
$\itmrefinfj{\Omega(x)}{\Theta(x)}{\Theta'(x)}$ for every variable $x$
-- it inherits from icontexts the property that it is empty almost
everywhere. Finally, the star operations defined just above are
generalized to context symmetries variable-wise. If $\Gamma$ is a PCF
context and $\itype{\Theta}$ is an icontext, we write
$\itype{\Theta} \refinl \Gamma$ if for all variable $x$ for which
$\itype{\Theta(x)}$ is non-empty, then $(x : A) \in \Gamma$ for some
type $A$ and we have $\itype{\Theta(x)} \refinl A$ -- we say that
$\itype{\Theta}$ \textbf{refines} $\Gamma$. Finally, we write
$\ITypes(\Gamma)$ for the groupoid having as objects the icontexts
refining $\Gamma$, and as morphisms the context symmetries between those.
\begin{figure}
\begin{minipage}{.48\linewidth}
\[
\scalebox{.8}{$
\begin{array}{rcl}
\dom(\ress{\varphi\,\vec{\psi}}) &=&
\rest{\dom(\ress{\varphi})\,\dom(\ress{\vec{\psi}})}\\
\dom(\ress{\lambda x.\,\varphi}) &=&
\rest{\lambda x.\,\dom(\ress{\varphi})}\\
\dom(\ress{x}_{\itmor{\phi}}) &=&
\rest{x}_{\itype{\dom(\itmor{\phi})}}\\
\dom(\ress{\ite{\varphi}{\psi_1}{\psi_2}}) &=&
\rest{\ite{\dom(\ress{\varphi})}{\dom(\ress{\psi_1})}{\dom(\ress{\psi_2})}}\\
\dom(\ress{\rop(\varphi)}) &=& \rest{\dom(\ress{\varphi})}\\
\dom(\ress{\pair{\varphi_i}_{i\in I}^\pi}) &=& 
\rest{\pair{\dom(\ress{\varphi_{\pi^{-1}(j)}})}_{j \in \cod(\pi)}}
\end{array}$}
\]
\end{minipage}
\hfill
\begin{minipage}{.48\linewidth}
\[
\scalebox{.8}{$
\begin{array}{rcl}
\cod(\ress{\varphi\,\vec{\psi}}) &=&
\rest{\cod(\ress{\varphi})\,\cod(\ress{\vec{\psi}})}\\
\cod(\ress{\lambda x.\,\varphi}) &=&
\rest{\lambda x.\,\cod(\ress{\varphi})}\\
\cod(\ress{x}_{\itmor{\phi}}) &=&
\rest{x}_{\itype{\cod(\itmor{\phi})}}\\
\cod(\ress{\ite{\varphi}{\psi_1}{\psi_2}}) &=&
\rest{\ite{\cod(\ress{\varphi})}{\cod(\ress{\psi_1})}{\cod(\ress{\psi_2})}}\\
\cod(\ress{\rop(\varphi)}) &=& \rest{\cod(\ress{\varphi})}\\
\cod(\ress{\pair{\varphi_i}_{i\in I}^\pi}) &=& 
\rest{\pair{\cod(\ress{\varphi_{i}})}_{i \in I}}
\end{array}$}
\]
\end{minipage}
\caption{Domain and codomain of symmetries of approximants}
\label{fig:dom_cod_sym}
\end{figure}

\paragraph{Reconstructing the Span.} A single symmetry $\ress{\varphi}$ is
\textbf{well-typed} if we have
$\itmor{\Omega} \vdash \ress{\varphi} : \itmor{\phi}$ for some $\itmor{\Omega}$
and~$\itmor{\phi}$. Again we then observe that $\itmor{\Omega}$, $\itmor{\phi}$
(and the typing derivation) are uniquely determined from~$\ress{\varphi}$ and
write $\itmor{\ctx}(\ress{\varphi}) = \itmor{\Theta}$ and
$\itmor{\typ(\ress{\varphi})} = \itmor{\phi}$. In the typing rules of Figure
\ref{fig:typ_symap} we omit the approximants related by the symmetries, but
those can be recovered deterministically via the rules in
Figure~\ref{fig:dom_cod_sym} along with
$\dom(\ress{a}) = \cod(\ress{a}) = \rest{a}$ for
$\ress{a} = \ress{\bot}, \ress{\ttrue}, \ress{\tfalse}, \ress{\val{n}}$. We
write $\resm{\varphi}{m}{n}$ to mean that $\ress{\varphi}$ is a symmetry between
approximants with $\dom(\ress{\varphi}) = \rest{m}$ and
$\cod(\ress{\psi}) = \rest{n}$. Wrapping up:

\begin{proposition}
Let $\Gamma \vdash M : A$ be a term of PCF.
The structure having \emph{(1)} as objects, those well-typed
approximants $\rest{m}$ such that $\rest{m} \refinl M$, ordered by
$\oleq$; \emph{(2)} as morphisms from $\rest{m}$ to $\rest{n}$, those
well-typed symmetries such that $\resm{\varphi}{m}{n}$, ordered by
$\mleq$; forms an ordered groupoid written $\ITypes(M)$.
\end{proposition}
\begin{proof}
The identity symmetries are exactly those involving no symmetries in
the construction~$\ress{\pair{\varphi_i}_{i\in I}^\pi}$ -- for those,
it is immediate that $\rest{\dom(\ress{\varphi})} =
\rest{\dom(\ress{\varphi})}$ and that there is exactly one such
$\resm{\varphi}{\rest{m}}{\rest{m}}$ for each $\rest{m} \in
\ITypes(M)$, written $\ress{\id_{\rest{m}}}$. The \textbf{inverse}
operation $\ress{\varphi^{-1}}$ is defined directly by induction on
$\ress{\varphi}$, preserving all constructors except for
$\ress{\pair{\varphi_i}_{i\in I}^\pi}^{-1} =
\ress{\pair{\varphi_{\pi^{-1}(j)}^{-1}}_{j\in \cod(\pi)}^{\pi^{-1}}}$.

Composable symmetries all have the same shape and again the definition
of composition preserves all constructors in the obvious way, with only
notable case being:
$\ress{\pair{\varphi_j}_{j\in J}^\varpi} \circ \ress{\pair{\psi_i}_{i\in
I}^\pi}
= 
\ress{\pair{\varphi_{\pi(i)} \circ \psi_i}_{i\in I}^{\varpi\circ
\pi}}$.

The axioms of an ordered groupoid follow from routine verifications.
\end{proof}

This ordered groupoid $\ITypes(M)$ will be the head of the span
interpreting $\Gamma \vdash M : A$. We may now reconstruct a span by
adjoining it adequate display maps, monotone functors
$\display_{\Gamma} : \ITypes(M) \to \ITypes(\Gamma)$ and
$\display_A : \ITypes(M) \to \ITypes(A)$
but this is implicit in our definition of typing of
approximants and their symmetries: if
$\itype{\Theta} \vdash \rest{m} : \itype{\alpha}$
and $\itmor{\Omega} \vdash \ress{\varphi} : \itmor{\psi}$
are respectively an object and a morphism of $\ITypes(M)$ then we set
their display as
$\display_\Gamma(\rest{m}) = \itype{\Theta}$, 
$\display_A(\rest{m}) = \itype{\alpha}$,
$\display_\Gamma(\ress{\varphi}) = \itmor{\Omega}$ and
$\display_A(\ress{\varphi}) = \itmor{\psi}$.

\begin{proposition}\label{prop:synt_span}
The data above forms a span of ordered groupoids:
$\ITypes(\Gamma) \stackrel{\display_\Gamma}{\ot} \ITypes(M)
\stackrel{\display_A}{\to} \ITypes(A)$.
\end{proposition}

Although we did not show that this satisfies all conditions (\emph{e.g.} with
respect to the biorthogonality construction) for a morphism of
$\NegOThin$, we shall be able to prove that this is the same span of
re-groupoids as $\intr{M}$ (up to canonical
isomorphism), inheriting all these semantic properties.

\subsection{The Coincidence Theorem} We now relate the
ordered groupoids $\intr{M}$ and $\ITypes(M)$ in a way compatible with
the display maps. 

\subsubsection{Managing the Context.} Recall from Section
\ref{subsec:intr_pcf} that a context $\Gamma = x_1 : A_1, \ldots, x_n :
A_n$ is interpreted in $\NegOThin$ as an $n$-ary cartesian product
$\intr{\Gamma} = \intr{A_1} \with \ldots \with \intr{A_n}$, and
$\intr{M}$ is a span
$\oc \intr{\Gamma} \ot \intr{M} \to \intr{A}$
which is similar to Proposition \ref{prop:synt_span}, with a 
difference: the exponential modality is outside $\intr{\Gamma}$ whereas
in Proposition \ref{prop:synt_span} we have $\ITypes(\Gamma) \iso \oc
\ITypes(A_1) \tensor \ldots \tensor \oc \ITypes(A_n)$ (recalling from
Proposition \ref{prop:iso_it_intr}) that for $\intr{A_i} \iso
\ITypes(A_i)$ for all $1 \leq i \leq n$). This does not seem
fundamental because for any $A$ and $B$ the groupoids $\oc (A
\with B)$ and $\oc A \tensor \oc B$ are equivalent. But as we are
seeking a stricter \emph{isomorphism} of spans, this equivalence is
insufficient to move transparently between them.

For any $\Gamma = x_1 : A_1, \ldots, x_n : A_n$, write
$\rintr{\Gamma} = \oc \intr{A_1} \tensor \ldots \tensor \oc
\intr{A_n}$. We have
$\bar{s}_\Gamma : \oc \intr{\Gamma} \to \rintr{\Gamma}$
a (monotone) functor defined via the Seely
equivalence, sending $(c_k)_{k\in K}$ to $((a^1_i)_{i\in
I_1}, \ldots, (a^n_i)_{i\in I_n})$ for $I_j$ the subset of $K$
s.t. $c_j$ is in $A_j$, and $a^j_i$ is $c_i$ (modulo the obvious
injection). By Proposition \ref{prop:iso_it_intr}:

\begin{proposition}
For any PCF context $\Gamma$, there is an iso of ordered
groupoids
$\kappa_\Gamma : \rintr{\Gamma} \iso \ITypes(\Gamma)$.
\end{proposition}


\subsubsection{The Coincidence Theorem.} We can finally show by
induction on $M$ (see Appendix \ref{app:coincidence_thm}):

\begin{theorem}\label{thm:main2}
Let $\Gamma \vdash M : A$ be a term of PCF.
Then, there is an isomorphism of ordered groupoids $\kappa_M : \intr{M}
\iso \ITypes(M)$ preserving labels, making the following diagram
commute:
\[
\xymatrix@R=8pt{
\rintr{\Gamma} 
        \ar[d]_{\kappa_\Gamma}&
\oc \intr{\Gamma}_{\NegOThin}
        \ar[l]_{\bar{s}_\Gamma}&
\intr{M}_{\NegOThin}
	\ar[l]_{\display^{\intr{M}}_\Gamma}
        \ar[rr]^{\display^{\intr{M}}_A}
        \ar[d]^{\kappa_M}&&
\intr{A}_{\NegOThin}
	\ar[d]^{\kappa_A}\\
\ITypes(\Gamma)&&
\ITypes(M)
        \ar[ll]_{\display^M_\Gamma}
        \ar[rr]^{\display^M_A}&&
\ITypes(A)
}
\]
\end{theorem}

Together with Theorem \ref{thm:main1}, this yields an isomorphism
between the ordered span of groupoids obtained syntactically via an
intersection type system for PCF, and that obtained via
thin concurrent games.
%
From this, our intersection type system inherits properties from the
game semantics. For instance as the game semantics is known to be
adequate \cite{DBLP:journals/lmcs/CastellanC24}, it follows that so is
the intersection type system: if $\vdash M : \tbool$, we have $M \eval
v$ iff $\ITypes(M)$ has an element $\vdash \rest{m}: \itype{\ttrue}$.

\subsection{Example}

Consider the term
$f : \tbool \tto \tbool \vdash M = f\,(f\,\ttrue) : \tbool$.  The interpretation
of $M$ in thin concurrent games is an (infinite) event structure of a specific
shape: it is a tree whose branches follow the syntactic structure of (the PCF
Böhm tree of) $M$. We focus on one particular type of branch, pictured in
Figure \ref{fig:typ_branch}.  
\begin{figure}
\begin{minipage}{.3\linewidth}%
\[
\scalebox{.7}{$
\xymatrix@R=4pt@C=0pt{
\mathbf{B} &\to& \mathbf{B} &\vdash& \mathbf{B}\\
&&&& \mathbf{q}^-
	\ar@{-|>}[dll]\\
&&\mathbf{q}^+_{[\inl{0}]}
	\ar@{-|>}[dll]
	\ar@{.}@/^/[urr]\\
\mathbf{q}^-_{i}
	\ar@{-|>}[drr]
	\ar@{.}@/^/[urr]\\
&&\mathbf{q}^+_{[\inr{\pair{i,[\inl{0}]}}]}
	\ar@{-|>}[dll]
	\ar@{.}@/_/[uuurr]\\
\mathbf{q}^-_j
	\ar@{-|>}[d]
	\ar@{.}@/^/[urr]\\
\ttrue^+\ar@{.}@/^/[u]
}$}
\]
\caption{A typical branch}%
\label{fig:typ_branch}%
\end{minipage}%
\hfill
\begin{minipage}{.4\linewidth}%
\[
\scalebox{.7}{$
\xymatrix@R=4pt@C=-2pt{
&\mathbf{B} && \to && \mathbf{B} && \vdash && \mathbf{B} \\
&&&&&&&&& \mathbf{q}^- \ar@{.}@/_/[dllll]
\ar@{.}@/^/[dddlll]
\ar@{.}@/_/[dddlllll]
\ar@{-|>}[dllll]\\
&&&&& \mathbf{q}^+_{[\inl{0}]}	\ar@{-|>}[dlll]
\ar@{-|>}[dlllll]
\ar@{.}@/^/[dlll]
\ar@{.}@/_/[dlllll]\\
\mathbf{q}^-_0 \ar@{-|>}[drrrr] && \mathbf{q}^-_1 \ar@{-|>}[drrrr] \\
&&&& \mathbf{q}^+_{[\inr{\pair{0,[\inl{0}]}}]\!\!\!\!\!\!\!\!\!\!\!\!\!\!\!\!} \ar@{-|>}[dllll] \ar@{.}@/_/[dllll] &&
\mathbf{q}^+_{[\inr{\pair{1,[\inl{0}]}}]\!\!\!\!\!\!\!\!\!\!\!\!\!\!\!\!} \\
\mathbf{q}^-_0 \ar@{-|>}[d] \ar@{.}@/_/[d]\\
\ttrue^+
}$}
\]
\caption{A configuration}%
\label{fig:ex_config}%
\end{minipage}%
\hfill
\begin{minipage}{.3\linewidth}%
\[
\scalebox{.7}{$
\xymatrix@R=13pt@C=0pt{
\mathbf{B} &\to& \mathbf{B} &\vdash& \mathbf{B}\\
&&&& \mathbf{q}^-
        \ar@{-|>}[dll]\\
&&\mathbf{q}^+_{[\inl{0}]}
        \ar@{-|>}[dll]
        \ar@{.}@/^/[urr]\\
\mathbf{q}^-_{0}
        \ar@{-|>}[drr]
        \ar@{.}@/^/[urr]\\
&&\mathbf{q}^+_{[\inr{\pair{0,[\inl{0}]}}]}
        \ar@{.}@/_/[uuurr]
}$}
\]
\caption{Another configuration}%
\label{fig:ex_conf_2}%
\end{minipage}
\end{figure}
Here, $i$ and $j$ are arbitrary natural numbers (there is such a
branch for every $i, j \in \N$), and $[-] : \N + \N \bij \N$ and
$\pair{-, -} : \N \times \N \bij \N$ are the bijections fixed in
Section \ref{subsubsec:seely_thin}, also involved in the game semantics
interpretation. The strategy $\intr{M}_{\TCG^-}$ is an event structure
whose configurations patch together multiple instances (for specific
$i, j \in \N$) of branches such as the one displayed in Figure
\ref{fig:typ_branch}. For instance, one may obtain in this way the
configuration displayed in Figure \ref{fig:ex_config}.

This configuration corresponds to the approximant
$\rest{m} = \rest{f_{\itype{\pair{\wn_0,\wn_1} \lin \wn}}
            \pair{(f_{\itype{\pair{\ttrue_0} \lin \wn}}
              \pair{\rttrue_0})_0, (f_{\itype{\pair{} \lin \wn}}
\pair{})_1}}$ through our correspondence,
in which one may recognize the same two branches as in Figure
\ref{fig:ex_config}: the argument to the first $f$ is duplicated, one
copy receiving one $\ttrue$ and the other receiving nothing. To show
that this is valid we must derive a few judgments: \emph{(1)} that
$\rest{m}$ refines $M$; \emph{(2)} that this is well typed in the
intersection type system; and \emph{(3)} that the intersection type
judgment refines the simple type judgment $f : \tbool \tto \tbool
\vdash \tbool$. For \emph{(1)}, it is immediate that $\rest{m} \refinl
M$ (Figure \ref{fig:refn_approx}). For \emph{(2)}, we show the
derivation in Figure \ref{fig:ex_derivation} using rules from Figure
\ref{fig:typ_approx}. Finally, \emph{(3)} is also immediate, requiring
to check a refinement relation $\itype{\alpha} \refinl \tbool \tto
\tbool$ which is immediate (using rules from Figure
\ref{fig:refinement}).
\begin{figure}
    \begin{scprooftree}{.591}
         \AxiomC{ }
          \UnaryInfC{ $f : \itype{ \pair{(\pair{\wn_0,\wn_1} \lin \wn)_0}}
            \vdash \rest{f_{\itype{\pair{\wn_0, \wn_1} \lin \wn}}} :
            \itype{\pair{\wn_0,\wn_1} \lin \wn}
          $} 
          \AxiomC{ }
              \UnaryInfC{ $f : \itype{\pair{(\pair{\ttrue_0} \lin \wn)_0}}
                \vdash \rest{f_{\itype{\pair{\ttrue_0} \lin \wn}}} :
                \itype{\pair{\ttrue_0} \lin \wn }$}
              
              \AxiomC{}
                \UnaryInfC{ $\itype{\bullet} \vdash \rest{\rttrue} : \itype{\ttrue} $ }
              \UnaryInfC{ $\itype{\bullet} \vdash \rest{\pair{\rttrue_0} :
                  \itype{\pair{\ttrue_0}}}$}
            \BinaryInfC{$ f : \itype{\pair{(\pair{\ttrue_0} \lin \wn)_{[\inl{0}]}}}
              \vdash \rest{f_{\itype{\pair{\ttrue_0} \lin \wn}}
                \pair{\rttrue_0}} : \itype{\wn}$
            } 
            
              \AxiomC{ }
              \UnaryInfC{$ f : \itype{\pair{(\pair{} \lin \wn)_0}}
                \vdash \rest{f_{\itype{{\pair{} \lin \wn}}}} : \itype{\pair{}
                  \lin \wn}$}
              \AxiomC{}
              \UnaryInfC{$ \itype{\bullet} \vdash \rest{\pair{}} : \itype{\pair{}}$}
            \BinaryInfC{$ f : \itype{\pair{(\pair{} \lin \wn)_{[\inl{0}]}}}
              \vdash \rest{f_{\itype{\pair{} \lin \wn}} \pair{}} :
              \itype{\wn}$}
          \BinaryInfC{ $f : \itype{\pair{
                (\pair{\ttrue_0} \lin ?)_{\pair{0,[\inl{0}]}},
                (\pair{} \lin ?)_{\pair{1,[\inl{0}]}}}}
            \vdash \rest{\pair{(f_{\itype{\pair{\ttrue_0} \lin \wn}}
                \pair{\rttrue_0})_0, (f_{\itype{\pair{} \lin \wn}} \pair{})_1}} :
            \itype{\pair{\wn_0,\wn_1}}$}
        \BinaryInfC{$f : \itype{\pair{
              (\pair{\wn_{0}, \wn_{1}} \lin \wn)_{[\inl{0}]},
              (\pair{\ttrue_0} \lin
              \wn)_{[\inr{\pair{0,[\inl{0}]}}]},
              (\pair{} \lin \wn)_{[\inr{\pair{1,[\inl{0}]}}]}}}
          \vdash \rest{
            f_{\itype{\pair{\wn_0,\wn_1} \lin \wn}}
            \pair{(f_{\itype{\pair{\ttrue_0} \lin \wn}}
              \pair{\rttrue_0})_0, (f_{\itype{\pair{} \lin \wn}} \pair{})_1}} :
          \itype{\wn}$}
    \end{scprooftree}
\caption{Example derivation in the intersection type system}
\label{fig:ex_derivation}
\end{figure}

Likewise, the configuration in Figure \ref{fig:ex_conf_2} corresponds
to the typed approximant
\[
f : \itype{\pair{
              (\pair{\wn_{0}} \lin \wn)_{[\inl{0}]},
              (\pair{} \lin
              \wn)_{[\inr{\pair{0,[\inl{0}]}}]}}}
\vdash 
\rest{m'} = 
\rest{f_{\itype{\pair{\wn_0} \lin \wn}}
            \pair{(f_{\itype{\pair{} \lin \wn}})_0}
              \pair{}}
:
\itype{\wn}
\]
and the inclusion of Figure \ref{fig:ex_conf_2} into Figure
\ref{fig:ex_config} is reflected by the derivable relation $\rest{m'}
\oleq \rest{m}$.

It may be interesting to also look at the non-normal term 
$N = f : \tbool \tto \tbool \vdash (\lambda g^{\tbool \tto
\tbool}.\,g\,(g\,(\ttrue))\,f : \tbool$.
As $N$ reduces to $M$, their interpretations should be suitably
isomorphic. Indeed, we can derive
\[
\begin{array}{l}
f : \itype{\pair{
              (\pair{\wn_{0}, \wn_{1}} \lin \wn)_{[\inr{\pair{[\inl{0}],0}}]},
              (\pair{\ttrue_0} \lin
              \wn)_{[\inr{\pair{[\inr{\pair{0,[\inl{0}]}}],
                          0}}]},
              (\pair{} \lin \wn)_{[\inr{\pair{[\inr{\pair{1,[\inl{0}]}}], 0}}]}
            }}\\
\hspace{40pt}
          \vdash \rest{n} = \rest{(\lambda g.\,g
            \pair{(g \pair{\rttrue_0})_0,
              (g \pair{})_1})
            \pair{f_{[\inl{0}]}, f_{[\inr{\pair{0,[\inl{0}]}}]},
              f_{[\inr{\pair{1,[\inl{0}]}}]}}} : \itype{\wn}
\end{array}
\]
omitting the intersection type annotations on variables to alleviate notations.
Its intersection type is the same as $\rest{m}$, but only once the copy indices
are suitably changed. It is tempting to attempt to define a reduction $\rest{n}
\leadsto \rest{m}$, but there does not seem to be a route for a direct syntactic
definition as it would not even preserve the types. Indeed, the cartesian
closed structure of ordered thin spans together with Theorem
\ref{thm:main2} only associate with the $\beta$-reduction $N \leadsto M$ a
\emph{weak isomorphism} $\ITypes(M) \iso \ITypes(N)$, meaning that the
intersection is only preserved \emph{up to symmetry}. And one can indeed
construct, via Figure \ref{fig:itypes_mor}, a symmetry relating the respective
intersection types of $\rest{m}$ and $\rest{n}$.

With this example, we see how our intersection type system may be used
as a syntactic proxy for the game interpretation of specific programs.
Proving formally that a certain play (or configuration) is in the game
interpretation of a term -- \emph{e.g.} proving that the configuration
in Figure \ref{fig:ex_config} is in the interpretation of $M$ in
$\TCG^-$ -- is surprisingly hard. It is almost never done in detail in the
literature. This is because a play (or configuration) in the
composition of two strategies is not local: it is not a pair of plays,
but rather an interaction, an ordered structure switching arbitrarily
many times between the two components. In contrast, via our
correspondence, proving that a program may reach a certain state in
thin concurrent games is easy: we just have to exhibit a derivation.

\subsection{On Syntactic Properties and Adequacy}

Can we use our type system to prove properties, such as \emph{e.g.} adequacy for
the games model?

Usually, resource terms or
non-idempotent intersection type systems have a self-contained
rewriting theory linked to operational evaluation of the source
language via a soundness result. This turns them into a powerful notion
of finite approximants of the possibly infinite behavior of programs,
as illustrated by Barbarossa and Manzonetto
\cite{DBLP:journals/pacmpl/BarbarossaM20}.
In contrast, rigid intersection type systems or rigid resource terms do
not have a well-behaved and self-contained rewriting theory. The natural reduction
on rigid resource terms is not confluent
\cite{DBLP:journals/lmcs/OlimpieriA22}, and subject reduction fails on the nose
for rigid intersection types as illustrated above. Thus, our system
should not be regarded as a complete standalone syntactic theory, but rather as
syntactic sugar from the model of \emph{ordered thin spans}. Indeed, in those, 
the expected semantic properties do hold (from the cartesian closed
structure) once \emph{symmetry} is adequately taken into account, as illustrated
in our example above.

For instance, rather than inheriting adequacy of our type system from game
semantics as presented above, we can establish it directly on the typing system
relying on the cartesian closed structure of thin spans, and then transfer it to
game semantics. Alternatively, we could also use these semantic properties to
connect our rigid resource terms to a non-rigid resource calculus for PCF with
a better-behaved rewriting theory, and use it to prove adequacy by syntactic
means.

\section{Conclusion}

We have captured the concurrent game semantics of PCF with a
non-idempotent intersection type system, via a
new model called ordered thin spans of groupoids. All the components of the
concurrent games interpretation, including time and symmetries,
are reconstructed syntactically.

\paragraph{Related Works.} There is currently an intense activity around
\emph{categorical relational models}, starting with Fiore et al.'s
\emph{generalized species of structure} \cite{fiore2008cartesian}. On the one
hand, those enjoy a genuine bicategorical structure giving a semantic account
not only of programs, but also of \emph{reduction sequences}
\cite{DBLP:journals/mscs/FioreS21}. On the other hand, they are
``proof-relevant'' in that they keep distinct witnesses for separate executions
reaching the same state; this can be useful as providing precise notions of
program approximations \cite{DBLP:journals/pacmpl/KerinecMO23} and readily
supports \emph{weighted} extensions for quantitative
effects~\cite{DBLP:conf/lics/TsukadaAO18}. It was remarked first by Tsukada and
Ong \cite{DBLP:conf/lics/TsukadaAO17} and elaborated further by Olimpieri
\cite{ol:intdist} that the interpretation of $\lambda$-terms in generalized
species could be represented by a \emph{rigid} intersection type system,
\emph{i.e.} using sequences rather than multisets. For species the resulting
typing systems have rules carrying explicitly symmetries inside derivations; in
contrast Clairambault and Forest showed~\cite{DBLP:conf/lics/ClairambaultF24}
that \emph{thin spans} could be represented via a \emph{naive} rigid type
system, only replacing multisets with sequences with no further change. This is
our closest related work: our contribution with respect to
\cite{DBLP:conf/lics/ClairambaultF24} is enriching the model construction with a
partial order dealing with time, defining an interpretation of PCF, and
establishing the connection with thin concurrent games.

Our work also relates to another line of work linking game
semantics to intersection type systems and Taylor expansion of 
$\lambda$-terms. The first such connection seems to be due to Di
Gianantonio and Lenisa \cite{DBLP:conf/csl/GianantonioL13} who showed that the
innocent game semantics for unary PCF can be reconstructed from an intersection
type system, encoding the causal information via indices on atoms. Our results
are in essence a more expressive, categorified version of theirs, though there are
also fundamental differences -- notably, we do not rely on sequentiality or
innocence, and our rigid and proof-relevant setting ensures
that the indirect encoding of the causal information is not needed.  The
connection with the Taylor expansion of $\lambda$-terms was first discovered by
Tsukada and Ong \cite{DBLP:conf/lics/TsukadaO16} who observed a bijection
between resource terms (also known to correspond to derivations in
non-idempotent intersection type systems) and plays in Hyland-Ong games up to
homotopy equivalence. This was elaborated further by Blondeau-Patissier et al.
\cite{DBLP:journals/lmcs/BlondeauPatissierCA25} to account for the dynamics of
resource terms. Our final results elaborate a \emph{rigid} account of this
connection also accounting for time. 

Finally, an inspiration as a categorified relational model handling time is
Melliès's \emph{template games}~\cite{DBLP:journals/pacmpl/Mellies19}. Rather
than through a partial order, Melliès represents computational steps as
morphisms in a transition system regarded as a category. The two approaches may
be related since an re-groupoid induces a category as in Section
\ref{subsubsec:ext_rest}; but the precise connection is left for future work.

\paragraph{Future Work.} We expect this model to be useful in a number of
directions. First of all, we expect that it should be immediate to extend it to deal
with quantitative effects such as probabilistic
\cite{DBLP:conf/lics/CastellanCPW18} or quantum
\cite{DBLP:journals/pacmpl/ClairambaultVW19} primitives -- indeed, the weighting
process used in thin concurrent games to deal with these primitives can be
directly mimicked in ordered thin spans through our correspondence. With some
further work, we also expect to be able to reproduce Paquet and Winskel's
methodology for modeling continuous probabilistic programming in thin concurrent
games \cite{DBLP:journals/entcs/PaquetW18}.

We also expect to inherit from concurrent games a tight connection with
operational semantics for non-deterministic or branching primitives. In
particular, we aim for a denotational semantics which is also in weak
bisimulation with the operational LTS. This was previously done in concurrent
games, but only for an affine language \cite{DBLP:conf/fossacs/CastellanCHW18}:
indeed, recording the branching point requires a subtle change to the hiding
mechanism of game semantics that was never developed in the presence of
symmetry. In contrast, a generalization of this result in ordered thin spans
seems direct.

In short, we expect ordered thin spans and their syntactic representation to
enjoy most benefits usually offered by thin concurrent games (support for
quantitative
effects\cite{DBLP:conf/lics/CastellanCPW18,DBLP:journals/entcs/PaquetW18,DBLP:journals/pacmpl/ClairambaultVW19},
connection with standard denotational models
\cite{DBLP:conf/lics/ClairambaultOP23,DBLP:conf/lics/Clairambault25}, proximity
with operational semantics \cite{DBLP:conf/fossacs/CastellanCHW18}), while
avoiding their combinatorial complexity. 
A good measure of success would be more conceptual proofs of theorems needing a
fine, branching-aware understanding of the link between 
operational and denotational semantics, such as Ehrhard's result linking the
expectancy of computation time for probabilistic PCF to the derivative of the
interpretation in probabilistic coherence spaces
\cite{DBLP:journals/lmcs/Ehrhard22}.

Finally, our link between concurrent games and thin spans for PCF exploits the
fact that the strategies for PCF are \emph{visible}, and that as such
they compose \emph{without deadlock}. A more challenging 
future direction is to accommodate into the present
setting languages with non-commutative effects, such as featuring shared
state or message passing, where composition is sensitive
to deadlocks.


\section*{Disclosure of Use of AI in Research}

The authors of the present paper declare that no AI tool was used in the context
of this work, neither when doing the research nor when writing the paper.

\section*{Data Availability Statement}

This paper presents a mathematical development. The research involved no data or
software development, and the results have not been formalized in a proof
assistant.

\begin{acks}
We are thankful to the anonymous reviewers for useful comments and
suggestions.
This work is supported by the PEPR integrated project EPiQ ANR-22-PETQ-0007 part of
Plan France 2030.
\end{acks}

%


\bibliographystyle{ACM-Reference-Format}
\bibliography{main}

\ifpopl
\else

\clearpage
\appendix

%

\begin{center}
  \LARGE\sc APPENDIX
\end{center}

\bigbreak
\bigbreak

\newcommand\monunit{\mathrm{I}}
\newcommand\monlunit{\lambda}
\newcommand\monrunit{\rho}
\newcommand\monassoc{\alpha}
\newcommand\moncomm{\gamma}
\newcommand\cF{\mathcal{F}}
\newcommand\cG{\mathcal{G}}
\newcommand\wunit[1]{\operatorname{u}_{#1}}
\newcommand{\tperp}{\perp\!\!\!\!\perp}
\newcommand{\unif}[1]{\mathbf{U}_{#1}}
\newcommand{\thin}[1]{\mathbf{T}_{#1}}

\section{Definition of $\sim$-Categories}

\begin{definition}
  Given a $\sim$-category $\cC$, a \textbf{$\sim$-equivalence} between two objects $X$
  and $Y$ is a morphism $F \co X \to Y$ such that there exits $G \co Y \to X$
  such that $G \sthc F \sim \wunit{X}$ and $F \sthc G \sim \wunit{Y}$.
\end{definition}

\begin{definition}
  A $\sim$-functor $\cF \co \cC \to \cD$ between two categories $\cC$ and $\cD$ is
  the data of
  \begin{enumerate}
    \item an object $\cF(X) \in \cD$ for every object $X \in \cC$,
    \item a morphism $\cF(F) \co \cF(X) \to \cF(Y) \in \cD$ for every morphism
          $F \co X \to Y \in \cC$,
  \end{enumerate}
  such that
  \begin{enumerate}
    \item $\cF(F) \sim \cF(G)$ for all parallel $F,G \co X \to Y \in \cC$ such that
          $F \sim G$,
    \item $\cF(\wunit{X}) \sim \wunit{\cF(X)}$ for every $X \in \cC$,
    \item $\cF(G \sthc F) \sim \cF(G) \sthc \cF(F)$ for every
          $X \xto{F} Y \xto{G} Z \in \cC$.
  \end{enumerate}
\end{definition}

\begin{definition}
  A $\sim$-natural transformation $\alpha \co \cF \To \cG$ between two
  $\sim$-functors $\cF$ and $\cG$ is the data of morphisms
  $\alpha_X \co \cF(X) \to \cG(X)$ for every $X$, such that, for every
  $F \co X \to Y \in \cC$,
  \[
    \begin{tikzcd}
      \cF(X)
      \ar[r,"\cF(F)"]
      \ar[d,"\alpha_X"']
      \phar[rd,"{\sim}"]
      &
      \cF(Y)
      \ar[d,"\alpha_Y"]
      \\
      \cG(X)
      \ar[r,"\cG(F)"']
      &
      \cG(Y)
      \zbox.
    \end{tikzcd}
  \]
  When $\alpha_X$ is a $\sim$-equivalence for every $X \in \cC$, we say that
  $\alpha$ is $\sim$-natural equivalence.
\end{definition}

\begin{definition}
  A symmetric monoidal structure on a $\sim$-category $\cC$ is the data of:
  \begin{enumerate}
    \item an object $\monunit \in \cC$,
    \item a $\sim$-functor $(-)\otimes(-) \co \cC \times \cC \to \cC$,
    \item for all $A,B,C \in \cC$, morphisms 
          \begin{gather*}
          \monlunit_A \co \monunit \otimes A \to A\\
          \monrunit_A \co A \otimes \monunit \to A\\
          \monassoc_{A,B,C} \co (A \otimes B) \otimes C \to A \otimes (B \otimes C)\\
          \moncomm_{A,B} \co A \otimes B \to B \otimes A
          \end{gather*}
          forming together $\sim$-natural equivalences $\monlunit$, $\monrunit$,
          $\monassoc$,
  \end{enumerate}
  such that the usual coherences of monoidal categories are satisfied up to the
  $\sim$-relation\todo{détails, schéma}.
\end{definition}

\section{Extension and the Monotone Reindexation Property}
\label{subsec:ext_mrp}

\begin{proof}[Proof of Proposition \ref{prop:mon_rdx_suff}]
We resume the discussion where we were before Definition                    
\[
\varphi'' \circ \varphi' : s'_1 \sym_S s'_3\,,
\qquad
(\psi'')^{-1} \circ \psi' : t'_1 \sym_T t'_3
\]
candidate extensions for $\varphi$ and $\psi$, where $\varphi''$ and
$\psi''$ are obtained by the reindexation property. We mean to apply instead
the \emph{monotone} reindexation property. But in order to do that, we
must first ensure that $\id_b \mleq_B \theta$, where $b = u s_2 = v
t_2$. To justify that, note that $\varphi \mleq_S \varphi'$ and $\psi
\mleq_S \psi'$, so that $u \varphi \mleq_B u \varphi'$ and $v \psi
\mleq_B v \psi'$. But $u \varphi = v \psi$, so that
\[
\id_b = v \psi \circ (u \varphi)^{-1} \mleq_B v \psi' \circ (u
\varphi')^{-1} = \theta\,,
\]
so the hypothesis of the monotone reindexation property is satisfied,
which ensures that
\[
\id_{s_2} \mleq_S \varphi''\,,
\qquad
\id_{t_2} \mleq_T \psi''\,.
\]

Now remember that $\varphi'$ we constructed as an extension of
$\varphi$, and likewise $\psi'$ is an extension of $\psi$; so $\varphi
\mleq_S \varphi'$ and $\psi \mleq_T \psi'$. Hence by composition, we
obtain
\[
\varphi = \id_{s_2} \circ \varphi \mleq_S \varphi'' \circ \varphi'\,,
\qquad
\psi = \id_{t_2} \circ \psi \mleq_T (\psi'')^{-1} \circ \psi'
\]
as required, concluding the proof.
\end{proof}

\begin{proof}[Proof of Proposition \ref{prop:thin_mon_rdx}]
Consider $s\in S$ and $t \in T$ with $\display^S_B s = \display^T_B t = b$, extensions $s
\oleq_S s'$ and $t
\oleq_T t'$, and symmetry $\theta : \display^S_B s' \sym_B \display^T_B t'$ such that $\id_b
\mleq_B \theta$. By the polarized reindexation property, there are
(unique) $\varphi : s' \sym_S s''$ and $\psi : t'' \sym_T t'$ such that
$b'' = \display^S_B s'' = \display^T_B t''$, and $\theta = (\display^T_B
\psi) \circ (\display^S_B \varphi)$, and such that additionally
$\display^S_A \varphi$ is negative and $\display^T_C \psi$ is positive.

We need to prove that we have $\id_s \mleq_S \varphi$ and $\id_t
\mleq_T \psi$. Our strategy for that is to restrict $\varphi$ and
$\psi$ to $s$ and $t$, and show that by the uniqueness clause of the
polarized reindexation property, these restrictions must be $\id_s$ and
$\id_t$ respectively. Accordingly, call $\phi : s \sym_S s'''$ the restriction of
$\varphi$ to $s$ and $\varpi : t''' \sym_T t$ the co-restriction\footnote{The
restriction on the right, that one may obtain as the inverse of the
restriction of the inverse.} of $\psi$ to $t$. Now we have
\[
\display^S_B \phi \circ \id_b \circ \display^T_B \varpi
\quad \mleq_B \quad
\display^S_B \varphi \circ \theta^{-1} \circ \display^T_B \psi
\]
by horizontal composition, but the latter is $\id_{b''}$ by hypothesis,
so the former must be an identity by uniqueness in the
restriction condition. It follows that $\display^S_B \varpi \circ \display^T_B
\phi = \id_b$, so that $\varpi$, $\phi$ forms a solution to the
(trivial) reindexation problem given by $s, \id_b, t$. But actually it is
a solution to the \emph{polarized} reindexation problem: indeed,
$\display^S_A \phi$ is negative as a restriction of $\display^S_A
\varphi$ negative, and likewise $\display^T_C \varpi$ is positive. But
solutions to polarized reindexation problems are unique, and we also
have the trivial solution composed with $\id_s$ and $\id_t$. So by
uniqueness, we have $\phi = \id_s$ and $\varpi = \id_t$. And thus, as
claimed, we have indeed $\id_s \mleq_S \varphi$ and $\id_t \mleq_T
\psi$ as required, concluding the proof.
\end{proof}

\section{The Functor $\Famb$ on Ordered Groupoids}

\todo{pour que $\Famb$ soit définie pour tous les groupoïdes enracinés, il faut
  que la déf de enracinée demande que $\bot$ ne peut être symétrique que à lui
  même et avec $\id$}

\begin{definition}
  Let $A \in \ERGrp$. We write $\Famb(A)$ for the ordered groupoids defined by:
  \begin{center}
    \begin{tabular}{rp{10.3cm}}
      \emph{objects}& families $(a_i)_{i \in I}$ of non-bottom objects of $A$
                      indexed by $I \subseteq_f \N$;\\
      \emph{symmetries}& the symmetries between $(a_i)_{i\in I}$ and $(b_j)_{j\in J}$
                         are the pairs $(\pi,(f_j)_{j \in J})$, denoted
                         $(f_j)_{j \in J}^\pi$ such that $\pi \co J \cong I$ and
                         $f_j \co a_{\pi(j)} \to b_j \in A$ for every
                         $j \in J$;\\
      \emph{order on objects}&
                               $(a_i)_{i \in I} \oleq_{\Famb(A)} (b_j)_{j \in J}$
                               when $I \subseteq J$ and $a_i \oleq_A b_i$ for
                               every $i \in I$;
      \\
      \emph{order on morphisms}: &
                                   $(f_j)_{j\in J}^\pi \mleq_{\oc A} (g_k)_{k\in K}^\varpi$ iff $\pi
                                   \subseteq \varpi$ and for all $j \in J$, $f_j \mleq_A g_j$.
    \end{tabular}
  \end{center}
  Let $F \co A \to B \in \ERGrp$. We write $\Famb(F)$ for the monotone functor
  defined by
  \begin{center}
    \begin{tabular}{rp{11cm}}
      \emph{on objects}& $(a_i)_{i \in I}$ is mapped by $\Famb(F)$ to
                         $(F a_i)_{i \in \set{i' \in I, F a_{i'} \neq \bot_B}}$;\\
      \emph{on symmetries}& a symmetry
                            $(f_j)_{j \in J}^\pi \co (a_i)_{i \in I} \to (b_j)_{j \in J}$
                            is mapped to $(f_j)_{j \in J'}^{\pi'}$ with
                            $J' = \set{ j' \in J \mid F b_{j'} \neq \bot_B }$
                            and $\pi'$ the restriction of the bijection $\pi$ to
                            the codomain $J'$
    \end{tabular}
  \end{center}
  Let $\alpha \co F \To G \co A \to B\in \ERGrp$ be a coherent natural
  transformation. $\Famb(\alpha) \co \Famb(A) \to \Famb(B)$ is defined on
  $(a_i)_{i \in I} \in \Famb(A)$ by
  $\Famb(\alpha)_{(a_i)_{i\in I}} = (\alpha_{a_i})^{\id_{I'}}_{i \in I'}$ with
  $I' = \set{ i' \in I \mid F(a_i) \neq \bot_B }$.
\end{definition}

The actions of $\Famb$ on monotone functors $F \co A \to B$, more specifically
the action of $\Famb(F)$ on symmetries, and on coherent natural transformations
are well-defined because of the absence of symmetries between $\bot$ and other
elements in re-groupoids, as stated in the following proposition:
\begin{proposition}\label{prop:re-grp-no-sym-with-bot}
  Let $G$ be an re-groupoid. Given a symmetry $\theta \co \bot_G \simeq x$, we
  have $x = \bot_G$ and $\theta = \id_{\bot_G}$.
\end{proposition}

\begin{proof}
  By the axioms of re-groupoids, $\theta$ and $\id_{\bot_G}$ are both
  restrictions of $\theta$ along $\bot_G \le \bot_G$. By the unicity of
  restriction, we have $\theta = \id_{\bot_G}$.
\end{proof}

The following is a routine check from the definitions:
\begin{proposition}
  Given an re-groupoid $A$, $\Famb(A)$ is an re-groupoid.
\end{proposition}
  As a result, we obtain a $2$-functor $\Famb \co \ERGrp \to \ERGrp$.

The following restriction of $\Famb$ will be useful for the computation of
positive symmetries:
\begin{definition}
  Let $A \in \ERGrp$. We write $\Fambp(A)$ for the ordered groupoids defined by:
  \begin{center}
    \begin{tabular}{rp{10.3cm}}
      \emph{objects}& families $(a_i)_{i \in I}$ of non-bottom objects of $A$
                      indexed by $I \subseteq_f \N$;\\
      \emph{symmetries}& the symmetries $(a_i)_{i\in I}$ and $(b_j)_{j\in J}$
                         are the pairs $(\id_J,(f_j)_{j \in J})$, denoted
                         $(f_j)_{j \in J}^\pi$ such that $I = J$ and
                         $f_j \co a_{j} \to b_j \in A$ for every
                         $j \in J$;\\
      \emph{order on objects}&
                               $(a_i)_{i \in I} \oleq_{\Fambp(A)} (b_j)_{j \in J}$
                               when $I \subseteq J$ and $a_i \oleq_A b_i$ for
                               every $i \in I$;
      \\
      \emph{order on morphisms}: &
                                   $(f_j)_{j\in J}^{\id_J} \mleq_{\oc A} (g_k)_{k\in K}^{\id_K}$
                                   iff $J \subseteq K$ and for all $j \in J$, $f_j \mleq_A g_j$.
    \end{tabular}
  \end{center}
  Let $F \co A \to B \in \ERGrp$. We write $\Fambp(F)$ for the monotone functor
  defined by
  \begin{center}
    \begin{tabular}{rp{11cm}}
      \emph{on objects}& $(a_i)_{i \in I}$ is mapped by $\Fambp(F)$ to
                         $(F a_i)_{i \in \set{i' \in I, F a_{i'} \neq \bot_B}}$;\\
      \emph{on symmetries}& a symmetry
                            $(f_j)_{j \in J}^\pi \co (a_i)_{i \in I} \to (b_j)_{j \in J}$
                            is mapped to $(f_j)_{j \in J'}^{\pi'}$ with
                            $J' = \set{ j' \in J \mid F b_{j'} \neq \bot_B }$
                            and $\pi'$ the restriction of the bijection $\pi$ to
                            the codomain $J'$
    \end{tabular}
  \end{center}
  Let $\alpha \co F \To G \co A \to B\in \ERGrp$ be a coherent natural
  transformation. $\Fambp(\alpha) \co \Fambp(A) \to \Fambp(B)$ is defined on
  $(a_i)_{i \in I} \in \Fambp(A)$ by
  $\Fambp(\alpha)_{(a_i)_{i\in I}} = (\alpha_{a_i})^{\id_{I'}}_{i \in I'}$ with
  $I' = \set{ i' \in I \mid F(a_i) \neq \bot_B }$.
\end{definition}
The following is a routine check from the definitions:
\begin{proposition}
  Given an re-groupoid $A$, $\Fambp(A)$ is an re-groupoid.
\end{proposition}
As a result, we obtain a $2$-functor $\Fambp \co \ERGrp \to \ERGrp$. We write
$\Fambpemb \co \Fambp \To \Famb$ for the canonical embedding.

\section{The Pseudo-monad $\Famb$ on Ordered Groupoids}

In \Cref{text:seely-exponential}, a definition of the natural transformations $\eta \co \id_{\ERGrp} \To \Famb$ and $\mu \co \Famb \Famb \To \Famb$ was given.

\begin{proposition}\label{prop:famb-modifications}
  There are coherent modifications
  \begin{align*}
    \Delta \co &\mu \circ (\mu \Famb) \TO \mu \circ (\Famb\mu ) \co \Famb\Famb\Famb(-) \To \Famb(-) \\
    \Lambda \co &\mu \circ (\eta\Famb) \TO \unit{\Famb} \co \Famb \to \Famb\\
    R \co & \mu \circ (\Famb\eta) \TO \unit{\Famb} \co \Famb \to \Famb
  \end{align*}
  satisfying the adequate coherence conditions of pseudo-monads, namely
  MacLane's pentagon
  \[
    \begin{split}
      \phantom{\;=\;}(\mu \circ_1 (\Famb \Delta)) \circ_2 ((\Delta) \circ_1 (\Famb \mu \Famb)) \circ_2 (\mu \circ_1
        (\Delta\Famb))\\
      =
        ((\Delta) \circ_1 (\Famb\Famb\mu)) \circ_2 ((\Delta) \circ_1 (\mu\Famb\Famb))
    \end{split}
  \]
  and
  \begin{align*}
    (\mu \circ_1 (\Famb R))\circ_2 ((\Delta) \circ_1 (\Famb \eta \Famb))
    =
    \mu \circ_1 (\Lambda \Famb)
  \end{align*}
\end{proposition}
\begin{proof}
  Given $A \in \ERGrp$ and $x \in \Famb\Famb\Famb A$, we observe that the images
  of $x$ by the two functors $(\mu \circ (\mu \Famb))_A$ and
  $\mu \circ (\Famb\mu )$ are the same up to a canonical reindexing. This
  reindexing is moreover coherent relative to the two orders. This gives a
  coherent natural transformation
  $\Delta_A \co (\mu \circ (\mu \Famb))_A \To \mu \circ (\Famb\mu )_A \in \ERGrp$
  that is pointwise a simple reindexing of the indices of $\Famb$. The
  $\Delta_A$ are moreover natural w.r.t. functors $F \co A \to B$, so that we
  get a modification $\Delta$ as in the statement. Using a similar process we get $\Lambda$ and $R$ as in the statement. The coherence equalities are then verified by comparing the actions on the indices of the composition of modifications in the diagrams.
\end{proof}
In other words:
\begin{proposition}
  $(\Famb,\eta,\mu,\Delta,\Lambda,R)$ is a pseudo-monad on $\ERGrp$.
\end{proposition}

\section{Ntsc-functors}\label{text:ntsc-functors}

In order for $\Famb$ to induce a functor $\NegOThin \to \NegOThin$, we must
equip it with additional structure, which witnesses the compatibility of $\Famb$
with the structure of negative thin spans. This is the notion of
negative-thin-span-compatible functor, or ntsc-functor, which adapts the notion
of $\pm$-functor from \cite{DBLP:conf/lics/ClairambaultF23}.

\begin{definition}
  A monotone functor $F \co A \to B \in \ERGrp$ is \textbf{strict} when it
  satisfies that, for every $a \in A$, $F(a) = \bot_B$ implies $a = \bot_A$.
\end{definition}

\begin{definition}
  We write $\ogpdtogpd \co \ERGrp \to \Grp$ for the evident forgetful functor.
\end{definition}
\newcommand\Ustrictbicartesian{$\ogpdtogpd$-strict-bicar\-te\-sian\xspace}%
\newcommand\Usbicartesian{$\ogpdtogpd$-s-bicar\-te\-sian\xspace}%
\begin{definition}
  A functor $H \co \ERGrp \to \ERGrp$ is \textbf{\Ustrictbicartesian}, or
  \textbf{\Usbicartesian}, when, given a commutative diagram
  \begin{equation}
    \label{eq:s-bicartesian:cd}
    \begin{tikzcd}
      P
      \ar[r,"r"]
      \ar[d,"l"']
      &
      T
      \ar[d,"v"]
      \\
      S
      \ar[r,"u"']
      &
      B
    \end{tikzcd}
  \end{equation}
  in $\ERGrp$ where $u$ is strict and such that \eqref{eq:s-bicartesian:cd} is
  mapped to a pullback in $\Grp$ by $\ogpdtogpd$, the image of
  \eqref{eq:s-bicartesian:cd} by $\ogpdtogpd H$ is a pullback and, when the
  image of \eqref{eq:s-bicartesian:cd} by $\ogpdtogpd$ is moreover a bipullback,
  the image of \eqref{eq:s-bicartesian:cd} by $\ogpdtogpd H$ is a bipullback.

  A natural transformation $\alpha \co H \To H' \co \ERGrp \to \ERGrp$ is
  \textbf{\Ustrictbicartesian}, or \textbf{\Usbicartesian} when, given a strict
  monotone functor $f \co A \to B$, the naturality square
  \[
    \begin{tikzcd}
      H(A)
      \ar[r,"H(f)"]
      \ar[d,"\alpha_A"']
      &
      H(B)
      \ar[d,"\alpha_B"]
      \\
      H'(A)
      \ar[r,"H'(f)"']
      &
      H'(B)
    \end{tikzcd}
  \]
  is mapped by $\ogpdtogpd$ to a pullback that is a bipullback.
\end{definition}


\begin{definition}
  A monotone functor $F \co A \to B$ is a \textbf{down-fibration} when:
  \begin{enumerate}[label=\alph*)]
    \item for all $a' \in A$ and $b \in B$ such that $b \oleq_B F(a')$, there
    exists $a \in A$ with $a \oleq_A a'$ such that $F(a) = b$;
    \item for all symmetries $m' \in A$ and $n \in B$ such
          that $n \mleq_B F(m')$, there exists $m \in A$ with $m \mleq_A m'$
          such that $F(m) = n$;
  \end{enumerate}
\end{definition}

\begin{definition}
  A \textbf{negative-thin-span-compatible-functor}, or \textbf{\ntscfunctor}, is a triple
  \[
    (H \co \ERGrp \to \ERGrp,\quad H^+ \co \ERGrp \to \ERGrp,\quad \iota \co H^+ \To H)
  \]
  such that
  \begin{itemize}
    \item $H$, $H^+$ and $\iota$ are \Usbicartesian;
    \item $H$ and $H^+$ preserve strict functors;
    \item $H$ and $H^+$ preserve functors that are monomorphic, bijective on
          objects and down-fibrations;
    \item $H^+$ preserves discrete groupoids;
    \item $\iota$ is such that, for every $A \in \ERGrp$, $\iota_A$ is
          monomorphic, bijective on objects and a down-fibration.
  \end{itemize}
\end{definition}

\begin{definition}\label{def:im-otgrp-by-ntsc-functor}
  Given an ordered thin groupoid $A = (A,A_-,A_+,\U_A,\T_A)$, we define an
  ordered thin groupoid $HA = (HA,(HA)_-,(HA)_+,\U_{HA},\T_{HA})$ by putting
  \begin{itemize}
    \item $(HA)_- = H(A_-)$ and $\id^-_{HA} \co (HA)_- \to HA$ is defined by $H(\id^-_A)$;
    \item $(HA)_+ = H^+(A_+)$ and
    $\id^+_{HA} \co H^+(A_+) \xto{H^+(\id^+_A)} H^+(A) \xto{\iota_A} HA$;
    \item $\U_{HA} = \set{ \ogpdtogpd (H(f)) \mid f \co S \to A \in \ERGrp,\;\text{$f$ strict},\;  \ogpdtogpd(f) \in \U_A }^{\perp\perp}$
    \item $\T_{HA} = \set{ \ogpdtogpd (H(f)) \mid f \co S \to A \in \ERGrp,\; \text{$f$ strict},\; \ogpdtogpd(f) \in \T_A }^{\pperp\pperp}$
  \end{itemize}
\end{definition}

\begin{proposition}\label{prop:ntscfunctor-im-thin}
  Given $A$ an ordered thin groupoid, $HA$ is indeed an ordered thin groupoid.
\end{proposition}
\begin{proof}
  Since $\id^-_A$ is monomorphic, bijective on objects and a down-fibration,
  $\id^-_{HA} = H(\id^-_A)$ is as well by assumption on $H$.

  Since $\id^+_A$ monomorphic, bijective on objects and a down-fibration,
  $H^+(\id^+_A)$ is as well. Moreover, $\iota_A$ is monomorphic, bijective on
  objects and a down-fibration, so that, by composition, $\id^+_{HA}$ is as well.

  Since $\id^-_A$ is monomorphic, it is in particular strict, so that
  $\ogpdtogpd(\id^-_{HA}) = \ogpdtogpd(H(\id^-_A))$ belongs to $\U_{HA}$ and $\T_{HA}$ since
  $\ogpdtogpd(\id^-_A)$ belongs to $\U_A$ and $\T_A$.

  We now show that $\ogpdtogpd(\id^+_{HA}) \in \U_{HA}^{\perp}$. So let
  $f \co S \to A \in \ERGrp$ strict such that $\ogpdtogpd(f) \in \U_A$ and
  consider a pullback
  \begin{equation}
    \label{eq:ntscfunctor-im-thin:pb}
    \begin{tikzcd}
      P
      \ar[r,dashed,"r"]
      \ar[d,dashed,"l"']
      \phar[rd,"\lrcorner",very near start]
      &
      S
      \ar[d,"f"]
      \\
      A_+
      \ar[r,"\id^+_A"']
      &
      A
    \end{tikzcd}
  \end{equation}
  which is, in particular, sent to a pullback by $\ogpdtogpd$. We thus get the diagram
  \begin{equation}
    \label{eq:ntscfunctor-im-thin:rectangle}
    \begin{tikzcd}
      \ogpdtogpd H^+(P)
      \ar[r,dashed,"\ogpdtogpd H^+(r)"]
      \ar[d,dashed,"\ogpdtogpd H^+(l)"']
      \phar[rd,"\lrcorner",very near start]
      &
      \ogpdtogpd H^+(S)
      \ar[r,"\ogpdtogpd(\iota_S)"]
      \ar[d,"\ogpdtogpd H^+(f)"{description}]
      \phar[rd,"\lrcorner",very near start]
      &
      \ogpdtogpd H(S)
      \ar[d,"\ogpdtogpd H(f)"]
      \\
      \ogpdtogpd H^+(A_+)
      \ar[r,"\ogpdtogpd H^+(\id^+_A)"']
      &
      \ogpdtogpd H^+(A)
      \ar[r,"\ogpdtogpd(\iota_A)"']
      &
      \ogpdtogpd H(A)
    \end{tikzcd}
  \end{equation}
  with two squares pullbacks that are bipullbacks. By properties on bipullbacks,
  the whole rectangle is a bipullback\simon{réf}. In other words, we have
  $\ogpdtogpd H(f) \perp \ogpdtogpd(\id^+_{HA})$. Since $\ogpdtogpd H(f)$ is a
  generic generator of $\U_{HA}$, we have
  $\ogpdtogpd(\id^+_{HA}) \in \U_{HA}^\perp$.
  
  We are left to show that $\ogpdtogpd H(\id^+_{HA}) \in \T_{HA}^{\pperp}$. So
  let $f \co S \to A \in \ERGrp$ strict such that $\ogpdtogpd(f) \in \T_A$ and
  consider a pullback as in \eqref{eq:ntscfunctor-im-thin:pb}. Since
  $\ogpdtogpd(f) \in \T_A$ and $\ogpdtogpd(\id^+_{A}) \in \T_A^{\pperp\pperp}$,
  we have that $\ogpdtogpd(P)$ is discrete, and thus $P$ as well. By assumption
  on $H^+$, we have that $\ogpdtogpd H^+(P)$ discrete in the
  diagram~\eqref{eq:ntscfunctor-im-thin:rectangle}. In other words, we have
  $\ogpdtogpd H(f) \pperp \ogpdtogpd(\id^+_{HA})$. Since $\ogpdtogpd H(f)$ is a
  generic generator of $\T_{HA}$, we have
  $\ogpdtogpd(\id^+_{HA}) \in \T_{HA}^\pperp$.
\end{proof}

\begin{proposition}
  Let $(H,H^+,\iota)$ be a ntsc-functor. Given a negative ordered thin span
  $A \ot S \to B$, we have that $HA \ot HS \to HB$ is a negative ordered thin span.
\end{proposition}
\begin{proof}
  Let $A \xot{f} S \xto{g} B$ be a negative ordered thin span between $A$ and
  $B$. In order to show that $HS$ is a negative ordered thin span, we must first
  show that $HS \in \U_{{(HA)}^\perp \parr HB}$. For this, we can use the direct
  adaptation of \cite[Proposition 1]{DBLP:conf/lics/ClairambaultF23} and show
  that $HS @ (\ogpdtogpd H (u)) \in \U_{HB}$ for all strict
  $u \co X \to A \in \ERGrp$ such that $\ogpdtogpd(u) \in \U_A$. By hypothesis,
  given a pullback $(P,l,r)$ of $u$ and $f$, we have that
  $\ogpdtogpd(g \circ r) \in \U_B$ by \cite[Proposition
  1]{DBLP:conf/lics/ClairambaultF23}; $g \circ r$ is moreover strict, since $r$
  is strict (as a pullback of a strict functor) and $g$ is strict, and since the
  composition of two strict functors is strict.

  Moreover, the image $(\ogpdtogpd P, \ogpdtogpd (l), \ogpdtogpd (r))$ is a
  pullback of $\ogpdtogpd(u)$ and $\ogpdtogpd(f)$ since $\ogpdtogpd$ is a
  right-adjoint forgetful functor. Thus, by hypothesis on $H$,
  $(\ogpdtogpd H P, \ogpdtogpd H(l), \ogpdtogpd H(r))$ is a pullback and so
  $\ogpdtogpd H (g \circ r) \in \U_{HB}$. Since $H(g \circ r)$ is $H S @ H u$ 
  up to an isomorphism of their domain, we have that
  $\ogpdtogpd(H S @ H u) \in \U_{HB}$. Now, since $\ogpdtogpd f \in \U_A^\perp$
  by \cite[Proposition 1]{DBLP:conf/lics/ClairambaultF23}, by hypothesis on $H$,
  we have that the pullback of $\ogpdtogpd H (f)$ with any generating element of
  $\U_A$ is a bipullback, so that $\ogpdtogpd H (f) \in \U_A^\perp$. Thus, by
  \cite[Proposition 1]{DBLP:conf/lics/ClairambaultF23},
  $HS \in \U_{{(HA)}^\perp \parr HB}$. Using similar techniques, we can prove
  that $HS  \in \U_{{(HA)}^\perp \parr HB}$.
\end{proof}

\begin{proposition}\label{prop:ntsc-functor-im-pos-is-pos}
  Let $(H,H^+,\iota)$ be a ntsc-functor. $H$ preserves the positive
  (respectively the negative) $2$\cells.
\end{proposition}
\begin{proof}
  By a direct adaptation of the proof of \cite[App. Proposition 18]{DBLP:conf/lics/ClairambaultF23}.
\end{proof}

\begin{proposition}
  Let $(H,H^+,\iota)$ be a ntsc-functor. Given a positive and coherent weak span morphism of $\NegOThin$
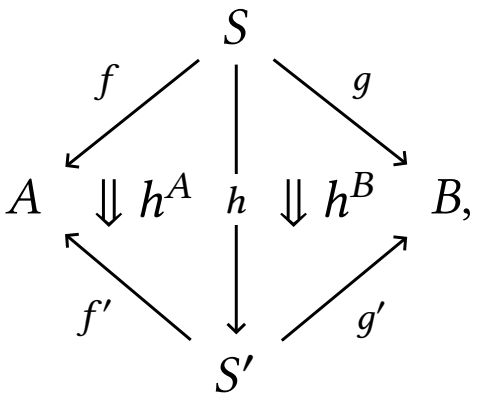
  \[
    \begin{tikzcd}
      &
      S
      \ar[ld,"f"']
      \ar[rd,"g"]
      \ar[dd,"h"{description},myname=h]
      & \\
      |[alias=A]|A & & |[alias=B]|B, \\
      & S'
      \ar[lu,"f'"]
      \ar[ru,"g'"']
      &
      \phar[from=A,to=h,"\Downarrow h^A"]
      \phar[from=B,to=h,"\Downarrow h^B"]
    \end{tikzcd}
  \]
  its image by $H$ is again a weak span morphism of $\NegOThin$.
\end{proposition}
\begin{proof}
  As a consequence of \Cref{prop:ntsc-functor-im-pos-is-pos}.
\end{proof}

\begin{proposition}\label{prop:famb-ntsc-functor}
  $(\Famb,\Fambp,\Fambpemb)$ is an ntsc-functor.
\end{proposition}
\begin{proof}
  We prove all the requirements for $(\Famb,\Fambp,\Fambpemb)$ to be an ntsc-functor:
  \begin{itemize}
    \item $\Famb$ is \Usbicartesian: let
          \begin{equation}\label{eq:proof-famb-ntsc-functor:famb-usbicart:square}
            \begin{tikzcd}
              P
              \ar[r,"r"]
              \ar[d,"l"']
              \phar[rd]
              &
              T
              \ar[d,"v"]
              \\
              S
              \ar[r,"u"']
              &
              B
            \end{tikzcd}
          \end{equation}
          be a square of $\ERGrp$ that is mapped to a pullback in $\Grp$ by
          $\ogpdtogpd$ and where $u$ is strict. We show that the image of this
          square by the functor $\ogpdtogpd \Famb$ is also a pullback. For this,
          let $(s_i)_{i\in I} \in \ogpdtogpd \Famb(S)$ and
          $(t_j)_{j\in J} \in \ogpdtogpd \Famb(T)$ that are mapped on the same
          family $(b_k)_{k\in K} \in \ogpdtogpd \Famb(B)$ by
          $\ogpdtogpd \Famb(u)$ and $\ogpdtogpd \Famb(v)$ respectively. Since
          $u$ is strict, by definition of $\Famb(u)$, we have that $I = K$ and
          $b_i = u(s_i)$ for every $i \in I$. Writing $\bar s_j$ for $s_j$ when
          $j \in I$, and for $\bot_S$ otherwise, we have that the family
          $(\bar s_j,t_j)_{j \in J} \in \ogpdtogpd \Famb(P)$ provides a
          factorisation of $(s_i)_{i \in I}$ and $(t_j)_{j \in J}$. Given
          another factorisation $(p_j)_{j \in J'}$ of $(s_i)_{i \in I}$ and
          $(t_j)_{j\in J}$, we necessarily have $J' = J$; indeed, since
          $(p_j)_j$ is a factorization, we necessarily have $J \subseteq J'$
          and, assuming that there exists $j \in J' \setminus J$, we would have
          $r(p_j) = \bot_T$, so that $u(l(p_j)) = v(r(p_j)) = \bot_B$ and, since
          $u$ is strict, $l(p_j) = \bot_S$, so that $p_j = \bot_P$ by the
          pullback property of $\ogpdtogpd \Famb(P)$, which contradicts the
          definition of $\Famb(P)$. Then, for every $j \in J$, $p_j$ is the
          factorization of $\bar s_j$ and of $t_j$, which is uniquely defined by
          the pullback property of~$\ogpdtogpd \Famb(P)$. Thus, the
          factorization $(p_j)_{j \in J'}$ is unique and is
          $(\bar s_j,t_j)_{j \in J}$. Now, let $(f_i)^\pi_{i \in I}$ and
          $(g_j)^\rho_{j \in J}$ be symmetries between $(s'_{i})_{i \in I'}$ and
          $(s_i)_{i \in I}$ in $\Famb S$, and between $(t'_j)_{j \in J'}$ and
          $(t_j)_{j \in J}$ in $\Famb T$ respectively, that are mapped on a
          common symmetry $(h_k)^\sigma_{k \in K}$. Since $u$ is strict, we have
          $\pi = \sigma$. Moreover, we have $\sigma \subseteq \rho$. Writing
          $\bar f_j $ for $f_j$ when $j \in J$, and for $\id_{\bot_S}$
          otherwise, we have that $(\bar f_j,g_j)^\rho_{j \in J}$ is a
          factorization of $(f_i)^\pi_{i\in I}$ and $(g_j)^\rho_{j \in J}$.
          Consider another factorization
          $(m_l,n_l)^{\tau}_{l \in L} \in \ogpdtogpd \Famb(P)$. By the same
          argument as for objects, we necessarily have $L = J$, and moreover
          that $\tau = \rho$ and that $n_j = g_j$ for every $j \in J$, by
          definition of $\Famb (r)$. Now, given $j \in J$, if $j \in I$, then
          $m_j = f_j = \bar f_j$ by definition of $\Famb (r)$; otherwise, if
          $j \not\in I$, then $s_j = \bot_S$, so that
          $m_j = \unit{\bot_S} = \bar f_j$ by
          \Cref{prop:re-grp-no-sym-with-bot}. Hence,
          $(m_l,n_l)^\tau_{l \in L} = (\bar f_j,g_j)^\rho_{j \in J}$, so that
          the factorization is unique. Since a pullback of groupoids is
          characterized by the unique factorizations of pairs of compatible
          objects and symmetries, we have that the image of
          \eqref{eq:proof-famb-ntsc-functor:famb-usbicart:square} by
          $\ogpdtogpd\Famb$ is a pullback.

          Now assume that the image
          of~\eqref{eq:proof-famb-ntsc-functor:famb-usbicart:square} by
          $\ogpdtogpd$ is a bipullback. We are left to show that the image
          of~\eqref{eq:proof-famb-ntsc-functor:famb-usbicart:square} by
          $\ogpdtogpd\Famb$ is a bipullback. So let $(\theta_j)^\pi_{j \in J}$
          be a symmetry in $\Famb(B)$ between $\Famb(u)((a_i)_{i \in I})$ and
          $\Famb(v)((b_j)_{j \in J'})$ for some $(a_i)_{i \in I} \in \Famb(S)$
          and $(b_j)_{j \in J'} \in \Famb(T)$. Since the image
          of~\eqref{eq:proof-famb-ntsc-functor:famb-usbicart:square} by
          $\ogpdtogpd$ is a bipullback, we have that, for every $j \in J$, each
          $\theta_j$ decomposes as $v(d_j) \circ u(c_j)$ for some
          $c_j \co a_{\pi(j)} \to a'_j$ and $d_j \co b'_j \to b_j$. Now, we have
          that
          $(\theta_j)^\pi_{j \in J} = (d_j)^{\unit{J}}_{j \in J} \circ (c_j)^\pi_{j \in J}$.
          By the criterion for bipullbacks among pullbacks
          (\Cref{def:reindexation}), we deduce that the image
          of~\eqref{eq:proof-famb-ntsc-functor:famb-usbicart:square} by
          $\ogpdtogpd\Famb$ is a bipullback.

          \item $\Fambp$ is \Usbicartesian: the proof that $\Famb$ is
          \Usbicartesian easily adapts here.

          \item $\Fambpemb$ is \Usbicartesian: let $F \co A \to B \in \ERGrp$ be a strict
          functor. We must show that the square
          \begin{equation}\label{eq:Fambpemb-usb-square}
            \begin{tikzcd}
              \Fambp(A)
              \ar[r,"\Fambp(F)"]
              \ar[d,"\Fambpemb_A"']
              &
              \Fambp(B)
              \ar[d,"\Fambpemb_B"]
              \\
              \Famb(A)
              \ar[r,"\Famb(F)"']
              &
              \Famb(B)
            \end{tikzcd}
          \end{equation}
          is sent by $\ogpdtogpd$ to a pullback that is a bipullaback. We first
          show that the image by $\ogpdtogpd$ is a pullback. Since
          $\ogpdtogpd(\Fambpemb_A)$ is a monomorphism, it is enough to show the
          existence of factorizations for compatible pairs of objects and
          morphisms, the unicity being then automatic. So let
          $(a_i)_{i\in I} \in \Famb(A)$ and $(b_j)_{j \in J} \in \Fambp(B)$ be
          such that $(a_i)_{i\in I}$ is mapped to $(b_j)_{j \in J}$ by
          $\Famb(F)$. Then, $(a_i)_{i \in I} \in \Fambp(A)$ provides a
          factorization of $(a_i)_{i \in I} \in \Famb(A)$ and $(b_j)_{j \in J}$.
          Now let
          $(f_i)^\pi_{i \in I} \co (a'_i)_{i \in I'} \to (a_i)_{i \in I} \in \Famb(A)$
          and $(g_j)^{\id}_{j \in J} \co (b'_j)_{j \in J'} \to (b_j)_{j \in J}$
          be two morphisms such that $(f_i)^\pi_{i \in I}$ is mapped to
          $(g_j)^{\id}_{j \in J}$ by $\Famb(F)$. By definition of $\Famb(F)$, we
          necessarily have $\pi = \id$, so that
          $(f_i)^\id_{i \in I} \in \Fambp(A)$ provides a factorization of
          $(f_i)^\pi_{i \in I} \in \Famb(A)$ and
          $(g_j)^{\id}_{j \in J} \in \Fambp(B)$. Hence, the image of
          \eqref{eq:Fambpemb-usb-square} by $\ogpdtogpd$ is a pullback.

          We now show that the latter is also a bipullback. So let
          $(a_i)_{i \in I} \in \Famb(A)$, $(b_j)_{j \in J} \in \Fambp(B)$ and
          $(\theta_j)^\pi_{j \in J} \co (F(a_i))_{i \in I} \to (b_j)_{j \in J}$.
          We observe that $(\theta_j)^\pi_{j \in J}$ can be factorized as
          \[
            (\theta_j)^\pi_{j \in J}
            \qqp=
            (F(a_i))_{i \in I}
            \xto{(\id)^\pi_{j \in J}}
            (F(a_{\pi(j)}))_{j \in J}
            \xto{(\theta_j)^\id_{j \in J}}
            (b_j)_{j \in J}
          \]
          and we observe that $(\id)^\pi_{j \in J}$ as above is the image of
          $(\id)^\pi_{j \in J} \co (a_i)_{i \in I} \to (a_{\pi(j)})_{j \in J}$
          through $\Famb(F)$, and that $(\theta_j)^\id_{j \in J}$ is the image
          of itself through $\Fambpemb_B$. By the criterion for bipullbacks
          among pullbacks (\Cref{def:reindexation}), we deduce that the image
          of~\eqref{eq:Fambpemb-usb-square} by $\ogpdtogpd$ is a bipullback,
          which concludes the proof that $\Fambpemb$ is \Usbicartesian.

    \item $\Famb$ and $\Fambp$ preserve strict functors: this is a routine
          verification.

    \item $\Famb$ and $\Fambp$ preserve functors that are monomorphic, bijective
          on objects and down-fibrations: it is quite straight-forward to show
          that $\Famb$ and $\Fambp$ preserve monomorphic functors, and functors
          that are bijective on objects (in both case, they are in particular
          strict functors and are preserved as such by $\Famb$ and $\Fambp$). It
          is then sufficient to prove that $\Famb$ and $\Fambp$ preserve
          down-fibration. So let $F \co A \to B$ be a down-fibration. We must
          show that $\Famb(F)$ and $\Fambp(F)$ are down-fibrations, and focus on
          the case of $\Famb(F)$ since the other is very similar. So let
          $(a'_i)_{i \in I}$ and $(b_j)_{j \in J} \le (F(a'_i))_{i \in I}$. By
          definition, we have that $J \subseteq I$ and $b_j \oleq_B F(a'_j)$ for
          every $j \in J$. Since $F$ is a down-fibration, we have some
          $a_j \oleq_A a'_j$ such that $F(a_j) = b_j$, for every $j \in J$. Thus,
          $(a_j)_{j \in J} \oleq_{\Famb(A)} (a'_i)_{i \in I}$ and
          $\Famb(F)((a_j)_{j \in J}) = (b_j)_{j \in J}$, as wanted. Now let
          $(f'_i)^\pi_{i \in I}$ in $\Famb(A)$ and
          $(g_j)^\sigma_{j \in J} \mleq_{\Famb(B)} \Famb(F)((f'_i)^\pi_{i \in I})$
          in $\Famb(B)$. By definition, we have $J \subseteq I$,
          $\sigma \subseteq \pi$, and $g_j \mleq_B F(f'_j)$ for every $j \in J$.
          Since $F$ is a down-fibration, we have some $f_j \mleq_A f'_j$ such
          that $F(f_j) = g_j$ for every $j \in J$. Thus,
          $(f_j)^\sigma_{j \in J} \mleq_{\Famb(A)}((f'_i)^\pi_{i \in I})$ and
          $\Famb(F)((f_j)^\sigma_{j \in J}) = (g_j)^\sigma_{j \in J}$, as
          wanted, which concludes the proof that $\Famb(F)$ is a down-fibration.
          The case of $\Fambp(F)$ is similar, by restricting to symmetries with
          trivial permutations.
    \item $\Fambp$ preserves discrete groupoids: quite immediate from the definitions.
    \item $\Fambpemb$ is such that, for every $A \in \ERGrp$, $\Fambpemb_A$ is
          monomorphic, bijective on objects and a down-fibration: monomorphic
          and bijective on objects are quite direct, so we focus on the last
          part. Since $\Famb(A)$ and $\Fambp(A)$ have the same definitions for
          objects and order between object, the condition on objects of a
          down-fibration is directly satisfied. Now, given $(f'_i)^{\id}_{i \in I}$ in $\Fambp(A)$ and
          $(g_j)^\sigma_{j \in J} \mleq_{\Famb(B)} \Fambpemb_A((f'_i)^\pi_{i \in I})$
          in $\Famb(A)$, we necessarily have that $\sigma$ is an identity
          permutation, so that $(g_j)^\sigma_{j \in J}$ was in $\Fambp(A)$,
          which proves that $\Fambpemb$ is a down-fibration. \qedhere
  \end{itemize}
\end{proof}

\section{Renamings}

\begin{definition}
  Let $A$ and $B$ be two ordered thin groupoids. A \textbf{renaming} is a
  monotone functor $f \co A \to B \in \ERGrp$ such that
  \begin{enumerate}[label=(\roman*)]
    \item $f$ maps negative symmetries to negative symmetries;
    \item for all $g \in \U_A^\perp$, $\ogpdtogpd(f) \circ g \in \U_B^\perp$;
    \item for all $g \in \T_A^\pperp$, $\ogpdtogpd(f) \circ g \in \T_B^\pperp$.
  \end{enumerate}
  A \textbf{morphism} between two renamings $f$ and $f'$ from $A$ to $B$ is the data of a coherent and negative natural transformation $\alpha \co f \To f'$.

  We obtain this way a strict $2$-category $\Ren$ defined by
  \begin{center}
    \begin{tabular}{rp{11cm}}
      \emph{objects:}& ordered thin groupoids $A,B,...$\\
      \emph{$1$-cells:}& renamings $f \co A \to B$;\\
      \emph{$2$-cells:}& morphism of renamings.
    \end{tabular}
  \end{center}
\end{definition}

\begin{proposition}
  \label{prop:check-psfunctor}
  Writing $\Ren^{\op}$ for the $2$-category $\Ren$ with reversed $1$\cells,
  there is a pseudofunctor $\rentospan{(-)} : \Ren^{\op} \to \Thin$, mapping a renaming $r \co A \to B$ to a thin ordered span
  \[
    \rentospan r
    \qqeq
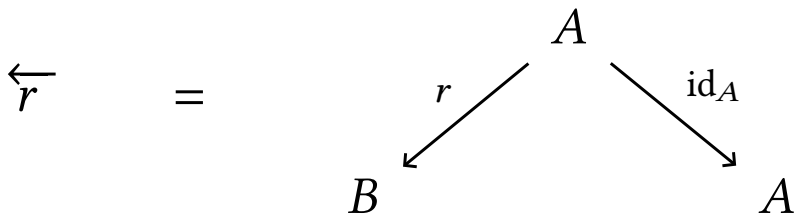
    \begin{tikzcd}
      & A
      \ar[ld,"r"']
      \ar[rd,"\id_A"]
      &
      \\
      B && A
    \end{tikzcd}
  \]
  and with evident action on $2$\cells.
\end{proposition}
\begin{proof}
  By a direct adaptation of \cite[Proposition
  17]{DBLP:conf/lics/ClairambaultF23}
\end{proof}

\section{Ntsc-transformations and Ntsc-modifications}

\begin{definition}
  Given two ntsc-functors $\bH = (H,H^+,\iota)$ and $\bK = (K,K^+,\kappa)$, an
  \textbf{ntsc-trans\-for\-mation} is a pair $(\alpha,\alpha^+)$ of
  \Usbicartesian natural transformations where $\alpha \co H \To K$ and
  $\alpha^+ \co H^+ \To K^+$ are such that
  \[
    \kappa \circ \alpha^+ = \alpha \circ \iota \zbox.
  \]
  and $\alpha_A \co HA \to KA$ preserves the negative symmetries.

  Now, an \textbf{ntsc-modification} between two such ntsc-transformations
  $(\alpha,\alpha^+)$ and $(\beta,\beta^+)$ is the data of a modification
  $m \co \alpha \TO \beta$ in the $3$\category of $2$\categories such that $m_A \co \alpha_A \To \beta_A$ is coherent for every $A$.
\end{definition}

Since ntsc-functors, ntsc-transformations and ntsc-modifications compose adequately, we get a strict $2$-category as below:
\begin{definition}
  We write $\NTSC$ for the strict sub-$2$-category of $\CAT_2(\ERGrp,\ERGrp)$ defined by
  \begin{center}
    \begin{tabular}{rp{4cm}}
      \emph{objects:}& ntsc-functors\\
      \emph{$1$-cells:}& ntsc-transformations\\
      \emph{$2$-cells:}& ntsc-modifications.
    \end{tabular}
  \end{center}
\end{definition}

\begin{definition}
  Writing $\NTSC^{\op}$ for the $2$-category $\NTSC$ with reversed $1$\cells, there is a pseudo-functor
  \[
    \check{(-)} : \NTSC^{\op} \to \Bicat(\NegOThin,\NegOThin)
  \]
  mapping
  \begin{itemize}
    \item an ntsc-functor $(H,H^+,\iota)$ to the pseudo-functor
          $\check H \co \NegOThin \to \NegOThin$, that maps an ordered thin
          groupoid $A$ to $HA$ as defined in \Cref{def:im-otgrp-by-ntsc-functor}
          and applies $H$ component-wise on spans and coherent positive weak
          span morphisms;
    \item an ntsc-transformation $(\alpha,\alpha^+) \co (H,H^+,\iota) \to (K,K^+,\kappa)$ to the pseudo-natural transformation $\check \alpha \co \check H \To \check K$, whose component at a thin ordered groupoid $A$ is $\check \alpha_A = \rentospan{\alpha_A}$;
    \item an ntsc-modification $m \co (\alpha,\alpha^+) \To (\beta,\beta^+) \co (H,H^+,\iota) \to (K,K^+,\kappa)$ to the modification whose component at a thin ordered groupoid $A$ is the coherent positive weak span morphism
    
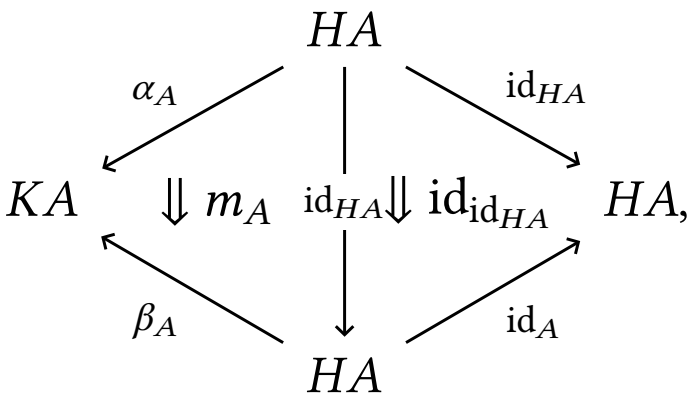
\[
      \begin{tikzcd}[csbo=2cm]
        &
        HA
        \ar[ld,"\alpha_A"']
        \ar[rd,"\id_{HA}"]
        \ar[dd,"\id_{HA}"{description},myname=h]
        & \\
        |[alias=A]|KA & & |[alias=B]|HA, \\
        & HA
        \ar[lu,"\beta_A"]
        \ar[ru,"\id_A"']
        &
        \phar[from=A,to=h,"\Downarrow m_A"]
        \phar[from=B,to=h,"\Downarrow \id_{\id_{HA}}"]
      \end{tikzcd}
    \]
  \end{itemize}
  with the additional coherent cells defined the expected way.
\end{definition}
The above definition is well-defined for $1$\cells since
\begin{proposition}
  Given an ntsc-transformation
  $(\alpha,\alpha^+) \co (H,H^+,\iota) \to (K,K^+,\kappa)$, we have that
  $\alpha_A \co HA \to KA$ is a renaming for every thin ordered groupoid~$A$.
\end{proposition}
\begin{proof}
  One straight-forwardly uses the assumptions on $\alpha$ to show that, given $f \in \U_{HA}$, $\ogpdtogpd(\alpha_A) \circ f$ is orthogonal to the generators of $\U_{KA}$, so that $\ogpdtogpd(\alpha_A) \circ f \in \U_{KA}$, and similarly for $\T$.
\end{proof}

\begin{proposition}\label{prop:check-pseudo-functor}
    $\check{(-)} : \NTSC^{\op} \to \NegOThin$ is indeed a pseudo-functor.
\end{proposition}
\begin{proof}
  By a direct adaptation of \cite[Appendix G]{DBLP:conf/lics/ClairambaultF23}.
\end{proof}

\section{The Pseudo-comonad $\Famb$ on $\NegOThin$}

\begin{proposition}
  $(\Famb,\Fambp,\Fambpemb)$ is an ntsc-functor.
\end{proposition}
\begin{proof}
  The fact that $\Famb$ and $\Fambp$ are \Usbicartesian is shown
  straight-forwardly, using the characterization
  \cite[Lemma~1]{DBLP:conf/lics/ClairambaultF23} of pullbacks that are
  bipullbacks in $\Grp$. The other conditions are also straight-forward.
\end{proof}

\begin{definition}
  Given $A \in \ERGrp$, we write $\mu^+_A \co \Fambp\Fambp A \to \Fambp A$ for the restriction of $\mu_A$ to the elements of $\Fambp A$.

  We write $\eta^+_A \co A \to \Fambp$ for the factorization of $\eta_A \co A \to \Famb A$ through the embedding $\Fambpemb$.
\end{definition}

\begin{proposition}
  $\eta^+$ and $\mu^+$ are natural transformations that induce
  ntsc-transformations
  \[
    (\eta,\eta^+) \co (\id,\id,\id_{\id}) \to (\Famb,\Fambp,\Fambpemb)
  \]
  and
  \[
    (\mu,\mu^+) \co (\Famb\Famb,\Fambp\Fambp,\Fambpemb\Fambpemb) \to (\Famb,\Fambp,\Fambpemb)\zbox.
  \]
\end{proposition}
\begin{proof}
  The fact that $\eta^+$ and $\mu^+$ are natural transformations follows quite
  readily from their definitions. Now, the fact that $\eta$, $\eta^+,\mu,\mu^+$
  are \Ustrictbicartesian follows from a routine (but long) check similar to the
  one carried out for showing that $\Fambpemb$ was \Ustrictbicartesian in the
  proof of \Cref{prop:famb-ntsc-functor}. Finally, the equations required for
  $(\eta,\eta^+)$ and $(\mu,\mu^+)$ to be ntsc-transformations follow directly
  from the definitions of $\eta^+$ and $\mu^+$.
\end{proof}

\begin{proposition}
  $\Delta$, $\Lambda$ and $R$ lifts to ntsc-modifications between the adequate ntsc-transformations.
\end{proposition}
\begin{proof}
  Immediate by \Cref{prop:famb-modifications}, which was already stating the
  coherence of $\Delta$, $\Lambda$ and~$R$.
\end{proof}
Combining the previous properties:
\begin{proposition}\label{prop:famb-pseudomonad-ntsc}
  $(\Famb,\eta,\mu,\Delta,\Lambda,R)$ lifts to a pseudo-monad on $\NTSC$.
\end{proposition}
We thus get:
\begin{proposition}\label{prop:famb-pseudocomonad}
  The image of the pseudo-monad of \Cref{prop:famb-pseudomonad-ntsc} by the
  functor
  \[
    \check{(-)} \co \NTSC^{\op} \to \Bicat(\NegOThin,\NegOThin)
  \]
  induces a $\sim$-comonad
  $\oc = (\check\Famb,\check\eta,\check\mu,\check\Delta,\check\Lambda,\check R,\ldots)$ on
  $\NegOThin$.
\end{proposition}
\begin{proof}
  The idea is that the image of a pseudo-comonad by the pseudo-functor $\check-$
  is a pseudo-comonad, which can then be restrained to a $\sim$-comonad on the
  underlying $\sim$-category. In this weak setting, additional coherence
  conditions must be checked, but the proof from \cite[Theorem
  3]{DBLP:conf/lics/ClairambaultF23} can be readily adapted here.
\end{proof}

\section{Coherences for the Seely $\sim$-Category}

\begin{proposition}\label{prop:ren-to-span-pseudofunctorial}
  Given two renamings $r\co A \to B$ and $s \co B \to C$, we have
  \[
    \rentospan r \sthc \rentospan s \sim \rentospan{s \circ r}
  \]
\end{proposition}
\begin{proof}
  Already known from \Cref{prop:check-pseudo-functor}, but can be verified by a
  simple computation of pullback.
\end{proof}

\begin{proof}[Proof of \Cref{thm:negothin-seely-sim-cat}]
  We proved in \Cref{prop:famb-pseudocomonad} that $\NegOThin$ (considered as a
  bicategory) was equipped with a pseudo-comonad. We are now left to show the
  coherence of Seely categories in the context of the $\sim$-category
  $\NegOThin$. This requires proving that five diagrams, which can be found in
  \cite[Section 7.3]{panorama}, commute up to $\sim$.

  For example, we must prove that the diagram in $\NegOThin$
  \[
    \begin{tikzcd}
      {\oc A \otimes \oc B}
      &&
      {\oc(A \with B)} \\
      &&
      {\oc\oc(A\with B)} \\
      {\oc \oc A \otimes \oc \oc B} && {\oc (\oc A \with \oc B)}
      \arrow["{\rentospan{\seely_{A,B}}}", from=1-1, to=1-3]
      \arrow["{\rentospan{\mu_A} \otimes \rentospan{\mu_B}}"', from=1-1, to=3-1]
      \arrow["{\rentospan{\mu_{A \with B}}}", from=1-3, to=2-3]
      \arrow["{\oc \pair{\oc\rentospan{l}, \oc \rentospan{r}}}", from=2-3, to=3-3]
      \arrow["{\rentospan{\seely_{\oc A, \oc B}}}"', from=3-1, to=3-3]
    \end{tikzcd}
  \]
  commute up to $\sim$, where $l \co A \to A \with B$ and
  $r \co B \to A \with B$ are the coprojections of underlying ordered groupoids.
  We first compute that
  $\oc \pair{\oc \rentospan l,\oc \rentospan r} = \oc{\pair{\rentospan{\oc l},\rentospan{\oc r}}} = \oc \rentospan{\copair{\oc l,\oc r}} = \rentospan{\oc \copair{\oc l,\oc r}}$,
  so that
  $\oc \pair{\oc \rentospan l,\oc \rentospan r} \sthc \rentospan{\mu_{A \with B}} \sthc \rentospan{\seely_{A,B}} \sim \rentospan{\seely_{A,B} \circ \mu_{A \with B} \circ \oc \copair{\oc l,\oc r}}$
  by \Cref{prop:ren-to-span-pseudofunctorial}. Moreover, we have
  $\rentospan{\mu_A} \otimes \rentospan{\mu_B} = \rentospan{\mu_A \otimes \mu_B}$,
  so that
  $\rentospan{\seely_{\oc A, \oc B}} \circ (\rentospan{\mu_A} \otimes \rentospan{\mu_B}) \sim \rentospan{(\mu_A \otimes \mu_B) \circ \seely_{\oc A, \oc B} }$
  by \Cref{prop:ren-to-span-pseudofunctorial}. To show the $\sim$-commutativity
  of the above diagram, it is now enough to show that there is a negative
  coherent natural transformation
  $\seely_{A,B} \circ \mu_{A \with B} \circ \oc \copair{\oc l,\oc r} \To (\mu_A \otimes \mu_B) \circ \seely_{\oc A, \oc B} $
  above $\oc A \otimes \oc B$. But we observe that there exists an injective
  function $\rho \co \N \times \N \to \N$ such that, given
  $u \in \oc (\oc A \with \oc B)$ with $(v_A,v_B)$ as image by
  $\seely_{A,B} \circ \mu_{A \with B} \circ \oc \copair{\oc l,\oc r}$, there is
  $a \in A$ at indice $i \in \N$ in $v_A$ iff there exist $j,k \in \N$ such that
  $u_j$ is a family of elements of $\oc A$ and $u_{j,k}$ is $a$, and similarly
  for $v_B$. Similarly, there exists a function $\sigma \co \N \times \N \to \N$
  satisfying an analogous property for
  $(\mu_A \otimes \mu_B) \circ \seely_{\oc A, \oc B}$. Now, using $\rho$ and
  $\sigma$, it is easy to define a natural transformation
  $\theta \co \seely_{A,B} \circ \mu_{A \with B} \circ \oc \copair{\oc l,\oc r} \To (\mu_A \otimes \mu_B) \circ \seely_{\oc A, \oc B}$
  that is a mere reindexing with identity symmetries. The property of $\sigma$
  and $\rho$ ensures that $\theta$ is coherent. Since $\theta$ is made of
  identity symmetries, it is a negative natural transformation. Thus,
  $\rentospan \theta$ provides a witness that
  $\rentospan{\seely_{A,B} \circ \mu_{A \with B} \circ \oc \copair{\oc l,\oc r}} \sim \rentospan{(\mu_A \otimes \mu_B) \circ \seely_{\oc A, \oc B}}$,
  which concludes the proof of $\sim$-commutativity.

  The other (simpler) coherence diagrams are handled using similar techniques.
\end{proof}

\section{The Coincidence Theorem}
\label{app:coincidence_thm}

\begin{remark}\label{rem:duplication_ctx}
The interpretation also involves the duplication span $\delta_\Gamma :
\oc \Gamma \vdash \oc \Gamma \tensor \oc \Gamma$. This is derived from
the Seely category structure as the composition in $\NegOThin$
\[
\oc \Gamma
\quad \stackrel{\oc \pair{\id_\Gamma, \id_\Gamma}}{\to} \quad
\oc (\Gamma \with \Gamma)
\quad \stackrel{\mathrm{see}_{\Gamma, \Gamma}}{\to} \quad
\oc \Gamma \tensor \oc \Gamma
\]
which, up to isomorphism, can be evaluated as the span $\oc \Gamma
\stackrel{\merge_{\Gamma, \Gamma}}{\ot} \oc \Gamma \tensor \oc \Gamma
\stackrel{\id_{\oc \Gamma \tensor \oc \Gamma}}{\to} \oc \Gamma \tensor
\oc \Gamma$. For $\merge_{\Gamma, \Gamma}$ the monotone functor sending
a pair of families $(\gamma_i)_{i \in I}$ and $(\gamma'_j)_{j\in J}$ to
$(\gamma''_k)_{k\in [I,J]}$ defined as $\gamma''_k = \gamma_k$ for $k
\in I$ and $\gamma'_k$ if $k \in J$. It is straightforward that (up to
iso) composing 
\[
\oc \Gamma \tensor \oc \Gamma 
\quad \stackrel{\display_l}{\ot} \quad  S 
\quad \stackrel{\display_r}{\to} \quad A
\]
with $\delta_\Gamma$ amounts to simply post-composing $\display_l$ with
$\merge_\Gamma$.
\end{remark}

\begin{proof}[Proof of Theorem \ref{thm:main2}]
By induction on $M$. 

\emph{Constants.} We detail the case of $\ttrue$, the others being
similar. By the definition of the interpretation in Figure
\ref{fig:intr_nonaff}, we have $\intr{\Gamma \vdash \ttrue : \tbool} =
\gtrue \odot \oc_\Gamma$ for $\gtrue$ the (discrete) ordered span
pictured in Figure \ref{fig:basic_constants}, with two objects
$\bot$ and $\ttrue$ both displayed to empty families on the left hand
side, and to respectively $\bot$ and $\ttrue$ on the right hand side.
As $\oc_\Gamma$ is a singleton groupoid, $\gtrue \odot \oc_\Gamma$ is
also a discrete $2$-element ordered groupoid with two objects $(\bot,
\bot)$ and $(\bot, \ttrue)$ displayed to the empty family on the left
and to $\bot$ and $\ttrue$ on the right. On the syntactic side, by
Figure \ref{fig:refn_approx} $\ttrue$ admits exactly two refinements
$\rest{\bot}$ and $\rest{\ttrue}$, with $\rest{\bot} \oleq
\rest{\ttrue}$ by definition. By Figure \ref{fig:typ_symap} the only
symmetries on $\rest{\bot}$ and $\rest{\ttrue}$ are identities
$\ress{\id_\bot}$ and $\ress{\id_\ttrue}$ (ordered as needed) so this
is a discrete groupoid. So there is an obvious isomorphism of ordered
groupoids with $\intr{M}$, and the display maps coincide by the rules
of Figure \ref{fig:typ_approx}. 

\emph{Conditional:} By induction hypothesis, we have isomorphisms of
ordered groupoids $\kappa_M : \intr{M} \iso \ITypes(M)$, $\kappa_{N_1}
: \intr{N_1} \iso \ITypes(N_1)$ and $\kappa_{N_2} : \intr{N_2} \iso
\ITypes(N_2)$. By definition of the interpretation in Figure
\ref{fig:intr_nonaff}, we have $\intr{\Gamma \vdash \ite{M}{N_1}{N_2} :
\tx} = \gif_\tx \odot (\intr{M} \tensor \pair{\intr{N_1}, \intr{N_2}})
\odot \delta_\Gamma$, where $\gif_\tx$ if the (discrete) ordered
groupoid in Figure \ref{fig:span_if}. By Remark
\ref{rem:duplication_ctx}, its elements amount to triples $(s, (m, n))$
for $s \in \gif_\tx$, $m \in \intr{M}$ and $n \in \pair{\intr{N_1},
\intr{N_2}}$ compatible in the middle, displayed like $s$ on the right
and as $\merge_\Gamma(\display^{\intr{M}}_\Gamma(m),
\display^{\pair{\intr{N_1}, \intr{N_2}}}_\Gamma(n))$ on the left. We
now set:
\[
\begin{array}{rcrclcl}
\kappa_{\ite{M}{N_1}{N_2}} &:& \intr{\ite{M}{N_1}{N_2}} &\iso&
\ITypes(\ite{M}{N_1}{N_2})\\
&& (s, (m, n)) &\mapsto& \rest{\ite{\kappa_M(m)}{\bot}{\bot}}
&\quad&\text{if $n = \bot$,}\\
&&&& \rest{\ite{\kappa_M(m)}{\kappa_{N_1}(n_1)}{\bot}}
&&\text{if $n = \inj_l(n_1)$,}\\
&&&& \rest{\ite{\kappa_M(m)}{\kappa_{N_2}(n_2)}{\bot}}
&&\text{if $n = \inj_r(n_2)$\,.}
\end{array}
\]

It is routine that this is an order-isomorphism. It extends to
symmetries with the same definition, which again is obviously an
order-isomorphism on symmetries. Finally, the coincidence for display
maps comes from the observation that $\merge_\Gamma$ agrees with the
operation $\star$ on intersection contexts.
Observe that $s$ is redundant; as for a given pair $(m, n)$, only one
$s \in \gif_\gX$ may fit.

\emph{Arithmetic operations} similar to conditional but simpler.

\emph{Abstraction.} By induction hypothesis, the diagram above commutes
for $\Gamma, x : A \vdash M : B$ whose interpretation (omitting
some semantic brackets) is $\intr{M} :
\oc (\Gamma \with A) \vdash B$. More precisely, pairing the two display
maps and considering only the underlying ordered groupoids, this means
that  the upper left part of the diagram below commutes: 
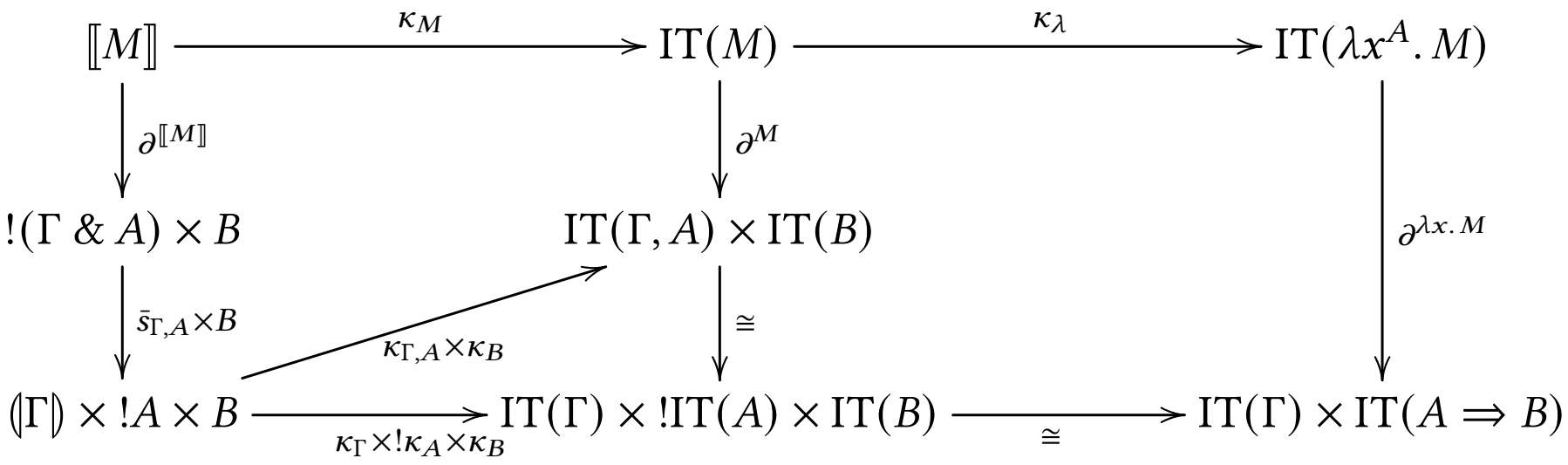
\[
\xymatrix@C=50pt{
\intr{M}\ar[r]^{\kappa_M}
        \ar[d]^{\display^{\intr{M}}}&
\ITypes(M)
        \ar[d]^{\display^M}
        \ar[r]^{\kappa_\lambda}&
\ITypes(\lambda x^A.\,M)
        \ar[dd]^{\display^{\lambda x.\,M}}\\
\oc (\Gamma \with A) \times B
        \ar[d]^{\bar{s}_{\Gamma, A} \times B}&
\ITypes(\Gamma, A) \times \ITypes(B)
        \ar[d]^{\iso}\\
\rintr{\Gamma} \times \oc A \times B
        \ar[ur]_{\kappa_{\Gamma, A} \times \kappa_B}
        \ar[r]_{\kappa_\Gamma \times \oc \kappa_{A} \times \kappa_B}&
\ITypes(\Gamma) \times \oc \ITypes(A) \times \ITypes(B)
        \ar[r]_{\iso}&
\ITypes(\Gamma) \times \ITypes(A\tto B)
}
\]

The lower square also commutes by an immediate verification. And
finally, it is immediate to define the isomorphism $\kappa_\lambda$ on
the top exploiting that resource terms refining $\lambda x^A.\,M$ are
exactly those of the form $\rest{\lambda x.\,m}$ for $\rest{m}$
refining $M$. The verification for the display map is immediate.
Finally, we conclude by observing that $\intr{\lambda x^A.\,M}$ is
defined to have the same internal ordered groupoid as $\intr{M}$ with
only the display map changed -- but its display map is exactly the left
side of this diagram. Likewise, the bottom side is exactly 
$\kappa_\Gamma \times \kappa_{A\tto B}$.

\emph{Variable.} By definition, $\intr{\Gamma \vdash A}$ is the span
$\oc \intr{\Gamma} \ot \intr{A} \to \intr{A}$ whose right display map
is the identity, and left display map sends $a$ to the singleton family
with copy index $0$ having $a$ on variable $x$ (and likewise on
symmetries). Likewise, by definition $\ITypes(\Gamma \vdash x : A)$
comprises exactly all those $\rest{x}_{\itype{\alpha}}$ such that
$\itype{\alpha} \refinl A$. Likewise, its morphisms from
$\rest{x}_{\itype{\alpha}}$ to $\rest{x}_{\itype{\alpha'}}$ are exactly
those (well-typed) symmetries $\ress{\varphi}$ such that
$\resm{\varphi}{\rest{x}_{\itype{\alpha}}}{\rest{x}_{\itype{\alpha'}}}$,
which means that $\ress{\varphi} = \ress{x}_{\itmor{\phi}}$ for
$\itmrefinfj{\phi}{\alpha}{\alpha'}$. So overall, $\ITypes(x : A) \iso
\ITypes(A)$ (itself isomorphic to $\intr{A}$ via $\kappa_A$) as an
ordered groupoid and this isomorphism is compatible with the display
maps as needed. 

\emph{Application.} Recall that we have $\intr{M\,N} = \evm_{A, B}
\odot (\intr{M} \tensor \intr{N}^\dagger) \odot \delta_\Gamma$; where 
$\intr{N}^\dagger = (\oc \intr{N}) \odot \dig_\Gamma$ is the promotion
of $\intr{N}$. From the definition of composition of spans, objects of
the head groupoid $\intr{M\,N}$ are tuples with the following shape:
\[
t = ((\vec{a}, b), (m, (\vec{n}, \vec{g})), (g', \mu_\Gamma(\vec{g})))\,,
\]
where $\vec{a} \in \oc \intr{A}$, $b \in \intr{B}$, $g, g' \in \oc
\intr{\Gamma}$, $m \in \intr{M}$ and $\vec{n} \in \oc \intr{N}$ where
$\display^{\intr{M}}\,m = g \vdash (\vec{a}, b)$ and $\display^{\oc
\intr{N}}\,\vec{n} = \vec{g} \vdash \vec{a}$. In turn, this whole tuple
is displayed to $\merge_\Gamma(g', \mu_\Gamma(\vec{g})) \vdash b$; and
the exact same analysis applies also transparently to symmetries.
Observe that from the constraint on display maps, the only
non-redundant information in a tuple as above is that of $m$ and
$\vec{n}$. 
So writing $\vec{n} = (n_i)_{i\in I}$, we send the tuple above to 
$\rest{\kappa_{M\,N}}(t) =
\rest{\kappa_M(m)}\,\rest{\pair{\kappa_N(n_i)}_{i\in I}}$. 

Likewise, symmetries of $\intr{M\,N}$ have by definition the same shape
\[
\omega = ((\vec{\alpha}, \beta), (\varphi, (\vec{\psi},
\vec{\gamma})), (\gamma', \mu_\Gamma(\vec{\gamma})))
\]
where $\vec{\alpha}, \beta, \varphi, \vec{\psi}, \vec{\gamma}, \gamma'$
are morphisms in, respectively, $\oc \intr{A}$, $\intr{B}$, $\intr{M}$,
$\oc \intr{N}$, $\oc \intr{\Gamma}$, and $\intr{\Gamma}$; satisfying the
same constraints as above with respect to display maps. Again, all
these components are determined by $\varphi$ and $\vec{\psi}$ which
must have form $(\psi_i)_{i \in I}^\pi$, and we set $\ress{\kappa_{M\,
N}}(\omega) =
\ress{\kappa_M(\varphi)}\,\ress{\pair{\kappa_N(\psi_i)}_{i\in I}^\pi}$.
This yields a monotone functor which is easily checked to be compatible
with display maps; in particular because the diagram
\[
\xymatrix@C=30pt{
\oc \intr{\Gamma} \times \oc \intr{\Gamma}
        \ar[r]^{\bar{s}_\Gamma \times \bar{s}_\Gamma}
        \ar[d]_{\merge_\Gamma}&
\rintr{\Gamma} \times \rintr{\Gamma}
        \ar[r]^{\kappa_\Gamma \times \kappa_\Gamma}&
\ITypes(\Gamma) \times \ITypes(\Gamma)
        \ar[d]^{- \itype{\star} -}\\
\oc \intr{\Gamma}
        \ar[r]_{\bar{s}_\Gamma}&
\rintr{\Gamma}
        \ar[r]_{\kappa_\Gamma}&
\ITypes(\Gamma)
}
\]
commutes. Finally, the components of $\kappa_{M\,N}$ are clearly
injective and also surjective because from the definition, all objects
and symmetries in $\ITypes(M\,N)$ have the shape above.  

%

\emph{Fixpoints.} Recall from the definition of interpretation that we
have
\[
\intr{\Gamma \vdash \Y_{x:A}.\,M : A} =
\gfix_{\intr{\Gamma},\intr{A}}(\Lambda_{\intr{\Gamma},
\intr{A}}(\intr{M}))\,.
\]

Observe that for every $\Gamma \vdash M : A$, $\ITypes(M)$ has a unique
bottom element, written $\rest{\bot}_M$. This is shown by
straightforward induction on $M$: for constants it is $\rest{\bot}$,
and otherwise it is obtained by induction in the obvious way -- for
instance, $\rest{\bot}_{M\,N} = \rest{\bot}_M\,\rest{\pair{}}$ and
$\rest{x_{\itype{\alpha}}} = \rest{x}_{\itype{\bot}}$.
With this in place, we layer the approximants for
$\ITypes(\Y_{x:A}.\,M)$ by setting $\ITypes^0(\Y_{x:A}.\,M) =
\rest{\bot}_{\lambda x.\,M}\,\rest{\pair{}}$ and
$\ITypes^{n+1}(\Y_{x:A}.\,M) = \rest{m}\,\rest{\vec{n}}$ where
$\rest{\vec{n}} = \rest{\pair{n_i}_{i\in I}}$ where for each $i \in I$,
we have $\rest{n_i} \in \ITypes^n(\Y_{x:A}.\,M)$. With the analogous
definition for symmetries, we get for each $n \in \N$ an ordered
groupoid $\ITypes^n(\Y_{x:A}.\,M)$ such that $\ITypes(\Y_{x:A}.\,M) =
\cup_{n\in \N} \ITypes^n(\Y_{x:A}.\,M)$. We now show by induction on $n
\in \N$ that for all $n \in \N$ we have an isomorphism of ordered
groupoid
\[
\rest{\kappa^n_{\Y_{x:A}.\,M}} : \intr{\Y^n_{x:A}.\,M}
\quad \iso \quad
\ITypes^n(\Y_{x:A}.\,M)
\]
preserving display maps. For $n = 0$, on both sides we have a singleton
groupoid. Next, note that there is a strong isomorphism
$\intr{\Y^{n+1}_{x:A}.\,M} \iso \intr{(\lambda
x^A.\,M)\,(\Y^n_{x:A}.\,M)}$. By replaying the case of the application,
we get an iso of ordered spans
\[
\begin{array}{rcrcl}
\rest{\kappa} &:&
\intr{(\lambda x^A.\,M)\,(\Y^n_{x:A}.\,M)} &\iso&
\ITypes^{n+1}(\Y_{x:A}.\,M)
\end{array}
\]
compatible with display maps; and this gives is
$\rest{\kappa^n}_{\Y_{x:A}.\,M} : \intr{\Y^n_{x:A}.\,M} \iso
\ITypes^n(\Y_{x:A}.\,M)$. As all operations involved are
continuous, we get $\rest{\kappa}_{\Y_{x:A}.\,M} : \intr{\Y_{x:A}.\,M}
\iso \ITypes(\Y_{x:A}.\,M)$.
\end{proof}


\fi

\end{document}
\endinput